\documentclass[12pt]{article}
\usepackage[T1]{fontenc} %
\usepackage{lmodern,microtype} %
\usepackage{amsmath,amssymb,amsfonts} %
\usepackage{amsthm}
\usepackage{dsfont,mathrsfs,ushort} %
\usepackage[titletoc,title]{appendix}

\usepackage{titlesec,titling} %
\usepackage[nohead]{geometry} %
\usepackage{setspace} %
\usepackage{needspace}
\usepackage{%
booktabs} %
\usepackage[comma]{natbib} %
\usepackage{pstricks} %
\usepackage{hyperref}
\usepackage{xcolor}

\usepackage{cleveref}
\usepackage{caption}
\usepackage{subcaption}
\usepackage{mismath}

\usepackage[shortlabels]{enumitem}
\usepackage{needspace}

\hypersetup{colorlinks=true,pdfnewwindow=true,pdfstartview=FitH,%
pdftitle="",pdfauthor="",%
urlcolor=blue!90!red!45!black,citecolor=blue!90!red!45!black,linkcolor=red!90!black}
\usepackage[color=yellow]{todonotes}
\usepackage{parskip}
\usepackage{graphicx}
\usepackage{pgfplots}
\pgfplotsset{compat=1.18}
\usepgfplotslibrary{groupplots}
\usetikzlibrary{calc}
\usepgfplotslibrary{groupplots}
\usetikzlibrary{calc}
\usepackage{natbib}
\usepackage{amssymb}
\usepackage{comment}
\usepackage{epigraph}
\usepackage{bbm}

\DeclareMathOperator\supp{supp}

\usepackage{geometry}
\setenumerate{label=\small(\roman*)}

\newtheorem{theorem}{Theorem}
\newtheorem{example}{Example}
\newtheorem*{example*}{Example}

\newtheorem{corollary}{Corollary}
\newtheorem{definition}{Definition}

\newtheorem{lemma}{Lemma}
\newtheorem{proposition}{Proposition}
\newtheorem{beliefproposition}[proposition]{Proposition}
\newtheorem{beliefdefinition}[definition]{Definition}
\newtheorem{assumption}{Assumption}

\graphicspath{ {./pics/} }

\usepackage{algorithm}
\usepackage[color=yellow]{todonotes}
\usepackage{hyperref}
\usepackage{xcolor}
\hypersetup{colorlinks=true,pdfnewwindow=true,pdfstartview=FitH,%
pdftitle="",pdfauthor="",%
urlcolor=blue!90!red!45!black,citecolor=blue!90!red!45!black,linkcolor=red!90!black}
\newcommand\indic{\mathds{1}}
\usepackage{enumitem}

\definecolor{mygray}{RGB}{195,195,195}
\definecolor{myyellow}{RGB}{255,255,240}

\DeclareMathOperator*{\argmax}{arg\,max}

\title{\bfseries\Large Consumer Profiling via Information Design\thanks{For helpful comments and discussions, we thank Nageeb Ali, Heski Bar-Isaac, Dirk Bergemann, Darrell Duffie, Alexander Frug, Ben Golub, Sanjeev Goyal, Ali Khan, Andrew Koh, David Myatt, Steve Tadelis, Omer Tamuz, Quitzé Valenzuela-Stookey, and seminar and conference participants at Queen's University, Pennsylvania State University at Harrisburg, Tel Aviv University, University of Michigan, University of Toronto, University of Georgia, Stanford University, Boston University, the U.S. Naval Academy, Caltech, UC Berkeley, Duke University, the Second Federal Trade Commission Conference on Marketing and Public Policy, the 2024 ESIF Economics and AI+ML Meeting, and the Data, Markets, and Privacy Conference at The Johns Hopkins University. This project was supported by ERC Grant 101142008 (Andrea Galeotti).}
\vspace*{0.5ex}}
\date{\vspace{1.4em}This Draft: October 26, 2026.}
\author{Itay P. Fainmesser\thanks{The Johns Hopkins Carey Business School and The Department of Economics, The Johns Hopkins University, Baltimore, MD 21202 (e-mail: \href{mailto:itay_fainmesser@jhu.edu}{itay\_fainmesser@jhu.edu})}
\and Andrea Galeotti\thanks{Department of Economics, London Business School, London, NW1 4SA, United Kingdom (e-mail: \href{mailto:agaleotti@london.edu}{agaleotti@london.edu})}
\and Ruslan Momot\thanks{Technology \& Operations, Ross School of Business, University of Michigan, Ann Arbor, MI 48109 (e-mail: \href{mailto:momot@umich.edu}{momot@umich.edu})}
\and \rule{0pt}{1.2em}Ludovic Renou\thanks{Department of Economics, Arizona State University, USA (e-mail: \href{mailto:lrenou.econ@gmail.com}{lrenou.econ@gmail.com})}}

\titleformat{\section}[block]{\centering\large\bfseries}{\thesection.}{0.5em}{}
\titleformat{\subsection}[block]{\flushleft\bfseries}{\thesubsection.}{0.5em}{}
\titleformat{\subsubsection}[runin]{\normalsize\itshape}{\bfseries\thesubsubsection.}{0.5em}{}[.--\:]
\renewcommand{\thesubsubsection}{\arabic{section}.\arabic{subsection}.\alph{subsubsection}}
\titleformat{\subsubsection}[runin]{\normalsize\itshape}{\bfseries\thesubsubsection.}{0.5em}{}[.]
\titlespacing*{\section}{0ex}{6ex}{3ex}
\titlespacing*{\subsection}{0in}{3ex}{1.5ex}
\titlespacing*{\subsubsection}{0mm}{2ex}{0.5em}
\renewcommand{\linespread}[1]{\setstretch{1}}

\begin{document}

\maketitle

\begin{abstract}
A platform profiles consumers using their purchase histories and selectively discloses information to successive short-lived sellers. By shaping sellers' prices, the platform generates new purchase data and improves its profiles. With short-lived consumers, the platform can learn valuations below a threshold but cannot distinguish valuations above it. 
The threshold is the lowest price that sellers would not want to raise for any consumer, even if they knew that all consumers would accept it.
With long-lived consumers, the platform can learn every valuation. We also characterize attainable combinations of consumer and producer surplus as the platform becomes arbitrarily patient.
\end{abstract}

\doublespacing

\newpage

\section{Introduction}\label{Sec:Introduction}

Data collection in digital marketplaces has raised concerns among policymakers and antitrust authorities about platforms' ability to profile consumers and use this information to shape market outcomes in ways that may reduce social welfare. Platforms collect data on consumer behavior and decide what information to share with sellers. Amazon's Brand Analytics, for example, provides participating sellers with aggregate information about customer searches, purchase patterns, and demographic characteristics.\footnote{Amazon describes these tools as helping sellers select and position products, tailor advertising, and identify opportunities for bundling. See Amazon, \emph{Brand Analytics}, \url{https://sell.amazon.com/tools/amazon-brand-analytics}.} Such information can help sellers choose which consumers to target, which products to present to them---a practice often referred to as product steering---and what prices to charge.\footnote{Empirical evidence documents how platform-provided information affects sellers' decisions and outcomes. \href{https://partner.expediagroup.com/en-us/industries/hotels}{Expedia's Rev+} provides hotels with market and revenue insights to guide pricing decisions. \citet{BarGillBrynjolfssonHak2024} find that access to eBay's seller analytics increases transactions, revenues, and service quality. \citet{ChenEtAl2026} show that access to market data on Taobao leads retailers to expand their product assortments.} A platform's choices about what sellers learn can therefore influence the offers consumers encounter, the trades that occur, and the distribution of gains from trade.

The information available to a platform, however, is itself shaped by these offers. Purchase records do not reveal consumers' valuations directly: what can be inferred from a purchase or rejection depends on the offer the consumer faced. Moreover, offers that maximize a seller's profits need not generate the information most useful for learning about demand. By controlling the information available to sellers, a platform can influence both current offers and what subsequent purchase decisions reveal. Its disclosure choices thus help determine the information the platform learns over time.

To study these interactions, we develop a model in which a platform initially lacks information about consumers' valuations and learns from their purchase decisions. Sellers choose prices, while the platform controls the information they receive about consumer demand. We characterize what the platform can learn through selective disclosure %
and how the resulting knowledge affects trade and the distribution of surplus.

In our model, each consumer has a characteristic that determines his valuation of the product. We think of a characteristic as a vector of demographic and socioeconomic attributes, such as age, sex, race, education, or income. Before trade begins, a valuation is drawn for each characteristic. All consumers with that characteristic share this valuation, and valuations may be affiliated across characteristics.\footnote{High valuations for some characteristics shift the conditional distributions of the remaining valuations upward.} Such dependence captures common demand factors---such as product quality, seasonality, or fashion---alongside horizontal differences. At the beginning of each period, a short-lived seller enters the platform with no information about previous offers, purchasing decisions, or consumers' characteristics. The platform, which observes all these, sends a message to the seller. The seller then makes an offer to the consumer, who accepts or rejects it. Consumers are short-lived in Section~\ref{Sec:LearningInfoDesign} and long-lived in Section~\ref{Sec:LongLivedConsumers}.

We provide two general insights. The first concerns learning. Because sellers are short-lived, they have no incentive to experiment with prices. To learn about consumers' valuations, the platform must therefore use information design to change the demand sellers expect to face. Information design can do this in two ways. First, by selectively concealing past offers, purchase decisions, and consumers' characteristics, the platform can change sellers' beliefs about the distribution of valuations. With short-lived consumers, this is the only available channel, and we show that the platform can learn valuations below a threshold but cannot distinguish valuations above it (Theorem~\ref{thm:main-learning}). This threshold is the lowest price that sellers find optimal to offer to any consumer when they know that all consumers' valuations are at least that price. With one characteristic, the threshold equals the static monopoly price. Second, with long-lived consumers, information design can also influence consumers' willingness to pay today by changing their opportunity cost of waiting. It does so by shaping their expectations of future offers. We show that this additional channel allows the platform to learn every valuation to any desired precision (Theorem~\ref{prop:long-lived-learning}).

The second insight concerns welfare. In the case of a single characteristic, consumer profiling allows the platform to recover the entire deadweight loss of static monopoly and achieve efficient trade. How the gains from trade can be distributed, however, depends on what the platform can learn. With short-lived consumers, the platform can learn only valuations below the static monopoly price. This implies that consumers and sellers must each retain at least their static monopoly surplus, so only the recovered deadweight loss can be divided arbitrarily between them. With long-lived consumers, the platform can learn every valuation. In this case, we show that all gains from trade can be divided arbitrarily between consumers and sellers (Theorem~\ref{prop:attainable-surplus}).

In the remainder of the introduction, we describe the main features of the information designs that achieve these learning outcomes and then discuss how we construct the attainable combinations of consumer and producer surplus.

With short-lived consumers, the information design supports learning in three ways. First, the platform shapes sellers' beliefs about the valuation associated with a characteristic by selectively concealing the purchase decisions of past consumers with that characteristic. This allows it to learn valuations below the corresponding monopoly price to arbitrary precision. Second, the platform can extend learning by concealing consumers' characteristics. Suppose characteristic $c'$ has a higher monopoly price than characteristic $c$. By leaving sellers uncertain whether the current consumer has characteristic $c$ or $c'$, the platform can induce offers above the monopoly price for $c$. Observing how consumers with characteristic $c$ respond to these offers allows the platform to learn their valuation up to the monopoly price for $c'$. Finally, affiliation between the valuations associated with different characteristics allows learning to extend further. Evidence of strong demand from consumers with both characteristics can make sellers more optimistic about demand from consumers with either characteristic. By selectively disclosing past acceptances of high offers, the platform can induce prices above the higher of the two initial monopoly prices and learn additional valuations.

We next consider long-lived consumers: each consumer remains active until he purchases and is then replaced by a new consumer. We focus on the case of one characteristic. Following the classical literature on bargaining with one-sided incomplete information \citep*{FudenbergLevineTirole1985,AusubelCramtonDeneckere2002Bargaining}, we restrict attention to equilibria in which consumers' strategies are stationary and monotone.\footnote{A consumer's acceptance rule depends only on his valuation, the public belief when he enters the market, and the current price; higher prices are accepted with lower probability.} These restrictions provide a natural basis for comparison with short-lived consumers, whose strategies are also stationary and monotone.

The classical literature on bargaining with one-sided incomplete information shows that stationary-equilibrium prices converge to the lowest possible valuation as bargaining frictions vanish. This might suggest that purchase decisions provide little scope for learning about consumers' valuations. In contrast, we show that, with sufficiently patient consumers, the platform can learn every valuation to arbitrary precision. Along the equilibrium path, prices rise in small steps, so the minimum valuation needed to accept each offer also rises gradually. Each acceptance reveals a lower bound on the consumer's valuation, while the first rejection reveals a nearby upper bound. Hence, after the first rejection the platform identifies the valuation with high precision. The information design makes the prescribed prices optimal for sellers by shaping the prices consumers expect after a rejection. Suppose a seller deviates by charging more than the prescribed price. If the consumer rejects, the platform conceals earlier purchases from the next seller and tells her that the first consumer rejected the initial offer and that all subsequent offers were made at a very low price. Believing the consumer's valuation to be low, this seller offers a low price to the same consumer. Anticipating this lower future offer, the consumer is less willing to accept a higher current price, making a price increase unprofitable for the seller.

Finally, we characterize attainable consumer and producer surplus in the one-characteristic environment as the platform becomes patient; with long-lived consumers, the platform and consumers share the same discount factor. In the benchmark where the platform knows consumers' valuations, \citet*{bergemann2015limits} show that every feasible surplus pair is attainable provided sellers receive at least their static monopoly profit. In our setting with short-lived consumers, since consumers' valuations above the monopoly price cannot be learned, consumer surplus must also remain at least at its static monopoly level. However, learning valuations below that price allows the platform to recover the entire monopoly deadweight loss. By disclosing the learned valuations, the platform can allocate this recovered surplus entirely to sellers. Alternatively, adapting the consumer-optimal information design of \citet*{bergemann2015limits} allows it to allocate the recovered surplus entirely to consumers.

With long-lived consumers, the platform can learn every valuation and disclose this information to sellers, allowing them to price discriminate and capture all gains from trade. Although learning takes longer as consumers become more patient, the discounted loss of surplus during the learning phase vanishes. The platform can also allocate all gains from trade to consumers by withholding information about past offers and purchases. Under this design, there is a stationary equilibrium with a constant price that converges to zero as consumers become patient. Trade therefore becomes efficient, and consumers receive all gains from trade in the limit.

Section~\ref{Sec:Model} introduces the model. Sections~\ref{Sec:LearningInfoDesign} and~\ref{Sec:LongLivedConsumers} characterize learning outcomes when consumers are short-lived and long-lived, respectively. Section~\ref{Sec:WelfareAttainable} characterizes attainable surplus outcomes. Section~\ref{Sec:ConcludingRemarks} concludes by relating our findings to the literature on dynamic persuasion and on information and price discrimination.

\section{Model}\label{Sec:Model}

We consider a platform-mediated marketplace where consumers and sellers meet and trade. The platform observes all transactional data and commits to a disclosure policy that governs the information available to sellers. The platform uses disclosure to induce prices that generate information about consumers' valuations. We characterize the information the platform can learn about these valuations. Our baseline model assumes that consumers are also short-lived; we relax this assumption in Section~\ref{Sec:LongLivedConsumers}. \medskip 

Time is discrete, $t=1,2,\dots$.  
In each period $t$, a new seller with one unit of a good enters the marketplace and meets a new consumer with unit demand. 
The seller offers the price $p_t \in \mathbb{R}_+$, and the consumer either accepts ($a_t = 1$) or rejects the offer ($a_t=0$). \medskip 

\textbf{Consumers.} The newly entered consumer has one of finitely many characteristics $c \in \mathcal{C}:=\{1,\dots,C\}$. We think of characteristics as vectors of socio-economic attributes, which determine the consumer's valuation $v_c^* \in V:=[0,1]$ for the good, a realization of the random variable $v_c$. All consumers with characteristic $c$ value the item at $v^*_c$. Consumers know their characteristics and their valuations. If offered price $p$, a consumer with characteristic $c$ obtains $v_c^*-p$ from purchasing and zero from rejecting.

\begin{assumption}[Short-lived consumers]\label{Ass:consumer_myopic}
A consumer with characteristic $c$ accepts price $p$ if and only if $v_c^*\geq p$.
\end{assumption}

Since consumers are short-lived, the only substantive requirement that Assumption \ref{Ass:consumer_myopic} imposes is that consumers purchase when indifferent. The profile of valuations $\mathbf v^*=(v^*_c)_{c\in\mathcal C}$ is realized before period 1. We denote the associated random vector by $\mathbf{v}$ and its distribution by $F$, with density $f$. The consumer's characteristic $c_t$ at period $t$ is drawn independently across periods, with $\lambda_c>0$ the probability of characteristic $c_t=c$. (It is also independent of $\mathbf{v}$.)

\begin{assumption}[Affiliation and log-concavity]\label{assumpt:joint_distribution}\label{assumpt:IGFR}
The density $f$ is continuous and strictly positive on $V^C$, log-concave, and affiliated, i.e., for every $(\mathbf v,\mathbf v') \in V^C \times V^C$,
\begin{equation}\label{eq:affiliation}
f(\mathbf v\wedge\mathbf v')f(\mathbf v\vee\mathbf v')
\geq f(\mathbf v)f(\mathbf v'),
\end{equation}
where $\wedge$ and $\vee$ denote the coordinate-wise minimum and maximum.\end{assumption}
When valuations associated with different characteristics are independent, \eqref{eq:affiliation} holds with equality.
\medskip

\textbf{Sellers.} At period $t$, the newly entered seller observes only the calendar time and a message $m_t$ from the platform.  If the seller offers the price $p_t$ and the consumer accepts, their payoff is $p_t$. Otherwise, it is zero. 

\Needspace{4\baselineskip}

\begin{assumption}[Short-lived sellers]\label{Ass:seller_myopic}
After receiving the message $m_t$, the period-$t$ seller posts a price that maximizes their expected period-$t$ profit.
\end{assumption}
\medskip 

\textbf{Platform.} The platform observes the current characteristic $c_t$ and the history of characteristics, messages, prices, and purchase decisions.  Formally, let $H^0:=\{\emptyset\}$ and define recursively
\[
H^t:=H^{t-1}\times\mathcal C\times M_t\times\mathbb R_+\times\{0,1\}.
\]
Before play begins, the platform commits to an information design $\mathcal M=(\mathcal M_t)_{t\geq1}$, where
\[
\mathcal M_t:H^{t-1}\times\mathcal C\longrightarrow\Delta(M_t).
\]
The policy is common knowledge. Conditional on $(h^{t-1},c_t)$, the platform draws the seller's message from $\mathcal M_t(\cdot\mid h^{t-1},c_t)$. This formulation permits full disclosure, no disclosure, or partial disclosure of the current characteristic and past transactions.\medskip

A belief system for the period-$t$ seller maps each message into a posterior over the current characteristic, the past history, and the valuation profile:
\[
\mu_t:M_t\longrightarrow\Delta(\mathcal C\times H^{t-1}\times V^C).
\]

\begin{assumption}[Consistent seller beliefs]\label{Ass:belief_consistency}
At every period $t$, the seller's posterior is derived by Bayes' rule whenever possible. 
\end{assumption}

\textbf{Induced Game and Learning.} The information design $\mathcal{M}$ induces a multi-stage game $\Gamma_{\mathcal{M}}$, where at each stage/period $t$, the seller observes the message $m_t$, posts a price $p_t$, and the consumer either accepts $(a_t=1)$ or rejects $(a_t=0)$. A perfect Bayesian equilibrium of $\Gamma_{\mathcal{M}}$ is a strategy profile and a system of beliefs satisfying Assumptions~\ref{Ass:consumer_myopic}, \ref{Ass:seller_myopic}, and~\ref{Ass:belief_consistency}.  

An equilibrium of $\Gamma_{\mathcal{M}}$ and the distributions $F$ and $\lambda$ induce a stochastic process over valuations, characteristics, messages, prices, and purchase decisions, and hence  the platform's posterior over the valuation profile after every on-path history.

\Needspace{8\baselineskip}
\begin{definition}[Platform learning]\label{def:learning}
Fix $\varepsilon>0$ and sets $V_c^*\subseteq V$ for every $c\in\mathcal C$. The platform \textbf{can $\varepsilon$-learn} valuations in $\prod_{c\in\mathcal C}V_c^*$ if there exist an information design $\mathcal M$ and a perfect Bayesian equilibrium of $\Gamma_{\mathcal M}$ such that, for every realized valuation profile $\mathbf v^*\in\prod_{c\in\mathcal C}V_c^*$ and every characteristic $c\in\mathcal C$, the platform's posterior probability that $v_c\in[v_c^*-\varepsilon,v_c^*+\varepsilon]\cap V$ converges to one almost surely.
\end{definition}

With short-lived consumers, an accepted offer at price $p$ gives a lower bound $p$ on the valuation, and a rejected offer at price $p$ gives an upper bound $p$. The platform learns by inducing prices that bring these bounds sufficiently close.\footnote{When consumers are forward-looking,  consumers may reject prices even though their valuations exceed prices. Yet, as we will see, the same logic will apply.} If the disclosure policy is probabilistic, different sequences of messages may induce different sequences of prices. The definition requires that for almost all such sequences, the prices and purchasing decisions (almost) reveal the consumer's valuation.\footnote{More precisely, the set of terminal histories at which the platform's posterior assigns probability one to $[v_c^*-\varepsilon,v_c^*+\varepsilon]\cap V$ has probability one, when the valuation is $v_{c}^*$ -- the probability measure is the one induced by the equilibrium.} Finally, the definition requires that the same design and equilibrium  make it possible to learn about all valuations in a given range.\medskip

\textbf{Discussion.} We now comment on some of the assumptions. First, the assumption that sellers are short-lived eliminates their incentives to experiment for future profit and allows us to study the extent to which information design alone can induce experimentation. Second, we assume that consumers arrive one at a time, with characteristics independently and identically drawn across periods. This assumption simplifies the notation, since each seller posts only one price in each period. All our results extend to multiple consumers arriving in each period and to some persistence in their characteristics.\footnote{For example, the characteristics of newly arriving consumers can follow an irreducible and aperiodic Markov chain. The core requirement is that consumers with each characteristic enter the market infinitely often.}

Third, much of the analysis extends immediately to environments in which sellers also observe the characteristics of newly arriving consumers. The only change is that the platform loses its ability to pool consumers' characteristics and this reduces the range of valuations that the platform can learn.\footnote{In footnote~\ref{fn:observed-characteristics}, we explain how our main result, Theorem~\ref{thm:main-learning}, is modified.} 

Fourth, we assume that consumers with the same characteristic share a common valuation. More generally, characteristics could predict willingness to pay while allowing for heterogeneity within consumers with the same characteristic. In that case, Nature would draw a valuation distribution for each characteristic, and the platform would hold a prior over these distributions. The valuations of the successive consumers with a given characteristic would be independent draws from the relevant distribution. Repeated offers at a given price would then allow the platform to estimate demand at that price. Our model is the special case in which every possible within-group distribution concentrates on a single valuation. %

Finally, the main analysis abstracts from price competition between sellers. In Online Appendix~\ref{oa:competing-sellers}, we extend the model to Hotelling price competition with one characteristic and short-lived consumers.

\section{Learning with short-lived consumers}\label{Sec:LearningInfoDesign}

With short-lived consumers, the platform can influence the optimal prices of a seller only by changing her beliefs about consumers' valuations. These beliefs must be mixtures of the valuation distributions associated with different histories and characteristics. Our main result characterizes the most the platform can learn in this way: valuations below a common threshold can be learned arbitrarily precisely, while those above it cannot be distinguished. We first define the threshold, then state the result and explain the intuition.

\subsection{The learning threshold}\label{Sec:LearningBoundary}

Set $p^0=0$ and, for $k\geq1$, define
\begin{align}
p_c^k
&:=\argmax_{p\geq p^{k-1}}
p\Pr\!\left(v_c\geq p\,\middle|\,
v_{c'}\geq p^{k-1}\ \text{for every }c'\in\mathcal C\right),
\label{eq:mixed-price-iteration}\\
p^k&:=\max_{c\in\mathcal C}p_c^k.
\label{eq:common-price-iteration}
\end{align}
At each step, we calculate the monopoly price for each characteristic conditional on all valuations being at least the preceding threshold, and take the highest of these prices as the next threshold. Since $p^{k-1}\leq p_c^k\leq p^k\leq1$, all characteristic-specific price sequences converge to a common limit:
\begin{equation}\label{eq:p-infinity}
p^\infty:=\lim_{k\to\infty}p^k
=\lim_{k\to\infty}p_c^k
\qquad\text{for every }c\in\mathcal C.
\end{equation}

In words, $p^\infty$ is the lowest price that sellers find optimal to offer to any consumer when they know that all consumers' valuations are at least $p^\infty$. With one characteristic $c$, $p^\infty$ equals the static monopoly price $p_c^1$. With independently drawn valuations, $p^\infty=\max_c p_c^1$. Affiliation can raise $p^\infty$ further, because high valuations for other characteristics make a high valuation for the current consumer more likely.

\begin{example}[Correlated valuations]\label{ex:learning-boundary}
Suppose $|\mathcal{C}|=2$ and, for $K>0$, let
\[
f(v_1,v_2)
\propto \exp\!\left[-K\max\{v_1-v_2,0\}\right],
\qquad (v_1,v_2)\in[0,1]^2.
\]
The density satisfies Assumption~\ref{assumpt:joint_distribution}, with higher $K$ implying stronger affiliation. Figure~\ref{fig:learning-boundary-example} shows how the two static monopoly prices $p_1^1$ and $p_2^1$ and the learning threshold $p^\infty$ generated by \eqref{eq:mixed-price-iteration}--\eqref{eq:p-infinity} vary with $K$. As $K\downarrow0$, $v_1$ and $v_2$ become independent uniform draws on $[0,1]$, so all three prices converge to $1/2$. As $K\to\infty$, the joint distribution of $(v_1,v_2)$ converges to the uniform distribution over the triangle $0\leq v_1\leq v_2\leq1$, so the static monopoly prices converge to $1/3$ and $1/\sqrt{3}$, respectively, while $p^\infty$ converges to one.
\end{example}

\begin{center}
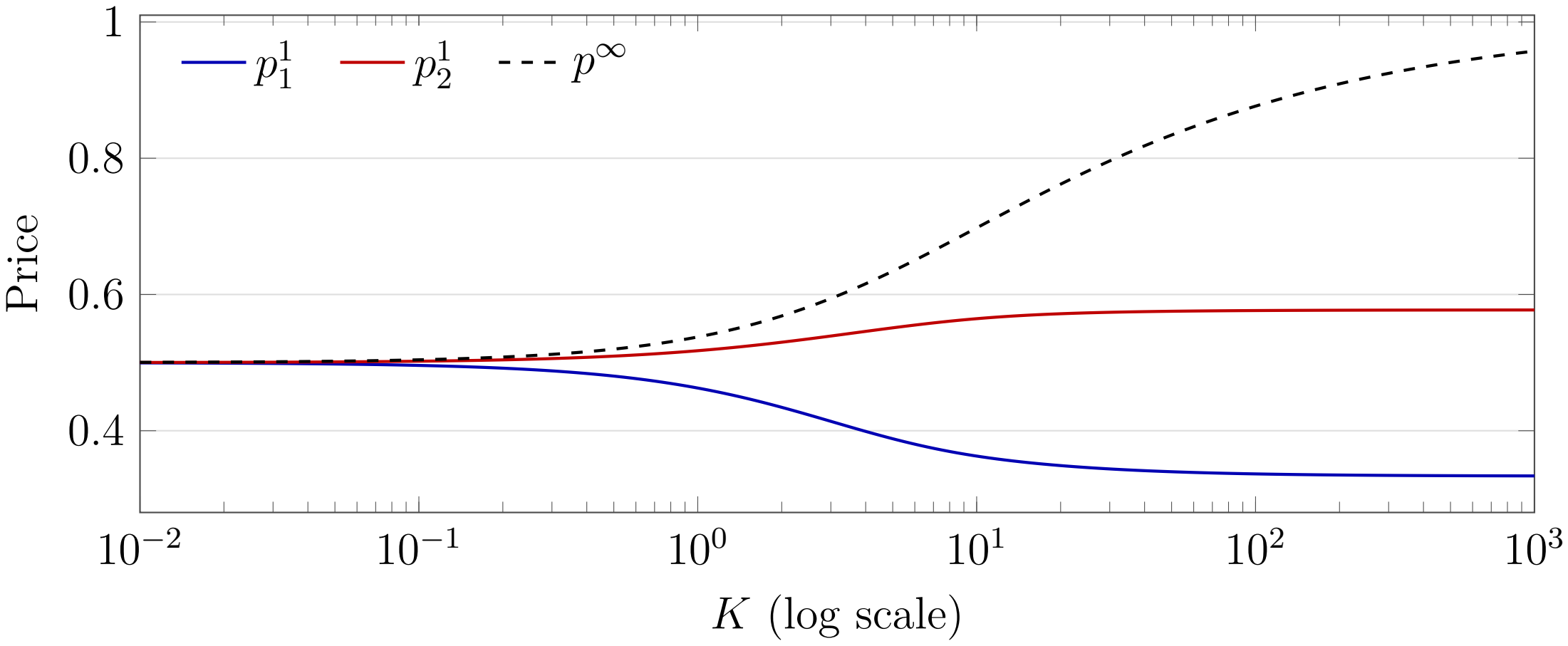

\begin{tikzpicture}
\begin{axis}[
    width=0.88\textwidth,
    height=6.2cm,
    xmode=log,
    xmin=0.01,
    xmax=1000,
    ymin=0.28,
    ymax=1.01,
    xlabel={$K$ (log scale)},
    ylabel={Price},
    ymajorgrids=true,
    grid style={gray!25},
    axis line style={black!70},
    tick style={black!70},
    legend style={draw=none,at={(0.02,0.98)},anchor=north west,
        /tikz/every even column/.append style={column sep=0.8em}},
    legend columns=3
]
\addplot[blue!70!black,thick] table[x=M,y=p1,col sep=tab]{pics/learning-boundary-example.dat};
\addlegendentry{$p_1^1$}
\addplot[red!75!black,thick] table[x=M,y=p2,col sep=tab]{pics/learning-boundary-example.dat};
\addlegendentry{$p_2^1$}
\addplot[black,thick,dashed] table[x=M,y=pinf,col sep=tab]{pics/learning-boundary-example.dat};
\addlegendentry{$p^\infty$}
\end{axis}
\end{tikzpicture}
\captionof{figure}{Static monopoly prices and the learning threshold.}
\label{fig:learning-boundary-example}
\end{center}

\subsection{Main result and intuition}\label{Sec:MainResultIntuition}

The following theorem characterizes the scope for learning through information design when consumers are short-lived.

\begin{theorem}[Learning threshold]\label{thm:main-learning}
\leavevmode\par
\begin{enumerate}
\item \textbf{No learning above $p^\infty$.} For every information design, every induced equilibrium, and every characteristic $c$, any two valuation profiles that coincide in all coordinates except $c$, with both values of coordinate $c$ in $[p^\infty,1]$, induce the same distribution over platform histories.
\item \textbf{Learning below $p^\infty$.} For every $\varepsilon>0$, the platform can $\varepsilon$-learn all valuations in $[0,p^\infty-\varepsilon)^C$.
\end{enumerate}
\end{theorem}

In the remainder of this section, we develop the intuition behind Theorem~\ref{thm:main-learning}.\footnote{\label{fn:observed-characteristics}If sellers observe consumers' characteristics, an analogous statement of Theorem~\ref{thm:main-learning} applies, with the only difference that the learning threshold is now defined for each $c\in\mathcal C$ as $p_c^\infty:=\lim_{k\to\infty}\tilde p_c^k$, where $\tilde p_c^0=0$ and, for $k\geq1$, $\tilde p_c^k:=\argmax_p p\Pr\!\left(v_c\geq p\,\middle|\,v_{c'}\geq\tilde p_{c'}^{k-1}\ \text{for every }c'\in\mathcal C\right)$.} With one characteristic, we explain why learning is limited above the threshold and how concealing histories permits arbitrarily precise learning below it. We then show how concealing characteristics and affiliation each expand the range of valuations that can be learned.

\subsubsection{One characteristic}\label{sec:one-characteristic-learning}

Suppose all consumers have the same characteristic $c$ and the prior over their common valuation is uniform on $V$. The learning threshold is therefore $p^\infty=1/2$. The first seller charges $1/2$, which consumers accept if $v^*\geq1/2$. In period 2, the platform can only induce mixtures of two conditional valuation distributions: uniform on $[0,1/2]$ following rejection and uniform on $[1/2,1]$ following acceptance. Consider the following information design. The platform sends $(R,1/2)$ whenever the first offer is rejected. When it is accepted, the platform sends $(A,1/2)$ with probability $\phi$ and $(R,1/2)$ with probability $1-\phi$.

A seller receiving $(A,1/2)$ has the most optimistic available posterior, uniform on $[1/2,1]$, yet still charges $1/2$. This remains an upper bound on prices in subsequent periods, so all valuations above it generate identical purchasing decisions and cannot be learned.

A seller receiving $(R,1/2)$ assigns probability $1/(2-\phi)$ to rejection and probability $(1-\phi)/(2-\phi)$ to concealed acceptance. Her posterior is the corresponding mixture of the two uniform distributions, and her optimal price is
\[
p_R(\phi)=\frac{2-\phi}{4}.
\]
As $\phi$ rises from zero to one, this price falls continuously from $1/2$ to $1/4$. By selecting $\phi$, the platform can therefore induce any price in this interval.

By gradually increasing $\phi$ over time, the platform can make prices fall in arbitrarily small steps. 
An intermediate acceptance does not stop the design: the platform continues to use that history in subsequent pooling. Once prices reach $1/4$, the platform adapts the design by pooling histories in which the initial offer of $1/2$ was rejected and the offer of $1/4$ was accepted with histories in which all offers down to $1/4$ were rejected. This corresponds to garbling uniform valuation distributions on $[1/4,1/2]$ and $[0,1/4]$, respectively. Applying the same design allows prices to fall from $1/4$ to $1/8$ in small steps.
The first acceptance following rejection locates the valuation between two successive prices; continued rejections eventually locate it below an arbitrarily small price. For any $\varepsilon>0$, this design allows the platform to $\varepsilon$-learn every valuation below $1/2$ within a finite number of periods.

\subsubsection{Two independent characteristics}

The platform can extend learning beyond charac\-teristic-specific static monopoly prices by concealing characteristics. To see this, suppose that, in addition to characteristic $c$, there is another characteristic $c'$, whose valuation is drawn independently of $v_c$ from a prior with a static monopoly price of $3/4$. With characteristics disclosed, the preceding design allows the platform to learn valuations below $1/2$ for $c$ and below $3/4$ for $c'$. Concealing characteristics extends learning for $c$ into $[1/2,3/4)$.

Consider a message $(c',A,3/4)$, stating that the current consumer has characteristic $c'$ and that the initial offer of $3/4$ to that characteristic was accepted. The platform sends this message with probability $\phi$ when these statements are true. It also sends it with probability $\psi$ when the current consumer has characteristic $c$ and the initial offer of $1/2$ to that characteristic was accepted. Otherwise, it reveals the true characteristic and purchase history.

A seller receiving $(c',A,3/4)$ therefore faces a mixture of two valuation distributions: uniform on $[1/2,1]$ for characteristic $c$, and the distribution of $v_{c'}$ conditional on $v_{c'}\geq3/4$. Let $\theta$ be the seller's posterior probability that the current consumer has characteristic $c$. For $\theta>0$, her optimal price is\footnote{For $p\in[1/2,3/4]$, expected profit is $p[(1-\theta)+2\theta(1-p)]$. The first-order condition $1+\theta-4\theta p=0$ gives $p^*=(1+\theta)/(4\theta)$. For $0<\theta\leq1/2$, profit is increasing on this interval, so the optimal price is $3/4$.}

\[
p(\theta)=\min\left\{\frac34,\frac{1+\theta}{4\theta}\right\}.
\]
By adjusting $\phi$ and $\psi$, the platform can vary $\theta$ and induce any price between $1/2$ and $3/4$.

To learn valuations in this interval, the platform repeatedly cycles through finitely many pairs $(\phi,\psi)$, chosen to induce prices between $1/2$ and $3/4$ with gaps smaller than $\varepsilon$. Each grid price is eventually offered to consumers with characteristic $c$ with probability one. Their responses locate every $v^*_c\in[1/2,3/4)$ between an accepted and a rejected price less than $\varepsilon$ apart.

\subsubsection{Affiliated valuations}

Now allow the valuations of $c$ and $c'$ to be affiliated, while their static monopoly prices remain $1/2$ and $3/4$. The platform can still use the preceding designs to learn valuations below $3/4$ for both characteristics. Affiliation can extend learning further because purchases by consumers with one characteristic provide information about the valuation associated with the other.

To do so, the platform reveals the current consumer's characteristic and sends a message $(\mathrm{All},A,3/4)$, stating that earlier offers of $3/4$ were accepted by consumers of both characteristics. It sends this message whenever both acceptances occurred and with a small probability $\phi$ otherwise. When it does not send this message, it reveals the actual purchase history.

For small $\phi$, a seller receiving $(\mathrm{All},A,3/4)$ assigns probability close to one to both valuations being at least $3/4$. Her optimal price is therefore close to the corresponding conditional monopoly price, $p_c^2$ or $p_{c'}^2$, defined by \eqref{eq:mixed-price-iteration} for $k=2$. Affiliation can make these prices strictly higher than $3/4$. The platform then applies the preceding learning design to each characteristic and conceals characteristics to extend learning for both toward $p^2=\max\{p_c^2,p_{c'}^2\}$.

\Needspace{3\baselineskip}
Repeating this construction with messages $(\mathrm{All},A,p^k)$ makes the common learning threshold approach $p^\infty=\lim_{k\to\infty}p^k$. At this threshold, even a seller who knows that both valuations are at least $p^\infty$ finds it optimal to charge $p^\infty$, whichever characteristic she faces. This remains an upper bound on prices, so valuations above it cannot be distinguished.

\subsection{Comparison with full disclosure}\label{Sec:ShortLivedFullDisclosure}

\begin{figure}[!t]
    \centering
    \includegraphics[width=\textwidth]{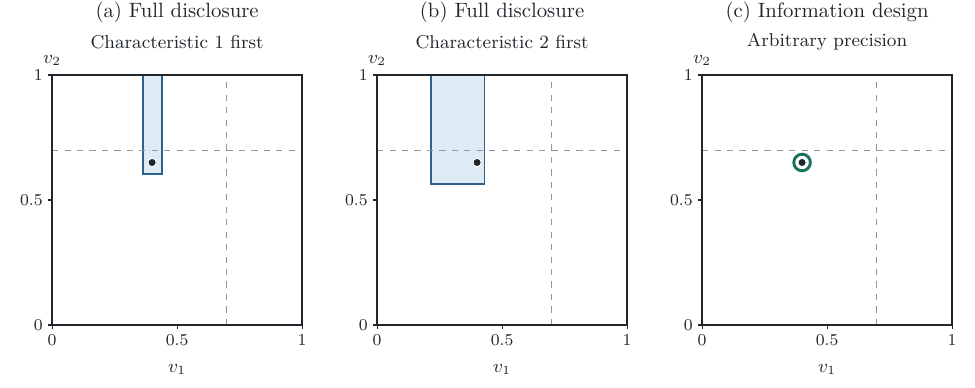}
    \caption{Full disclosure and information design in Example~\ref{ex:learning-boundary} for $K=10$. Shaded rectangles show the limiting posterior supports: $[0.3628,0.4384)\times[0.6030,1]$ in Panel~(a), when characteristic~1 arrives first, and $[0.2149,0.4298)\times[0.5645,1]$ in Panel~(b), when characteristic~2 arrives first. Dots mark the true profile $(0.40,0.65)$, and dashed lines mark $p^\infty\simeq0.698$. Panel~(c) shows the limit as learning precision improves under information design.}
    \label{fig:example1-full-disclosure}
\end{figure}

To illustrate the role of information design, we compare the learning outcome in Theorem~\ref{thm:main-learning} with what the platform learns under full disclosure. Under full disclosure, each seller observes the current consumer's characteristic and the complete history of consumers' characteristics, offers, and purchasing decisions. Proposition~\ref{prop:short-lived-fd-learning} in Online Appendix~\ref{app:short-lived-full-disclosure} provides a full characterization of learning under this benchmark.

Consider first one characteristic, with valuation distribution $F$. Set $\widehat p_0=1$ and define
\begin{equation}\label{eq:short-lived-full-disclosure-price-sequence}
\widehat p_t
=
\argmax_{p\in[0,\widehat p_{t-1}]}
p\bigl[F(\widehat p_{t-1})-F(p)\bigr],
\qquad t\geq1.
\end{equation}
Here, $\widehat p_1$ is the static monopoly price, and $\widehat p_t$ is the optimal price when the seller knows that $v<\widehat p_{t-1}$. Under full disclosure, for any $v>0$, prices fall along this sequence until the first acceptance. If $\widehat p_t$ is the first accepted offer, the platform's posterior is $F$ conditional on $[\widehat p_t,\widehat p_{t-1})$. Every subsequent seller charges $\widehat p_t$, so learning stops. Our design can refine these intervals by inducing smaller price reductions after rejection, allowing arbitrarily precise learning of every valuation below $\widehat p_1$.

With affiliated valuations, information about one characteristic also affects prices offered to the other, so the learning outcome under the full disclosure policy can depend on the order of arrivals. For a given valuation profile, full disclosure therefore generates a probability distribution over learning outcomes.

We illustrate this by returning to Example~\ref{ex:learning-boundary} with $K=10$, for which $p^\infty\simeq0.698$. We fix the realized valuations to $(v_1^*,v_2^*)=(0.40,0.65)$ and set $\lambda_1=\lambda_2=1/2$. Under full disclosure, the platform's limiting posterior is uniform on one of the two rectangles shown in Panels~(a)--(b) of Figure~\ref{fig:example1-full-disclosure}, depending on which characteristic arrives first. Each outcome occurs with probability $1/2$. In either rectangle, the monopoly price for each characteristic equals the lower endpoint of its valuation interval. All subsequent offers are therefore accepted, and learning stops. Since both realized valuations lie below $p^\infty$, our design can instead learn both arbitrarily precisely, as illustrated in Panel~(c).

\section{Long-lived consumers}\label{Sec:LongLivedConsumers}

We now consider long-lived consumers, while retaining the assumption that sellers are short-lived. With short-lived consumers, information design can influence demand only by changing sellers' beliefs about valuations. With long-lived consumers, it can also change consumers' willingness to pay today by shaping the future offers they expect after rejecting the current offer. We show that this additional channel allows the platform to learn every valuation to any desired precision.

We focus on the case of one characteristic and suppress the characteristic subscript. A single consumer is active in each period and, after accepting an offer, exits and is replaced by a new consumer with the same valuation. Consumers observe the public history and the platform's messages and discount future payoffs by $\delta_B\in(0,1)$.\footnote{All our results also hold if consumers do not observe the platform's messages, with only minor modifications to the constructions for learning with long-lived consumers.} That is, a consumer who enters in period $t$ obtains a payoff of $\delta_B^{t'-t}(v^*-p_{t'})$ if he purchases in period $t'\geq t$ at price $p_{t'}$, and zero if he never purchases. We maintain Assumption~\ref{assumpt:joint_distribution} throughout.

We follow the literature on bargaining with incomplete information and restrict attention to equilibria in which consumers' strategies are stationary and monotone; see \citet{FudenbergLevineTirole1985} and \citet[Sections~3--4]{AusubelCramtonDeneckere2002Bargaining}. These restrictions also make the models with short- and long-lived consumers comparable, because short-lived consumers' optimal behavior is stationary and monotone.

Fix an information design and a belief system. Write $\mu_t(\cdot\mid m_t)$ for the seller's marginal posterior over $v$ after receiving message $m_t$; we refer to this as the public belief. For a consumer entering in period $t_e$, let $e=(h^{t_e-1},m_{t_e})$ record his entry history and initial message; we assume that consumers observe histories. Denote by $\beta_{t_e}(h^{t-1},m_t,p,v)$ the probability that the consumer with value $v$ and entering in period $t_e$ accepts price $p$. The strategy $\beta_{t_e}(h^{t-1},m_t,p_t,v)$ is \emph{stationary and monotone} if there exists a function $\overline{\beta}:\mathbb{R}_+\times[0,1]\rightarrow[0,1]$ such that $\beta_{t_e}(h^{t-1},m_t,p_t,v)=\overline{\beta}(p_t,v)$ for all $(h^{t-1},m_t,p_t,v)$ such that $v$ is in the support of the public belief $\mu_t(\cdot\mid m_t)$, and $\overline{\beta}(p_t,v)$ is decreasing in $p_t$.

As in \citet*{GulSonnenscheinWilson1986}, stationarity is not imposed at all profiles $(v,(h^{t-1},m_t, p_t))$. As we explain in Online Appendix~\ref{app:stationarity-public-beliefs}, imposing it at all profiles is a strong requirement, often inconsistent with sequential rationality.

\Needspace{5\baselineskip}

\begin{definition}[Monotone stationary equilibrium]\label{def:monotone_stationary_equilibrium}
For a fixed information design, a monotone stationary equilibrium is a strategy profile and a belief system such that:
\begin{enumerate}
    \item Each player's strategy is sequentially rational.
    \item Beliefs satisfy Bayes' rule whenever possible.
    \item Every consumer's strategy is stationary and monotone, and any two consumers entering when the public belief is the same have the same stationary rule.
\end{enumerate}
\end{definition}

We restrict attention to weak perfect Bayesian equilibria with stationary, monotone consumer strategies. Consumers who enter with the same public belief must use the same rule; consumers who enter with different public beliefs may use different rules. This is a weaker requirement than requiring all consumers to adopt the same strategy.\footnote{The stronger requirement would be too demanding. To see this, suppose that the platform fully discloses the realized history. The very first consumer rejects the initial price $p_1$ even when their valuation $v$ is strictly larger than $p_1$ since they expect lower offers in the future. Now, consider the history where the current seller believes that the consumer's valuation is in $[p_1,1]$. Since there is full disclosure, no sellers will ever price below $p_1$ in all subsequent histories. A consumer with valuation at least $p_1$ therefore accepts an offer of $p_1$ at this history, even though the first consumer rejects that same price.} We impose no additional restrictions on off-path beliefs. However, our constructions do not rely on ``unreasonable'' off-path beliefs. In particular, the belief system supporting the construction of Theorem~\ref{prop:long-lived-learning} arises as the limit of Bayesian beliefs generated by common perturbations of consumers' and sellers' strategies. Online Appendix~\ref{app:belief-consistency} establishes this result and discusses its relation to standard equilibrium refinements.

\Needspace{3\baselineskip}
We first examine what the platform can learn under full disclosure (Section~\ref{Sec:LongLivedFullDisclosure}). We then show how information design can improve on this benchmark (Section~\ref{Sec:LongLivedBeyondFullDisclosure}).

\subsection{Full disclosure}\label{Sec:LongLivedFullDisclosure}
This analysis draws on the one-sided incomplete-information bargaining literature, particularly \citet{FudenbergLevineTirole1985}, \citet{AusubelCramtonDeneckere2002Bargaining}, and \citet{SobelTakahashi1983}. A central result is the Coase conjecture: prices converge to zero as consumers become perfectly patient. This might suggest little scope for learning and seller profits. This intuition is not correct. First, although prices before the first purchase converge to zero as $\delta_B\to1$, the valuation of the indifferent consumer need not, so purchasing decisions remain informative. Second, a purchase creates an information externality: it reveals to the next seller that the next consumer's valuation is above the valuation of an indifferent consumer at that price, allowing her to charge a higher price.
The purchasing consumer does not internalize this effect because he exits the market. These sellers can therefore earn positive profits even as consumers become perfectly patient.\footnote{The proof of Proposition~\ref{prop:long-lived-full-disclosure} relies on arguments developed in the literature on bargaining models with one-sided incomplete information. For completeness, we provide the proof in Online Appendix~\ref{app:long-lived-full-disclosure}.}

\Needspace{6\baselineskip}
\begin{proposition}[Full disclosure]\label{prop:long-lived-full-disclosure}
There exists a stationary equilibrium with the following properties:
\begin{enumerate}[label=\arabic*.,ref=\arabic*]
\item \textbf{Prices and purchasing decisions.}\label{it:full-disclosure-prices}
On path, if all previous offers have been rejected, seller $t$ posts
\begin{equation}\label{eq:full-disclosure-price-path}
p_t^*=(1-\delta_B)\sum_{k=0}^{\infty}\delta_B^k b_{t+k}^*,
\end{equation}
where $b_t^*$ is the valuation of a consumer indifferent between accepting the current offer and waiting to buy next period.\footnote{That is, $b_t^*-p_t^*=\delta_B(b_t^*-p_{t+1}^*)$.} \mbox{A consumer with valuation $v$ accepts if and only if $v\geq b_t^*$.}%
\item If $p_t^*$ is the first accepted offer, every seller $t'>t$ posts a price $b_t^*$, and every consumer accepts. Furthermore, the sequence $(b_t^*)_{t\geq0}$ starts at $b_0^*=1$, is strictly decreasing, and converges to zero as $t\to\infty$.
\item \textbf{Learning.}\label{it:full-disclosure-learning}
At the end of period $t$, the platform's posterior is $F$ conditional on $v\in[0,b_t^*)$ if no offer has been accepted. If the first acceptance occurred in period $1\leq t'\leq t$, its posterior is $F$ conditional on $v\in[b_{t'}^*,b_{t'-1}^*)$ and remains unchanged thereafter.
\end{enumerate}
\end{proposition}

Before the first purchase, the equilibrium exhibits successive skimming:
each rejection lowers the posterior's upper bound, so the valuations of the
marginal consumers and the offers both fall. A first purchase in period $t$
instead reveals
$v^*\in[b_t^*,b_{t-1}^*)$, and consumers purchase at a price of $b_t^*$ in every subsequent period.

Learning is determined by the sequence of indifferent consumers $(b_t^*)$. Patient consumers require a lower price to accept today because they can wait for future offers. Inducing the same indifferent consumer (and so the same demand) therefore requires a lower price than in the myopic benchmark. If this price reduction is proportional across valuations, the seller's revenue falls by the same proportion for every choice of demand, leaving her optimal choice unchanged. Otherwise, patience can change which valuations the seller finds most profitable to serve.

\Needspace{2\baselineskip}
{\emergencystretch=2em
With the uniform distribution, the price reduction is proportional across valuations. Hence, the sequence of indifferent consumers is independent of $\delta_B$ and equals $\{1/2,1/4,1/8,\ldots,1/2^t,\ldots\}$.\footnote{This independence of the cutoffs extends to power priors $F(v)=v^\alpha$, $\alpha>0$, and already follows from the characterization in \citet[Section~4]{SobelTakahashi1983}. Online Appendix~\ref{app:long-lived-full-disclosure} also illustrates that nontrivial learning persists when consumers are very patient for nonuniform priors.} For example, if $v^*\in[1/4,1/2)$, the first consumer rejects the first offer and accepts the second, whose price converges to zero as $\delta_B\to1$. Every seller entering in period $t>2$ then knows that the consumer's valuation lies in $[1/4,1/2)$ and charges $1/4$. Thus, even as the first purchase price approaches zero, the purchase remains informative and subsequent sellers charge a positive price.\par}

\Needspace{8\baselineskip}
\subsection{Learning beyond full disclosure}\label{Sec:LongLivedBeyondFullDisclosure}

Theorem \ref{prop:long-lived-learning} establishes two points. First, as in the case with short-lived consumers, information design expands what the platform can learn relative to full disclosure. Second, it allows valuations above the static monopoly price to be distinguished, which is impossible with short-lived consumers.

\begin{theorem}[Learning with patient consumers]\label{prop:long-lived-learning}
For every $\varepsilon>0$, there exists a threshold $\underline{\delta}_B<1$ such that, for every $\delta_B\in[\underline{\delta}_B,1)$, the platform can $\varepsilon$-learn all valuations in finite time.
\end{theorem}

\begin{figure}[htbp]
\centering
\includegraphics[width=\textwidth]{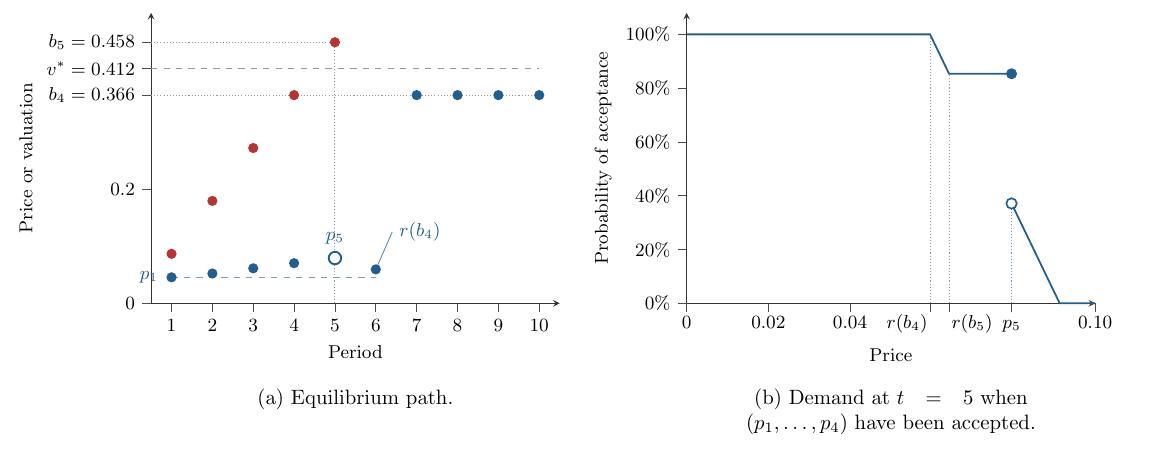}
\begin{subcaptiongroup}
\phantomcaption\label{fig:patient-learning-price-path}
\phantomcaption\label{fig:patient-learning-demand}
\end{subcaptiongroup}
\caption{\textbf{Equilibrium path and demand.} Uniform prior, $v^*=0.412$, $\delta_B=0.95$, and an information design that generates $\varepsilon$-learning with $\varepsilon=0.1$. Panel (a) shows the first ten periods. Filled blue circles mark accepted prices, the open blue circle marks the first rejected offer $p_5$, and red circles mark the marginal valuations $b_t$. Rejection identifies $v^*\in[b_4,b_5)$, where $b_4\simeq0.366$ and $b_5\simeq0.458$. The price is $r(b_4)$ in period 6 and $b_4$ thereafter. Panel (b) shows the probability of acceptance at each price, conditional on $v^*\geq b_4$.}
\label{fig:patient-learning-path-demand}
\end{figure}

Figure~\ref{fig:patient-learning-path-demand}(\subref{fig:patient-learning-price-path}) illustrates the equilibrium path. Sellers charge increasing prices $p_1<p_2<\cdots<p_{T(\delta_B)}$ until an offer is rejected or the final offer is accepted. The blue points represent these offers, while the red points represent the valuations $b_t$ of consumers indifferent between accepting $p_t$ and waiting. If $p_t$ is the first rejected price, the platform learns that $v^*\in[b_{t-1},b_t)$ when $t\geq2$, and that $v^*\in[0,b_1)$ when $t=1$. In Figure~\ref{fig:patient-learning-path-demand}(\subref{fig:patient-learning-price-path}), the first rejected price is $p_5$, which reveals that $v^*\in[b_4,b_5)$. The information design behind Theorem~\ref{prop:long-lived-learning} shapes demand so that it is highly price insensitive below $p_t$ but drops sharply when the price exceeds $p_t$. Figure~\ref{fig:patient-learning-path-demand}(\subref{fig:patient-learning-demand}) illustrates the demand faced by a seller entering in period 5 after all prices $p_1,\ldots,p_4$ have been accepted. This shape of demand makes $p_t$ optimal for the seller. The discontinuous drop in demand when the price rises above $p_t$ is not essential; the information design can be modified to generate continuous demand.

We now explain the information design that makes these prices $p_t$ incentive compatible. The construction uses a low continuation price $b_0$, induced by the message that the first offer $p_1$ was rejected. Following acceptance of $(p_1,\ldots,p_{t-1})$, a new consumer enters and the platform reveals that $v^*>b_{t-1}$. The platform now wants the seller to charge a price $p_t$ that is accepted if and only if $v^*\geq b_t$, where $b_t>b_{t-1}$ is chosen so that $b_t-b_{t-1}<\varepsilon$. Rejection would then locate the valuation within an interval shorter than $\varepsilon$. If $p_t$ is rejected, the platform reveals that $v^*\in[b_{t-1},b_t)$, and the next seller charges $r(b_{t-1})$. If this offer is also rejected, the platform sends the message ``the offer $p_1$ was rejected,'' conditional on which the next seller charges $b_0$. Writing $r(v)=(1-\delta_B)v+\delta_B b_0$ for $v\geq b_0$, the price $r(b_{t-1})$ makes a consumer with valuation $b_{t-1}$ indifferent between accepting and waiting another period to buy at $b_0$. In turn, $p_t$ must make a consumer with valuation $b_t$ indifferent between accepting today and buying at $r(b_{t-1})$ next period, i.e., $b_t-p_t=\delta_B[b_t-r(b_{t-1})]$.

To make $p_t$ optimal, the platform specifies what sellers learn following deviations. Suppose the seller charges $p>p_t$. If this offer is rejected, the platform conceals the history and sends the next seller the message ``the offer $p_1$ was rejected.'' Conditional on this message, she charges $b_0$. The prospect of buying at $b_0$ makes waiting more attractive, causing demand to drop sharply when the price rises above $p_t$. This deters the deviation.

Now consider a lower price $p\in[r(b_t),p_t)$. Following rejection, the platform sends the next seller the message ``the offer $p_1$ was rejected'' with probability $\phi$ and reports that $v^*\in[b_{t-1},b_t)$ with probability $1-\phi$. Conditional on these messages, the seller charges $b_0$ and $r(b_{t-1})$, respectively. By choosing $\phi$ so that
\[
b_t-p=\delta_B\bigl[b_t-\phi b_0-(1-\phi)r(b_{t-1})\bigr],
\]
the platform ensures that the indifferent consumer remains $b_t$, so the seller serves the same consumers at a lower price and earns less.

If the seller charges a price below $r(b_t)$ and the consumer rejects, the platform sends subsequent sellers the message ``the offer $p_1$ was rejected,'' conditional on which they charge $b_0$. This means that in period $t$, when consumers receive an offer $p<r(b_t)$, they have the same willingness to pay as in period 1. Seller $t$ faces the corresponding demand conditional on $v^*>b_{t-1}$. Among these deviations, the seller does best by charging $r(b_{t-1})$, which every remaining consumer accepts. Choosing $b_t$ sufficiently close to $b_{t-1}$ ensures that almost every remaining consumer accepts $p_t$. Since $p_t>r(b_{t-1})$, the seller's expected profit can then be made greater than $r(b_{t-1})$. The platform can therefore deter these deviations while ensuring $b_t-b_{t-1}<\varepsilon$.

\Needspace{6\baselineskip}
Repeating this construction after each acceptance yields a finite sequence of offers that partitions the valuation range into intervals shorter than $\varepsilon$. The first rejection, or acceptance of the final offer, identifies the interval containing $v^*$. The resulting equilibrium has stationary and monotone consumer strategies. From some finite date onward, each seller earns at least $v^*-\varepsilon$. Section~\ref{Sec:WelfareAttainable} shows how to choose the learning phase so that its discounted cost also vanishes as patience increases.

\subsubsection{Moderately patient consumers}\label{sec:moderately patient}

Theorem~\ref{prop:long-lived-learning} establishes learning throughout the support when consumers are sufficiently patient. In Online Appendix~\ref{app:moderately patient}, we extend the result to every $\delta_B\in(0,1)$: for every $\varepsilon>0$, there exists a finite date by which the platform can $\varepsilon$-learn all valuations in $[0,1]$.

In the construction above, a high $\delta_B$ ensures that the initial interval $[0,b_1)$ is shorter than $\varepsilon$. For less patient consumers, we add an initial stage of decreasing offers. Prices and acceptance cutoffs are chosen jointly so that each offer is optimal for the seller, and the final cutoff is below $\varepsilon$. If the initial consumer rejects every offer, the valuation is already learned. Otherwise, his first purchase identifies an interval between two consecutive cutoffs, and a new consumer enters. Within that interval, we can use the construction used in Theorem~\ref{prop:long-lived-learning} to obtain $\varepsilon$-learning.

\section{Consumer and producer surplus}\label{Sec:WelfareAttainable}\label{Sec:WelfareImplications}

In this section, we characterize the combinations of consumer and producer surplus that the platform can attain in the one-characteristic environment. The platform discounts future surplus with factor $\delta\in(0,1)$, and we focus on the attainable outcomes as $\delta\uparrow1$. We analyze environments with short-lived and long-lived consumers, setting $\delta_B=\delta$ in the latter.

\Needspace{8\baselineskip}
Fix an information design $\mathcal M$ and an induced equilibrium. Let $a_t$ indicate whether trade occurs in period $t$, and let $p_t$ denote the price. Discounted producer and consumer surplus are
\[
\begin{aligned}
\mathrm{PS}_\delta(\mathcal M)
&=(1-\delta)\sum_{t\geq1}\delta^{t-1}\mathbb E[a_t p_t],\\
\mathrm{CS}_\delta(\mathcal M)
&=(1-\delta)\sum_{t\geq1}\delta^{t-1}\mathbb E[a_t(v-p_t)].
\end{aligned}
\]
Expectations are taken over $v$, the information design, and any equilibrium randomization. The factor $1-\delta$ expresses welfare as discounted average surplus per period. For a fixed induced payoff sequence, discounted average surplus $X_\delta(\mathcal M)$, $X\in\{\mathrm{PS},\mathrm{CS}\}$, converges to the sequence's long-run (Ces\`aro) average as $\delta\uparrow1$, whenever that average exists. Because marginal cost is zero, the maximum ex ante expected total surplus in any period is $\mathbb E[v]$, attained when trade always occurs.

Before play, the platform may publicly randomize over finitely many information designs, independently of $v$. Fix an induced equilibrium for each design, restricted to be stationary when consumers are long lived.

\begin{definition}[Attainable outcomes]\label{def:attainable-surplus}
An outcome $(P,C)$ consists of producer surplus $P$ and consumer surplus $C$. An outcome $(P,C)$ is \emph{asymptotically attainable} if there is a family of finite lotteries over information designs $\{\pi_\delta\}$ satisfying
\[
\lim_{\delta\uparrow1}
\mathbb E|_{\mathcal M\sim\pi_\delta}
\left[\bigl(\mathrm{PS}_\delta(\mathcal M),
\mathrm{CS}_\delta(\mathcal M)\bigr)\right]
=(P,C).
\]
\end{definition}

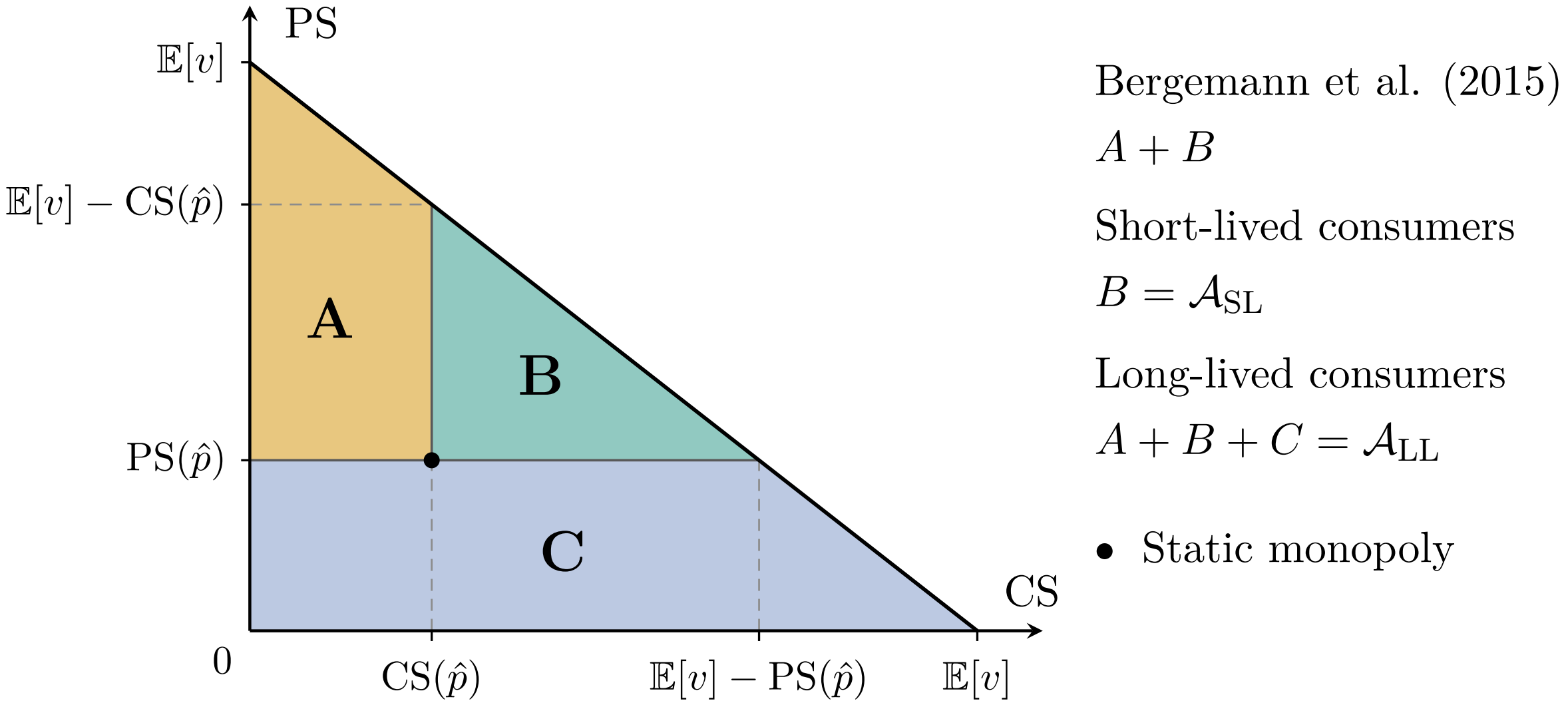
\begin{figure}[htbp]
\centering
\resizebox{0.98\textwidth}{!}{\begingroup
\definecolor{SurplusA}{HTML}{E8C77F}
\definecolor{SurplusB}{HTML}{91C9C1}
\definecolor{SurplusC}{HTML}{BCC9E2}
\begin{tikzpicture}[
  x=6.4cm,y=5cm,
  every node/.style={text=black},
  ticklabel/.style={font=\fontsize{10}{12}\selectfont,inner sep=2pt},
  regionlabel/.style={font=\large\bfseries},
  legendlabel/.style={anchor=west,align=left,font=\small,inner sep=0pt},
  guide/.style={black!45,densely dashed,line width=0.45pt}
]
  \coordinate (O) at (0,0);
  \coordinate (M) at (0.25,0.30);
  \coordinate (U) at (0.25,0.75);
  \coordinate (R) at (0.70,0.30);

  \fill[SurplusC] (O) -- (1,0) -- (R) -- (0,0.30) -- cycle;
  \fill[SurplusA] (0,0.30) -- (M) -- (U) -- (0,1) -- cycle;
  \fill[SurplusB] (M) -- (R) -- (U) -- cycle;

  \draw[guide] (0,0.75) -- (U);
  \draw[guide] (0.25,0) -- (M);
  \draw[guide] (0.70,0) -- (R);
  \draw[black!65,line width=0.6pt] (0,0.30) -- (R);
  \draw[black!65,line width=0.6pt] (M) -- (U);
  \draw[black,line width=0.95pt] (0,1) -- (1,0);
  \draw[black,line width=0.75pt,->,>=stealth] (O) -- (1.09,0);
  \draw[black,line width=0.75pt,->,>=stealth] (O) -- (0,1.10);

  \node[regionlabel] at (0.11,0.55) {A};
  \node[regionlabel] at (0.40,0.45) {B};
  \node[regionlabel] at (0.43,0.14) {C};
  \fill[black] (M) circle[radius=2pt];

  \foreach \x in {0.25,0.70,1}
    \draw[black,line width=0.55pt] (\x,0) -- (\x,-0.018);
  \foreach \y in {0.30,0.75,1}
    \draw[black,line width=0.55pt] (0,\y) -- (-0.012,\y);
  \node[ticklabel,anchor=north east] at (-0.012,-0.015) {$0$};
  \node[ticklabel,anchor=east] at (-0.02,1) {$\mathbb E[v]$};
  \node[ticklabel,anchor=east] at (-0.02,0.75)
    {$\mathbb E[v]-\mathrm{CS}(\hat p)$};
  \node[ticklabel,anchor=east] at (-0.02,0.30)
    {$\mathrm{PS}(\hat p)$};
  \node[ticklabel,anchor=north] at (0.25,-0.035)
    {$\mathrm{CS}(\hat p)$};
  \node[ticklabel,anchor=north] at (0.70,-0.035)
    {$\mathbb E[v]-\mathrm{PS}(\hat p)$};
  \node[ticklabel,anchor=north] at (1,-0.035) {$\mathbb E[v]$};
  \node[font=\small,anchor=west] at (0.025,1.07) {$\mathrm{PS}$};
  \node[font=\small,anchor=south] at (1.075,0.015) {$\mathrm{CS}$};

  \node[legendlabel] at (1.16,0.91)
    {Bergemann et al. (2015)\\[3pt]$A+B$};
  \node[legendlabel] at (1.16,0.65)
    {Short-lived consumers\\[3pt]$B=\mathcal A_{\mathrm{SL}}$};
  \node[legendlabel] at (1.16,0.39)
    {Long-lived consumers\\[3pt]$A+B+C=\mathcal A_{\mathrm{LL}}$};
  \fill[black] (1.175,0.14) circle[radius=2pt];
  \node[legendlabel] at (1.225,0.14) {Static monopoly};
\end{tikzpicture}
\endgroup}
\caption{\textbf{Attainable consumer and producer surplus.} Schematic comparison with the informed-platform benchmark of \citet{bergemann2015limits}. The black dot is the static monopoly outcome, and the diagonal is $\mathrm{PS}+\mathrm{CS}=\mathbb E[v]$. The dynamic sets are limiting outcomes as $\delta\uparrow1$, with $\delta_B=\delta$ for long-lived consumers.}
\label{fig:attainable-surplus-regions}
\end{figure}

A useful benchmark is the set of attainable outcomes with static information design when the platform observes the realized valuation $v^*$ from the outset; surplus is still evaluated ex ante over $v$. Let $\hat p$ be the static monopoly price, and let $\mathrm{PS}(\hat p)$ and $\mathrm{CS}(\hat p)$ be the corresponding static producer and consumer surplus. In this informed-platform benchmark, \citet{bergemann2015limits} show that every nonnegative surplus pair with total surplus no greater than $\mathbb E[v]$ and producer surplus at least $\mathrm{PS}(\hat p)$ is attainable. This set is region $A+B$ in Figure~\ref{fig:attainable-surplus-regions}.

The next result characterizes attainable outcomes when the platform uses information design to learn $v^*$. Let $\mathcal A_{\mathrm{SL}}$ and $\mathcal A_{\mathrm{LL}}$ denote the sets of asymptotically attainable outcomes with short-lived and long-lived consumers, respectively.

\Needspace{14\baselineskip}

\begin{theorem}[Attainable surplus outcomes]\label{prop:attainable-surplus}\label{prop:welfare}
\leavevmode\par
\begin{enumerate}
\item \textbf{Short-lived consumers.}
\[
\mathcal A_{\mathrm{SL}}
=\left\{(P,C):
P\geq\mathrm{PS}(\hat p),\quad
C\geq\mathrm{CS}(\hat p),\quad
P+C\leq\mathbb E[v]\right\}.
\]
\item \textbf{Long-lived consumers.} 
\[
\mathcal A_{\mathrm{LL}}
=\left\{(P,C):P\geq0,\quad C\geq0,\quad P+C\leq\mathbb E[v]\right\}.
\]
\end{enumerate}
\end{theorem}

With short-lived consumers, every information design leaves each side at least its static monopoly surplus. Sellers can ignore the platform's message and charge $\hat p$, guaranteeing expected profit $\mathrm{PS}(\hat p)$. Consumers retain at least $\mathrm{CS}(\hat p)$ because no design can induce a price above $\hat p$. Together with the total-surplus bound, these restrictions define the triangle in part~(i). This is region $B$ in Figure~\ref{fig:attainable-surplus-regions}.%

Three constructions attain its vertices. Concealing the history gives the static outcome $(\mathrm{PS}(\hat p),\mathrm{CS}(\hat p))$.

To maximize producer surplus, the platform first learns valuations below $\hat p$ arbitrarily precisely and then reveals the learned intervals. Sellers charge close to the valuation below $\hat p$, while higher valuations remain pooled and pay $\hat p$. Since learning below $\hat p$ takes finite time for any given precision, this yields $(\mathbb E[v]-\mathrm{CS}(\hat p),\mathrm{CS}(\hat p))$ in the limit.

To maximize consumer surplus, the platform first learns valuations below $\hat p$ and then uses the learned distribution to induce efficient trade while leaving sellers their static monopoly profit. The design extends the uniform-profit segmentation of \citet{bergemann2015limits} and yields $(\mathrm{PS}(\hat p),\mathbb E[v]-\mathrm{PS}(\hat p))$. Public randomization over these three designs attains every point in the triangle. Region $A$ in Figure~\ref{fig:attainable-surplus-regions} thus identifies the surplus outcomes lost when the platform must learn valuations from short-lived consumers' purchases.

With long-lived consumers, neither side's static monopoly surplus remains a lower bound. Only nonnegativity and the total-surplus bound remain, defining the triangle in part~(ii). This is region $A+B+C$ in Figure~\ref{fig:attainable-surplus-regions}.

To see why, consider first the no-disclosure policy of Proposition~\ref{prop:no-disclosure-equilibrium} in Appendix~\ref{app:welfare-long-lived}. There is a stationary equilibrium in which sellers charge a constant price over time. Consumers can reject a higher offer and wait for the equilibrium price from the next seller. As consumers become patient, this option makes price increases less profitable, and the lowest possible equilibrium price converges to zero, yielding $(0,\mathbb E[v])$.

Second, the platform can use the information design constructed in Theorem~\ref{prop:long-lived-learning} to $\varepsilon$-learn $v^*$. For any fixed $\varepsilon$ and sufficiently high $\delta$, there is a finite date $T_\varepsilon(\delta)$ after which every seller earns at least $v^*-\varepsilon$. Although this date may increase as $\delta\uparrow1$, the proof of Theorem~\ref{prop:attainable-surplus}(ii) in Appendix~\ref{app:welfare-long-lived} shows that it grows at most logarithmically in $1/(1-\delta)$ for each fixed precision. The learning phase is therefore short enough that its discounted cost vanishes. Letting $\varepsilon$ decrease sufficiently slowly as $\delta\uparrow1$ yields $(\mathbb E[v],0)$.

\Needspace{3\baselineskip}
Finally, the platform can make both surpluses vanish by sustaining a constant price that approaches one. It conceals histories along the equilibrium path. Following rejection of a lower offer, it sometimes switches to full disclosure, with a probability that depends on the rejected offer. The prospect of low future prices makes consumers excluded by the prescribed price unwilling to accept moderate discounts, while larger discounts leave sellers too little profit. Sellers therefore prefer the prescribed price. As consumers become patient, almost all valuations are excluded from trade, and both surpluses converge to zero. The formal construction is given in Proposition~\ref{prop:vanishing-surplus-equilibrium} in Appendix~\ref{app:welfare-long-lived}.

Public randomization over these three designs can yield, in expectation, any outcome in the triangle characterized in part~(ii). With long-lived consumers, information design thus recovers region $A$ and expands the attainable set beyond the static informed-platform benchmark to include region $C$. By shaping the option to wait, the platform can attain any division of efficient surplus, as well as any lower total surplus and its division between the two sides.\footnote{\citet[Section~5.3, Proposition~1]{MakrisRenou2023} obtain a related surplus characterization with a fully informed mediator using multistage information design. In their bilateral-trade model, the buyer is initially uninformed about his valuation; the mediator can inform the seller before the offer and the buyer after observing it. Their surplus triangle approaches the one above as the lowest possible valuation tends to zero.}

\section{Concluding remarks}\label{Sec:ConcludingRemarks}

\begingroup
\interfootnotelinepenalty=10000

We show how a platform's disclosure choices determine what it can learn from consumers' purchases. With short-lived consumers, learning is limited by sellers' pricing incentives. With long-lived consumers, disclosure also shapes the value of waiting and permits learning throughout the valuation range. These differences determine the surplus divisions the platform can attain. We now position our paper in the literature.

\subsection{Dynamic Persuasion}

Dynamic persuasion studies how a designer discloses information about an unknown state $\omega$ to influence agents' actions over time. The designer starts from a prior, observes actions $a$, and receives signals whose distribution $\rho(\cdot\mid a,\omega)$ may depend on those actions. An information design specifies, after each history, recommendations that Bayesian agents are willing to follow.

Most of the dynamic persuasion literature focuses on two scenarios. In the first one, the designer receives a fully informative signal about the state at the outset. In the second scenario, signals arrive over time but do not depend on the agent's actions, i.e., $\rho(\cdot\mid a,\omega)=\rho(\cdot\mid\omega)$. Examples include \citet{Ely2017Beeps}, \citet{ArieliEtAl2024Persuading}, and \citet{RenaultSolanVieille2017}, who study myopic agents, as well as \citet{Ball2023}, \citet{ElySzydlowski2020}, \citet{KohSanguanmoo2022}, \citet{OrlovSkrzypaczZryumov2020}, \citet{Smolin2021}, and \citet{ZhaoEtAl2024}, who study long-lived agents.\footnote{Relatedly, \citet{RenouVenel2025} compare information structures in discounted decision problems, including problems in which actions affect future information.}

In our model, the designer is a platform that learns about demand by influencing sellers' prices. Its disclosures induce prices that make consumers' purchase decisions more informative, allowing the platform to learn more and shape later prices more effectively. Several papers also study the interaction between disclosure and information generation. \citet{CheHorner2018}, \citet{ImmorlicaEtAl2020} and \citet{KremerMansourPerry2014} study how recommendations induce a sequence of myopic agents to experiment. \citet{KohLi2025} study how disclosure promotes social learning across actions when agents have heterogeneous preferences, while \citet{KnoepfleSalmi2024} study how the timing of evidence disclosure affects forward-looking agents' adoption decisions. Our paper focuses on the limits to learning consumers' valuations when a platform influences prices through information disclosure.\footnote{See \citet{fudenberg2006behavior} for a survey of behavior-based price discrimination and customer recognition. For direct price experimentation by a monopolist facing demand uncertainty, see \citet{Rothschild1974}.} Despite the different applications and methods of analysis, these papers all examine how disclosure affects the generation of new information. We expect future research to further explore these feedback loops between persuasion and data collection.

\subsection{Price Discrimination and Endogenous Information}

Closer to applications, our work is inspired by research on how the information available before trade can be used to shape market outcomes (see, among others, \citealp{bergemann2015limits,RoeslerSzentes2017,ArmstrongZhou2019,ElliottEtAl2022Segmentation,IchihashiSmolin2022,Yang2022}).\footnote{A separate branch of the literature on consumer privacy examines additional welfare implications of platforms' capacity to record users' online activity---implications that go beyond price discrimination. Examples include \citet{AcemogluEtAl2023Manipulation} and \citet{FainmesserGaleottiMomot2023Privacy}; see \citet{GoldfarbQue2023} for a survey.}  We endogenize the intermediary's information acquisition and characterize how its interaction with disclosure shapes attainable consumer and producer surplus.

Other papers examine consumers' strategic incentives when their behavior or disclosures reveal information to sellers or platforms, as well as the design of institutions that govern its collection and aggregation (see, among others, \citealp{conitzer2012hide,BonattiCisternas2020,Ichihashi2023DynamicPrivacy,BergemannBonattiGan2022,DovalSkreta2023}). We complement this literature by characterizing how much a platform can learn from purchase decisions when it controls the information disclosed to sellers, and how consumers' option to wait changes both learning and attainable surplus.

In this literature, \citet{AliLewisVasserman2022} study whether consumers benefit from disclosing verifiable information about their valuations when sellers can price discriminate. They show the existence of an equilibrium that replicates our full-disclosure outcome with one characteristic and short-lived consumers (see the discussion in Section~\ref{Sec:ShortLivedFullDisclosure}). Both their construction and ours use intervals of valuations within which the seller prefers to serve every consumer.\footnote{Specifically, these are the intervals $[\widehat p_t,\widehat p_{t-1}]$, with $\widehat p_t$ defined in \eqref{eq:short-lived-full-disclosure-price-sequence}.} In their model, this prompts consumers in each interval to disclose truthfully, while disclosing lower valuations is discouraged by appropriate off-equilibrium beliefs.
\par\endgroup

\bibliographystyle{abbrvnat}
\bibliography{citations_measurability_note, citations, citations_intro, citations_section4}

\newpage
\begin{appendices}

\section*{Appendix}

\section{Short-lived consumers}\label{app:main-learning}

\begingroup
\setdisplayskipstretch{0.65}
\displaywidowpenalty=10000
\setlist[enumerate,1]{label=\arabic*.,ref=\arabic*}
\subsection{Proof of Theorem~\ref{thm:main-learning}}\label{app:proof-main-learning}

\subsection*{Proof of part (i) of Theorem~\ref{thm:main-learning}}

\label{sec:prelim-obs}
{We start with a preliminary observation, stated in Lemma~\ref{prop-prelim-result-affiliation}, that we use to prove part (i). Under affiliation, raising the lower and upper endpoints of the conditioning valuation intervals weakly increases the optimal price for every characteristic.}
Let  $(I'_{c},I_{c})$ be two intervals in $[0,1]$. We write 
$I'_c\succeq I_c$ if $\sup I_c' \geq \sup I_c$ and $\inf I_c' \geq \inf I_c$.

\begin{lemma}\label{prop-prelim-result-affiliation}
If  $I'_{\tilde{c}} \succeq I_{\tilde{c}}$ for all $\tilde{c} \in {\mathcal C}$, then for all $c \in {\mathcal C}$, 
\begin{align*}
p_c':=\arg\max_{\tilde{p}_c} \tilde{p}_c \mathbb{P}_{f}(v_c\geq \tilde{p}_c\mid  v_{\tilde{c}}\in I'_{\tilde{c}}, \forall \tilde{c}) \geq p_c:=\arg\max_{\tilde{p}_c} \tilde{p}_c \mathbb{P}_{f}(v_c\geq \tilde{p}_c\mid v_{\tilde{c}}\in I_{\tilde{c}}, \forall \tilde{c}).
\end{align*}
\end{lemma}
Recall that the $\arg\max$ are  unique as a consequence of the log-concavity of $f$. 

\begin{proof}

\begingroup

Set $a:=\inf I_c$, $b:=\sup I_c$, $a':=\inf I'_c$, and $b':=\sup I'_c$. Since $I'_c\succeq I_c$, we have $a'\geq a$ and $b'\geq b$. The optimal prices lie in $[a,b)$ and $[a',b')$, respectively. Thus, if $a'\geq b$, the result is immediate. Suppose $a'<b$.
\par
\endgroup

\begingroup

\textit{Step 1: Affiliation orders the conditional densities.} Let $I_{-c}:=\prod_{\tilde c\ne c}I_{\tilde c}$ and define $I'_{-c}$ analogously. Define the unnormalized conditional densities
\[
f(v_c,I_{-c}):=\int_{I_{-c}}f(v_c,v_{-c})\,dv_{-c},
\qquad
f(v_c,I'_{-c}):=\int_{I'_{-c}}f(v_c,v_{-c})\,dv_{-c}.
\]
Note that the map $(v_{\tilde c},I_{\tilde c})\mapsto\indic_{I_{\tilde c}}(v_{\tilde c})$ is log-supermodular with respect to the orders $(\geq,\succeq)$. Since $f$ is affiliated, closure under products and integration implies that the map $(v_c,I_{-c})\mapsto f(v_c,I_{-c})$ is also log-supermodular \citep{KarlinRinott1980}. Therefore, $I'_{-c}\succeq I_{-c}$ implies that $r(v_c):=f(v_c,I'_{-c})/f(v_c,I_{-c})$ is increasing in $v_c$.
\par
\endgroup

\begingroup
\sloppy

\textit{Step 2: The ratio of demands is increasing in price.} For $p\in[a',b)$, the ratio of conditional demands equals a positive constant independent of $p$ times $R(p):=\int_p^{b'}f(v_c,I'_{-c})\,dv_c\big/\int_p^b f(v_c,I_{-c})\,dv_c$.
The sign of $R'(p)$ is the sign of
\[
\int_p^b [r(v_c)-r(p)]f(v_c,I_{-c})\,dv_c
+\int_b^{b'}r(v_c)f(v_c,I_{-c})\,dv_c,
\]
which is nonnegative because $r$ is increasing. Hence $R$ is increasing.
\par
\endgroup

\begingroup

\textit{Step 3: The optimal price is higher under the intervals $(I'_{\tilde c})_{\tilde c}$.} Let $\Pi(p)$ and $\Pi'(p)$ denote the seller's profits conditional on the original and primed intervals, respectively. For $p\in[a',b)$, we have $\Pi'(p)=K R(p)\Pi(p)$, where $K>0$ is independent of $p$.

Suppose, toward a contradiction, that $p'_c<p_c$. Both prices lie in $[a',b)$, and uniqueness of the optimum under the original intervals gives $\Pi(p_c)>\Pi(p'_c)>0$. Since $R$ is increasing,
\[
\frac{\Pi'(p_c)}{\Pi'(p'_c)}
=\frac{R(p_c)}{R(p'_c)}\frac{\Pi(p_c)}{\Pi(p'_c)}>1,
\]
contradicting the optimality of $p'_c$. Therefore, $p'_c\geq p_c$.
\par
\endgroup
\end{proof}

\noindent\textit{We now prove part (i).} For every history $h^{t-1}$, let
\[
I_c(h^{t-1})
:=
\bigl[
\sup\{p_s:a_s=1,\ c_s=c\},
\inf\{p_s:a_s=0,\ c_s=c\}
\bigr)\cap[0,1]
\]
be the interval of valuations $v_c$ consistent with $h^{t-1}$, with the conventions that the supremum of the empty set is $-\infty$ and the infimum of the empty set is $+\infty$.

We first establish a property of the upper orthant $[p^\infty,1]^C$. For every characteristic $c$, define
\[
\Pi_c^\infty(p)
:=
p\mathbb P_f\!\left(
v_c\geq p
\,\middle|\,
v_{c'}\geq p^\infty\ \text{for every }c'\in\mathcal C
\right).
\]
By \eqref{eq:mixed-price-iteration} and \eqref{eq:p-infinity}, continuity of conditional demand and the maximum theorem imply that $p^\infty=\argmax_{p\geq p^\infty}\Pi_c^\infty(p)$ for every $c\in\mathcal C$.
Conditional on the upper orthant, demand equals one at every $p\leq p^\infty$. Hence, $p^\infty$ also maximizes $\Pi_c^\infty$ over all $p\in[0,1]$.

We now prove by induction that no seller posts a price above $p^\infty$. Suppose that all prices posted before period $t$ are weakly below $p^\infty$. This holds when $t=1$ because no prices have yet been posted. It follows that, for every history $h^{t-1}$ and every characteristic $c'$, {$[p^\infty,1]\succeq I_{c'}(h^{t-1})$.}

For almost every message $m_t$ under the induced message distribution, Bayesian conditioning gives the following representation of the seller’s expected profit from posting $p$ 
\begin{align}
\Pi_t(p\mid m_t)
&=
\sum_{c\in\mathcal C}
\int_{H^{t-1}}
p\mathbb P_{\mathcal M}\!\left(
v_c\geq p
\,\middle|\,
h^{t-1},c_t=c,m_t
\right)
\,d\mathbb P_{\mathcal M}\!\left(
h^{t-1},c_t=c
\,\middle|\,
m_t
\right).
\label{eq:alternative-mixture-profit}
\end{align}
For every pair $(c,h^{t-1})$ in the support of the conditional distribution in \eqref{eq:alternative-mixture-profit}, Bayesian consistency gives
\[
\mathbb P_{\mathcal M}\!\left(
v_c\geq p
\,\middle|\,
h^{t-1},c_t=c,m_t
\right)
=
\mathbb P_f\!\left(
v_c\geq p
\,\middle|\,
v_{c'}\in I_{c'}(h^{t-1})\ \text{for every }c'
\right).
\]
Lemma \ref{prop-prelim-result-affiliation} and
$[p^\infty,1]\succeq I_{c'}(h^{t-1})$ for every $c'$ therefore imply that
\[
{\argmax_p p\mathbb P_{\mathcal M}\!\left(v_c\geq p\,\middle|\,h^{t-1},c_t=c,m_t\right)\leq\argmax_p\Pi_c^\infty(p)=p^\infty.}
\]

Log-concavity implies that each component profit $p \mapsto p\mathbb P_{\mathcal M}\!\left(
v_c\geq p
\,\middle|\,
h^{t-1},c_t=c,m_t
\right)$ 
in \eqref{eq:alternative-mixture-profit} is single-peaked and has a unique maximizer. Since that maximizer is weakly below $p^\infty$, each component is nonincreasing above $p^\infty$ and strictly decreasing wherever its demand is positive. Consequently, for every $p>p^\infty$ such that $\Pi_t(p\mid m_t)>0$, {it holds that $\Pi_t(p\mid m_t)<\Pi_t(p^\infty\mid m_t)$.}

If instead $\Pi_t(p\mid m_t)=0$, then $p$ cannot be optimal because the seller can obtain strictly positive profit at some lower price. Thus, no price strictly above $p^\infty$ can be optimal. The argument applies to every message $m_t$ with positive probability and completes the induction.

It follows that consumers are never offered a price above $p^\infty$. Fix $c\in\mathcal C$ and two valuation profiles $\mathbf v^*,\widehat{\mathbf v}^*\in V^C$ such that $v_{c'}^*=\hat v_{c'}^*$ for every $c'\neq c$, $v_c^*,\hat v_c^*\in[p^\infty,1]$, and $v_c^*\neq\hat v_c^*$.
Under both valuation profiles, consumers with characteristic $c$ accept every price, while consumers with every other characteristic make the same purchase decision because their valuations are unchanged. The two profiles therefore induce the same distribution over histories under every information design.

\subsection*{Proof of Part (ii) of Theorem \ref{thm:main-learning}}

We provide a roadmap of the proof.
\begin{enumerate}
\item We introduce some notation and establish two preliminary lemmas, Lemmas~\ref{claim:limit} and~\ref{claim:mixture}, that are used in the subsequent constructions.

\item We consider a single characteristic $c$ and construct an information design $\mathcal M_c^*$ that guarantees $\varepsilon$-learning of all valuations in $[0,p_c^1)$ in finite time, where $p_c^1$ is the initial monopoly price defined in \eqref{eq:mixed-price-iteration} of the main text. This result is summarized in Proposition~\ref{prop:learning-c}.

\item We consider multiple characteristics and construct an information design $\mathcal M_{I,c^*}^{**}$ that extends the learning result from one characteristic to multiple characteristics. This result is summarized in Proposition~\ref{prop:learning-max}.

\item We construct a grand mechanism that uses these two information designs over finitely many blocks, following the increasing threshold sequence $(p^k)$ defined in \eqref{eq:mixed-price-iteration}--\eqref{eq:common-price-iteration} of the main text, and repeats this sequence of blocks.

\item We show that the grand mechanism achieves the learning claimed in part (ii) of Theorem~\ref{thm:main-learning}.
\end{enumerate}

\medskip

\paragraph*{1. Notation and Preliminary Results}\label{sec:1.3.a}
Throughout, we write $\mathbb{P}_f$ for the probability over the Borel sets of $[0,1]^C$ induced by $f$,  and $\mathbb{P}$ for the probability over histories induced by the mechanism and the strategies of the short-lived sellers and consumers. We write $I$ for a  product of non-empty intervals $\prod_{c'\in\mathcal C}I_{c'}$ and  let
$F_I:=F(\,\cdot\mid\mathbf v\in I)$. Fix $c\in\mathcal C$ and  let $F_{I,c}$ and $f_{I,c}$ denote,
respectively, the marginal distribution and density of $v_c$ under $F_I$. When $I=[0,1]^C$, we have $F_I=F$. \medskip

To start with, observe that the unnormalized density
\[
v_c\longmapsto
\int_{\prod_{c'\neq c}I_{c'}}f(v_c,v_{-c})\,dv_{-c}
\]
is log-concave by the Pr\'ekopa--Leindler inequality. It follows that its restriction to $I_c$
and $f_{I,c}$ are also log-concave. 
\medskip 

We let $D_{I,c}(p)$ be the demand at $p$: $D_{I,c}(p)=0$ for $p\geq\sup I_c$, $D_{I,c}(p)=1$ for $p\leq\inf I_c$, and, for $p\in I_c$,
\[
D_{I,c}(p)=\frac{F_{I,c}(\sup I_c)-F_{I,c}(p)}{F_{I,c}(\sup I_c)-F_{I,c}(\inf I_c)}.
\]

Notice that $\argmax_{p \in [0,1]} p D_{I,c}(p)$ is single-valued (because of log-concavity of $f_{I,c}$). 

\medskip

Set $p_{I,c}^0= 1$ and define inductively for all $k \geq 1$: 
\begin{equation}\label{eq:posterior-rectangle-monopoly-price}
p^k_{I,c}
:=\argmax_{p\in[0,1]}p D_{I \cap [0, p^{k-1}_{I,c}],c}(p),
\end{equation}
where we slightly abuse notation and write $I \cap [0, p^{k-1}_{I,c}]$ for the product of intervals $\prod_{c' \neq c}I_{c'} \times (I_c \cap  [0, p^{k-1}_{I,c}])$. Once $p^k_{I,c}=\inf I_c$, keep the sequence constant. Again, log-concavity implies that the maximizers  are unique. Clearly, $(p_{I,c}^{k})_k$ is a decreasing sequence of elements in $[\inf I_c, \sup I_c]$, hence admits a limit.  {We establish two lemmas concerning the conditional marginal distribution $F_{I,c}$. Lemma~\ref{claim:limit} is used in the proof of Proposition~\ref{prop:learning-c}. Lemma~\ref{claim:mixture} is used both in that proof and in the construction of the grand mechanism.}

\begin{lemma}\label{claim:limit}
The limit $\lim_{k \rightarrow \infty}p_{I,c}^{k}=\inf I_c$.  
\end{lemma}

\begin{proof}[Proof of Lemma \ref{claim:limit}]
By contradiction, suppose that $\lim_{k \rightarrow \infty}p_{I,c}^{k}= \ell > \inf I_c$. Choose $p \in (\inf I_c,\ell)$. From the optimality of $p_{I,c}^{k}$, we have 
\begin{align*}
p_{I,c}^{k}D_{I \cap [0, p^{k-1}_{I,c}],c}(p_{I,c}^k) \geq p D_{I \cap [0, p^{k-1}_{I,c}],c}(p),
\end{align*}
for all $k$.  Taking  {limits} on both sides, we have that $0 \geq p {D_{I\cap[0,\ell],c}(p)}$. Since $p$ and $f$ are strictly positive, $p {D_{I\cap[0,\ell],c}(p)}>0$, hence a contradiction. 
\end{proof}

\begin{lemma}\label{claim:mixture}
For each $k$ such that $p^k_{I,c}>\inf I_c$ and $\widehat{p} \in [p_{I,c}^{k+1},p_{I,c}^k]$, there exists $\mu \in \left[\frac{\mathbb{P}_{f_{I,c}}(I_c \cap  [0, p^{k}_{I,c}])}{\mathbb{P}_{f_{I,c}}(I_c \cap  [0, p^{k}_{I,c}]) +\mathbb{P}_{f_{I,c}}(I_c \cap  [p^{k}_{I,c}, p^{k-1}_{I,c}]) },1\right]$ such that 
\begin{align*}
\{\widehat{p}\}= \argmax_{p \in [0,1]}p \left[\mu D_{I \cap  [0, p^{k}_{I,c}],c} (p) + (1-\mu) D_{I \cap  [p^{k}_{I,c}, p^{k-1}_{I,c}] ,c} (p)\right].
\end{align*}
\end{lemma}

\begin{proof}[Proof of Lemma \ref{claim:mixture}]  Observe that it is never optimal to price above $p^{k}_{I,c}$ since $p_{I,c}^{k}$ is the optimal price when facing the demand $D_{I \cap  [0, p^{k-1}_{I,c}] ,c}$ and, therefore, when facing the demand $D_{I \cap  [p^{k}_{I,c}, p^{k-1}_{I,c}] ,c}$.   {Thus, we can restrict attention to prices $p\in[0,p_{I,c}^k]$. At these prices, $D_{I\cap[p_{I,c}^k,p_{I,c}^{k-1}],c}(p)=1$.}
 {For $\inf I_c<p<p_{I,c}^k$, the derivative is:} 
\begin{align*}
&1-\frac{\mu}{F_{I,c}(p^k_{I,c})}[F_{I,c}(p) + p f_{I,c}(p)] \\
&\qquad= 1 -\frac{\mu}{F_{I,c}(p^k_{I,c})}+ \frac{\mu}{F_{I,c}(p^k_{I,c})}\left[(1-F_{I,c}(p))\left(1-\frac{pf_{I,c}(p)}{1-F_{I,c}(p)}\right)\right].
\end{align*}
Its  {left-hand limit} at $p_{I,c}^k$ is equal to $1-\mu F_{I,c}(p^{k-1}_{I,c})/F_{I,c}(p^{k}_{I,c})$
since ${F_{I,c}}(p^{k-1}_{I,c}) - {F_{I,c}}(p^{k}_{I,c}) - p^{k}_{I,c}f_{I,c}(p^{k}_{I,c})=0$ -- the first-order condition for the optimality of $p_{I,c}^k$. 
Thus, at $\mu= \frac{{F_{I,c}}(p^{k}_{I,c})}{{F_{I,c}}(p^{k-1}_{I,c})}$, its value is zero and it is strictly negative for larger values of $\mu$.

{For $\inf I_c<p\leq p_{I,c}^k\leq p_{I,c}^1$,}
\[{1-\frac{pf_{I,c}(p)}{1-F_{I,c}(p)}\geq0.}\]
{By log-concavity of $f_{I,c}$, the derivative is strictly decreasing on $(\inf I_c,p_{I,c}^k)$. Below $\inf I_c$, profit equals $p$. Thus, there is a unique maximizer for each $\mu$, possibly at the lower endpoint $\inf I_c$.} From  {Berge's} maximum theorem, the maximizer is continuous in $\mu$, taking value $p_{I,c}^{k+1}$ (resp., $p_{I,c}^{k} $) at $\mu =1$ (resp., $\mu=\frac{{F_{I,c}}(p^{k}_{I,c})}{{F_{I,c}}(p^{k-1}_{I,c})}$).\end{proof}

\noindent{\textbf{2. Single Characteristic and Design $\mathcal M_c^*$.} We now consider an environment with a single characteristic $c$ and valuation distribution $F_{I,c}$. We construct an information design $\mathcal M_c^*$ that learns valuations below the initial monopoly price $p^1_{I,c}$ with arbitrary precision in finite time. The design $\mathcal M_c^*$ induces sellers to offer a finite grid of prices $\widehat p_1<\cdots<\widehat p_N<p^1_{I,c}$. Recall that $(p^k_{I,c})_k$, defined in \eqref{eq:posterior-rectangle-monopoly-price}, is the decreasing sequence of monopoly prices following successive rejections. To induce prices in $[p^{k+1}_{I,c},p^k_{I,c}]$, the platform mixes the posteriors following acceptance and rejection of $p^k_{I,c}$, conditional on rejection of $p^{k-1}_{I,c}$. The higher the probability assigned to acceptance, the closer the induced price is to $p^k_{I,c}$.\par}\medskip

\begin{proposition}\label{prop:learning-c} Assume there is a single characteristic $c$, $\lambda_c=1$, {whose valuation has distribution} $F_{I,c}$. There exists a mechanism $\mathcal{M}_{c}^*$ such that the platform $\varepsilon$-learns all valuations in  {$[\inf I_{c},p_{I,c}^1)$} in at most $t^*_{c} < \infty$ periods. 
\end{proposition}

\begin{proof} The proof is constructive. Fix $\varepsilon>0$. Lemma~\ref{claim:limit} guarantees that there exists a positive integer $K$ such that
\[
p^K_{I, c}-\inf I_c<\varepsilon.
\]
{If $K=1$, rejection of the initial offer $p^1_{I,c}$ locates the valuation in $[\inf I_c,p^1_{I,c})$, whose length is smaller than $\varepsilon$. Thus, the initial offer suffices to establish the result. We therefore consider $K\geq2$.}  For each $k=1,\ldots,K-1$, choose a finite grid
\[
p^{k+1}_{I,c}
=
\widehat{p}_{k,0}
<
\widehat{p}_{k,1}
<
\cdots
<
\widehat{p}_{k,N_k}
=
p^k_{I,c}
\]
with mesh smaller than $\varepsilon$. From Lemma \ref{claim:mixture}, for each ${(k,n)}$, there exists  {$\mu_{k,n} \in (0,1]$} such that ${\widehat{p}_{k,n}}$ is the unique maximizer of 
\begin{align*}
p \left[{\mu_{k,n}} D_{I \cap  [0, p^{k}_{I,c}],c} (p) + (1-{\mu_{k,n}}) D_{I \cap  [p^{k}_{I,c}, p^{k-1}_{I,c}] ,c} (p)\right]. 
\end{align*}
\textsc{Description of design $\mathcal M_c^*$.} As a convention, we set $\mu_{0,0}=0$. 
\medskip 

\textsc{Initialization.}  At period $t=1$, $\widehat{M}_1 =\{\varnothing, m_{\ell},m_r\}$ and $ \mathcal{M}_1({\emptyset})[m_{\ell}]=1$. \medskip

\textsc{Block $1$: Learning in $[p^2_{I,c},p^{1}_{I,c}]$.} The block lasts ${N_1}$ periods. 
At period $t=2$, $\widehat{M}_2=\{\varnothing,m_\ell,m_r\}$. We set $\mathcal{M}_2((m_\ell,p^1_{I,c},R))[m_\ell]=1$, $\mathcal{M}_2((m_\ell,p^1_{I,c},A))[m_\ell]=\phi_{1,N_1-1}$, $\mathcal{M}_2((m_\ell,p^1_{I,c},A))[m_r]=1-\phi_{1,N_1-1}$, and, at all other histories $h^1$, $\mathcal{M}_2(h^1)[\varnothing]=1$, where 
\begin{align*}
\phi_{1,N_1-1} = \frac{(1-\mu_{1,N_1-1}) \mathbb{P}((m_\ell, p^1_{I,c},R))}{\mu_{1,N_1-1} \mathbb{P}((m_\ell, p^1_{I,c},A))}.
\end{align*}
This is well-defined since
\[
\mu_{1,N_1-1} \geq \frac{ \mathbb{P}((m_\ell, p^1_{I,c},R))}{ \mathbb{P}((m_\ell, p^1_{I,c},R)) +\mathbb{P}( (m_\ell, p^1_{I,c},A))} = \frac{\mathbb{P}_{f_{I,c}}(I_c \cap  [0, p^{1}_{I,c}])}{\mathbb{P}_{f_{I,c}}(I_c \cap  [0, p^{1}_{I,c}]) +\mathbb{P}_{f_{I,c}}(I_c \cap  [p^{1}_{I,c}, 1]) }
\]
by Lemma~\ref{claim:mixture}. Thus, conditional on the message $m_\ell$, the seller assigns probability $\mu_{1,N_1-1}$ to the history $(m_\ell, p^1_{I,c},R)$ and prices at $\widehat{p}_{1,N_1-1}$. \medskip

For periods  {$2<t\leq N_1+1$}, the set of messages is $\widehat{M}_t=\{\varnothing, m_{\ell},m_r\}$, and 
\begin{align*}
\mathcal{M}_t({h^{t-1}})[m_t] = 
\begin{cases}
1 & {h_1^{t-1}} = (m_\ell, p^1_{I,c},R) \;\&\; m_t = m_\ell, \\
\phi_{1,N_{1}+1 -t} &  {h_1^{t-1}} = (m_\ell, p^1_{I,c},A) \;\&\; m_t = m_\ell, \\
1-\phi_{1,N_{1}+1 -t} &  {h_1^{t-1}} = (m_\ell, p^1_{I,c},A) \;\&\; m_t = m_r, \\
1 & {h_1^{t-1}} \notin \{(m_\ell, p^1_{I,c},A), {(}m_\ell, p^1_{I,c},R) \} \;\&\; m_t = \varnothing,
\end{cases}
\end{align*}
where ${h_1^{t-1}}$ is the first coordinate of ${h^{t-1}}$ and $\phi_{1,N_{1}+1 -t}$ is defined as above. 

\medskip

\textsc{Block $k \in \{2,\dots,{K-1}\}$: Learning in $[p^{k+1}_{I,c},p^{k}_{I,c}]$.} The block lasts ${N_k}$ periods, from $t=\sum_{k'=1}^{k-1}{N_{k'}}+2$ to $t=\sum_{k'=1}^{k}{N_{k'}}+1$. The construction is nearly identical to the one for Block  {1}.  We partition histories into three subsets. {Membership is determined by the history up to the end of Block $k-1$ and is unaffected by messages and purchase decisions within Block $k$.} The first subset $H_{R}^t$ includes all histories where the message $m_\ell$  {was always sent through the end of Block $k-1$}, {the prices offered up to the last period of Block $k-1$ were $p^{k}_{I,c}<\cdots<\widehat{p}_{k',n'}<\cdots<\widehat{p}_{1,N_1}=p^1_{I,c}$,} and none were accepted. The second subset $H_{A}^t$ includes all histories where the message $m_\ell$  {was always sent through the end of Block $k-1$}, {the prices offered up to the last period of Block $k-1$ were $p^{k}_{I,c}<\cdots<\widehat{p}_{k',n'}<\cdots<\widehat{p}_{1,N_1}=p^1_{I,c}$,} the offer $p^{k-1}_{I,c}$ was rejected,  the offer $p^{k}_{I,c}$ was accepted, and  {there is no pair of prices such that the higher price was accepted and the lower price rejected} -- these histories are consistent. The third subset includes all other histories. \medskip

\begingroup

For each grid index $n$, define
\[
\phi_{k,n}=\frac{1-\mu_{k,n}}{\mu_{k,n}}
\frac{F_{I,c}(p_{I,c}^k)}{F_{I,c}(p_{I,c}^{k-1})-F_{I,c}(p_{I,c}^k)}.
\]
By Lemma~\ref{claim:mixture}, $\phi_{k,n}\in[0,1]$. These probabilities are calibrated using the two classes at the beginning of the block.
\par
\endgroup
\medskip

 {At period $t$ of Block $k$, let $n_t=\sum_{k'=1}^{k}N_{k'}+1-t$ denote the current grid index.} At histories in $H_{R}^t$, the message $m_\ell$ is sent with probability 1. At histories in $H_{A}^t$, the message $m_\ell$ is sent with probability   {$\phi_{k,n_t}$} and the message $m_r$ with the complementary probability. At all other histories, the dummy message $\varnothing$ is sent with probability one. This completes the description of the mechanism. \medskip

\textsc{Learning implication of design $\mathcal M_c^*$.} By construction, conditional on $m_\ell$ at period $t$, a seller assigns probability   {$\mu_{k,n_t}$} to valuations being in  {$I_c\cap[0,p_{I,c}^k]$} and the  {complementary} probability to  {$I_c\cap[p_{I,c}^k,p_{I,c}^{k-1}]$}. Therefore, conditional on message $m_\ell$, the seller posts the price   {$\widehat{p}_{k,n_t}$}. Suppose then that $v_c^*\in[\widehat p_{k,n},\widehat p_{k',n'})$ for two consecutive prices in the grid. The first consumer rejects the offer $p_{I,c}^1$, thus inducing the message $m_\ell$ and the price $\widehat{p}_{1,N_1-1} $, with probability one.   {Each subsequent offer above $v_c^*$ is rejected, and the next price in the prescribed grid is then offered with probability one. After the last rejected price $\widehat{p}_{k',n'}$, the price $\widehat{p}_{k,n}$ is offered and accepted.} The platform has thus learned that ${v_c^*}$ is in $[\widehat{p}_{k,n}, \widehat{p}_{k',n'})$, an interval of length smaller than $\varepsilon$. The history  {$(m_\ell,p_{I,c}^1,R,\dots,m_\ell,\widehat{p}_{k,n},A)$} has probability one, conditional on $v_{c} \in [\widehat{p}_{k,n}, \widehat{p}_{k',n'})$. {If instead $v_c^*\in[\inf I_c,p_{I,c}^K)$, all offers up to and including $p_{I,c}^K$ are rejected. At that point, the platform knows that $v_c^*\in[\inf I_c,p_{I,c}^K)$, an interval of length smaller than $\varepsilon$.} {Including the initial offer, the construction takes at most $t_c^*=1+\sum_{k=1}^{K-1}N_k<\infty$ periods, where the sum is empty when $K=1$.\qedhere\par}
\end{proof}

\noindent{\textbf{3. Multiple Characteristics and Design $\mathcal M_{I,c^*}^{**}$.} We now construct an information design $\mathcal M_{I,c^*}^{**}$ that $\varepsilon$-learns valuations $v_c^*\in[\inf I_c,p^1_{I,c^*})$ for every characteristic $c$, where $c^*\in\arg\max_{c'\in\mathcal C}p^1_{I,c'}$ (Proposition~\ref{prop:learning-max}). The main idea is to induce sellers, upon receiving a particular message, to assign arbitrarily high probability to facing a consumer with characteristic $c^*$, regardless of the actual characteristic. Sellers therefore price nearly as if they were facing such consumers. Learning is asymptotic.

The design repeats two phases. In Phase I, the platform reveals the current consumer's characteristic and runs $\mathcal M_c^*$ separately for each characteristic, using only the history of consumers with that characteristic. In Phase II, the platform uses the interval identified for $c^*$ on the event that all Phase I consumers have that characteristic. By occasionally sending these reports when the current consumer has another characteristic, the platform induces prices that extend learning for the other characteristics to valuations below $p^1_{I,c^*}$.

To run the separate mechanisms in Phase I, sellers must know how many times the mechanism for the current characteristic has already been run. Since consumers' arrival times are random, calendar time alone does not provide this information. We therefore index messages by the local period $s$, writing $\widehat M_s=\{\varnothing_s,m_{\ell,s},m_{r,s}\}$. If $t_c$ consumers with characteristic $c$ have arrived before calendar period $t$, the message for a new consumer with that characteristic belongs to $\widehat M_{t_c+1}$. We denote by $\Gamma_{\mathcal M_c^*}$ the game induced by $\mathcal M_c^*$, and by $\widehat H_c^s$ its set of histories after $s$ periods.\par}

\medskip

\begin{proposition}\label{prop:learning-max}
For any distribution $F_{I}$, choose $c^* \in \arg\max_{c \in \mathcal{C}}p_{I,c}^1$. Assume that $\inf{I}_{c^*} \leq p_{I,c}^1$ for all  {$c \in \mathcal C$}. There exists a  design $\mathcal{M}_{I, c^*}^{**}$ such that the platform $\varepsilon$-learns valuations in   {$[\inf I_{c},p^1_{I,c^*})$} for all $c \in \mathcal{C}$. 
\end{proposition}

\begin{proof} The proof is constructive.\medskip

\textsc{Description of design $\mathcal M_{I,c^*}^{**}$.}   {We repeat the following design infinitely often, using independent randomization across repetitions.} Each repetition consists of two distinct phases.

\medskip 

\underline{\textsc{Phase I.}} Fix $\varepsilon>0$. Phase I  {lasts}  {$t^*$ calendar periods. For each $c$, let $t_c^*$ be the bound from Proposition~\ref{prop:learning-c} on the number of arrivals required to $\varepsilon/5$-learn all valuations in $[\inf I_c,p^1_{I,c})$ with the mechanism}  {$\mathcal{M}_{c}^*$}  {and set} $t^* = \max_{c} t^*_{c}$. In the notation of Proposition~\ref{prop:learning-c}, $t_c^*=1+\sum_{k=1}^{K-1}N_k$, where $K$ and $N_k$ are chosen for characteristic $c$ and accuracy $\varepsilon/5$, with the sum understood to be zero when $K=1$.  {At each period $t$ of Phase I}, the set of messages $M_t= \mathcal{C} \times \bigcup_{s \leq t}\widehat{M}_s$. \medskip

We define $\rho_{c}^{t-1}: H^{t-1} \rightarrow \bigcup_{s=0}^{s=t-1}\widehat{H}_{c}^s$ by $\rho_{c}^{t-1}((c_s, (\widehat{c}_s,\widehat{m}_s),p_s,a_{s})_{s=1}^{t-1}) = (\widehat{m}_s , p_s, a_s)_{s : c_{s}=\widehat{c}_{s}=c}$. With the history $h^{t-1}$, we associate the (possibly empty) history  {$\widehat h_c^{t_c}$} of $\Gamma_{\mathcal{M}^*_{c}}$, where 
 the first coordinate of  {$\widehat h_c^{t_c}$} corresponds to the first occurrence of $(c, (c,\widehat{m}_s),p_s,a_s)$, the second coordinate to the second occurrence, etc. For all histories $h^{t-1}$ during Phase I with $t_c<t_c^*$, $\mathcal{M}_t(h^{t-1},c)(c,\widehat{m})= \mathcal{M}^*_{c}(\rho_c^{t-1}(h^{t-1}))[\widehat{m}]$.\footnote{We slightly abuse notation in that  $\mathcal{M}^*_{c}(\rho_c^{t-1}(h^{t-1}))[\widehat{m}]$ is defined only for $\widehat{m} \in \widehat{M}_{t_c+1}$, where $t_c \leq t-1$ is the number of times a consumer with characteristic $c$ entered the market by time $t-1$ at history $h^{t-1}$. We extend it to all other messages by assigning a zero probability to them.} If $t_c\geq t_c^*$, the design sends $(c,\varnothing_{t_c+1})$ with probability one. That is, the mechanism treats each characteristic independently, reveals the characteristics of newly entered consumers to the current sellers, and runs $\mathcal{M}^*_c$, when the characteristic is $c$. \medskip

\underline{\textsc{Phase II.}} Let $H_{c^*}^{t^*}$ be the subset of histories at the end of Phase $I$ such that $c_s= \widehat{c}_s=c^*$ for all $s=1,\dots,t^*$. The probability of this subset is $\lambda_{c^*}^{t^*} >0$. Write $\mathcal{I}_{c^*}$ for the set of intervals $\{I_{c^*}(h_{c^*}^{t^*}): h_{c^*}^{t^*} \in \mathrm{supp\;} \mathbb P(\cdot|H_{c^*}^{t^*})\}$.  {These intervals form a finite partition of the original support $I_{c^*}$. They consist of the intervals between consecutive prices in the $c^*$ construction, together with the bottom interval $I_{c^*}\cap[0,p^K_{I,c^*})$, when nonempty, and the top interval $I_{c^*}\cap[p^1_{I,c^*},1]$. Conditional on $H_{c^*}^{t^*}$, the identified interval is the unique member of this partition containing $v_{c^*}^*$. Subsequent Phase I offers, including those after completion of the local procedure, do not refine it.} Let $\nu$ be an arbitrary distribution fully supported on $\mathcal{I}_{c^*}$. For a reported interval $J\in\mathcal I_{c^*}$, write $I\cap J$ for the rectangle obtained from $I$ by restricting its $c^*$ coordinate to $J$. \medskip

\begingroup
Throughout Phase II, let
\[
M_t=\bigl(\mathcal C\times(\mathcal I_{c^*}\cup\{[0,1]\})\bigr)\cup\{\varnothing\},
\qquad t^*+1\leq t\leq(C+1)t^*.
\]

Let $h_{c^*}^{t^*}\in H_{c^*}^{t^*}$ be a history at the end of Phase I. At the first period of Phase II, $t=t^*+1$, the history is simply $h^{t-1}=h_{c^*}^{t^*}$. At any subsequent period $t\leq(C+1)t^*$, consider any history extending $h_{c^*}^{t^*}$, that is, $h^{t-1}=\left(h_{c^*}^{t^*},(c_s,m_s,p_s,a_s)_{s=t^*+1}^{t-1}\right)$. At each of these histories, the platform uses the same rule: (i) $\mathcal M_t(h^{t-1},c)[c^*,J]=\phi\nu(J)$, (ii) $\mathcal M_t(h^{t-1},c)[c,[0,1]]=1-\phi$, and (iii) $\mathcal M_t(h^{t-1},c^*)[c^*,I_{c^*}(h_{c^*}^{t^*})]=1$. Rules (i)--(ii) apply to $c\neq c^*$, with rule (i) applying to every $J\in\mathcal I_{c^*}$. Rule (iii) applies when the current consumer has characteristic $c^*$; the platform reports the interval identified at the end of Phase I.

At all histories that do not extend a history in $H_{c^*}^{t^*}$, the platform sends $\varnothing$ with probability one. Phase II lasts $Ct^*$ periods. This completes the description of the design.
\par\endgroup

\medskip

\textsc{Implication of the design $\mathcal M_{I,c^*}^{**}$.}

\begingroup
Write $\mathbb P_{I,f}$ for probability under $F_I$. Conditional on $H_{c^*}^{t^*}$, a consumer with characteristic $c^*$ generates the message $(c^*,J)$ exactly when $v_{c^*}\in J$. A consumer with characteristic $c\neq c^*$ generates the same message with probability $\phi\nu(J)$, independently of valuations. The event $H_{c^*}^{t^*}$ depends only on Phase I arrivals, so its probability $\lambda_{c^*}^{t^*}$ cancels from Bayes' rule. Consequently, upon observing $(c^*,J)$, the seller chooses $p$ to maximize
\[
p\left[\lambda_{c^*}\mathbb P_{I,f}(v_{c^*}\in J)D_{I\cap J,c^*}(p)+\phi\nu(J)\sum_{c\neq c^*}\lambda_cD_{I,c}(p)\right].
\]
To obtain demand conditional on this message, we divide the expression in brackets by $Z=\lambda_{c^*}\mathbb P_{I,f}(v_{c^*}\in J)+\phi\nu(J)\sum_{c\neq c^*}\lambda_c$, the probability of receiving the message conditional on $H_{c^*}^{t^*}$. Since $Z$ does not depend on $p$, this division leaves the optimal price unchanged. Conditional demand is therefore a mixture of $D_{I\cap J,c^*}$ and demand from the other characteristics, with weight $\lambda_{c^*}\mathbb P_{I,f}(v_{c^*}\in J)/Z$ on the former. This weight approaches one as $\phi\to0$. We now show that, for sufficiently small $\phi$, the seller prices arbitrarily close to $\arg\max_p pD_{I\cap J,c^*}(p)$.
We need the following result.
\par\endgroup
\begin{lemma}\label{lem:max-uniform}
{\sloppy
 {Consider two continuous demand functions $\widetilde D,D^*:[0,1]\to[0,1]$} such that $\{p^*\}:=\arg\max_{p \in[0,1]} p D^*(p)$. 
 {For $\alpha\in[0,1]$, define} $p(\alpha):= \min \arg\max_{p \in [0,1]}p \left( (1-\alpha) {\widetilde D(p)} + \alpha D^*(p)\right)$. As $\alpha \rightarrow 1$, $p(\alpha) \rightarrow p^*$.
\par}
\end{lemma}

\begin{proof}[ Proof of Lemma \ref{lem:max-uniform}] We have the following: 
\[
\left| p\left( (1-\alpha) {\widetilde D(p)} + \alpha D^*(p)\right) - p D^*(p)\right| \leq (1-\alpha)D^*(p) + {(1-\alpha)\widetilde D(p)} \leq 2(1-\alpha),
\]
where we use the fact that prices and demands are in $[0,1]$. 
Thus,  the convergence is uniform. Since $p \mapsto p D^*(p)$ has the unique maximizer $p^*$, the technical Lemma~\ref{lem:math-obs} stated and proved below implies that $p(\alpha)\to p^*$. {The same argument shows that every maximizer is close to $p^*$ when $\alpha$ is sufficiently close to one.} \end{proof}

\begingroup
From now on, $K$, $N_k$, and $\widehat p_{k,n}$ refer to the construction for $c^*$. Apart from the bottom and top intervals, the elements of $\mathcal I_{c^*}$ are intervals between consecutive prices in that construction.

Consider $J=[\widehat p_{k,n},\widehat p_{k,n+1})$, with $0\leq n<N_k$. Its conditional monopoly price is unique by log-concavity and lies in its closure. By Lemma~\ref{lem:max-uniform}, for sufficiently small $\phi$, the price $\widehat p_t$ induced by the message $(c^*,J)$ is within $\varepsilon/5$ of that monopoly price. Since the interval has length smaller than $\varepsilon/5$, it follows that $|\widehat p_t-\widehat p_{k,n}|<2\varepsilon/5$.

For the neighboring interval $J'=[\widehat p_{k,n+1},\widehat p_{k,n+2})$, with $n+2\leq N_k$, the same argument gives $|\widehat p'_t-\widehat p_{k,n+1}|<2\varepsilon/5$. Consequently,
\[
|\widehat p_t-\widehat p'_t|\leq|\widehat p_t-\widehat p_{k,n}|+|\widehat p_{k,n}-\widehat p_{k,n+1}|+|\widehat p_{k,n+1}-\widehat p'_t|<\varepsilon.
\]

The same bounds apply to consecutive intervals across block boundaries and to the bottom interval $[\inf I_{c^*},p^K_{I,c^*})$, when nonempty: its length is smaller than $\varepsilon/5$, and its conditional monopoly price lies in its closure. This includes the case $K=1$.

For the top interval of the Phase I partition, the induced price is exactly $p^1_{I,c^*}$ for sufficiently small $\phi$. Indeed, below $p^1_{I,c^*}$ the unnormalized profit contributed by characteristic $c^*$ is linear with strictly positive slope; the other characteristics' profit terms have bounded slopes and are multiplied by $\phi$. Above $p^1_{I,c^*}$, every component's profit is decreasing, since $p^1_{I,c}\leq p^1_{I,c^*}$ for all $c$. The platform can send this top-interval message even when the current consumer has characteristic $c\neq c^*$. The seller then charges $p^1_{I,c^*}$, which the consumer rejects whenever $v_c^*<p^1_{I,c^*}$. Observing this rejection together with acceptance of a lower price less than $\varepsilon$ away allows the platform to locate the valuation in an interval of length smaller than $\varepsilon$. This ensures that valuations close to the upper endpoint $p^1_{I,c^*}$ can also be learned.
\par\endgroup

Note that the choice of $\phi>0$ depends on the message $(c^*,J)$. However, since there are finitely many intervals in $\mathcal{I}_{c^*}$,   {we can choose a uniform $\phi$ so that, after sorting the induced prices and adjoining the initial price $p^1_{I,c}$, every realized valuation in $[p^1_{I,c},p^1_{I,c^*})$ is bracketed by prices less than $\varepsilon$ apart. The initial price $p^1_{I,c}$ can be observed in Phase I of a different repetition.}\medskip

\begingroup
\setlength{\emergencystretch}{3em}
Finally, suppose that $v_c^*\in[\inf I_c,p_{I,c}^1)$. By construction of the mechanism $\mathcal M_c^*$ and the choice of $t^*\geq t_c^*$, there is a strictly positive probability that, at the end of Phase I, the platform's posterior over $v_c$ assigns probability one to $[v_c^*-\varepsilon,v_c^*+\varepsilon]$. Indeed, the event that all $t^*$ consumers arriving during Phase I have characteristic $c$ has probability $\lambda_c^{t^*}>0$.

Suppose that $v_c^*\in[p_{I,c}^1,p_{I,c^*}^1)$, so $c\neq c^*$. Recall that $\inf I_{c^*}\leq p_{I,c}^1$. At each period $t$ in Phase II, conditional on any on-path successor $h^{t-1}$ of $h_{c^*}^{t^*}\in H_{c^*}^{t^*}$, there is a strictly positive probability $\lambda_c\phi\nu(J)>0$ that the newly entered consumer has characteristic $c$ and the message sent to the seller is $(c^*,J)$. This probability is independent of $v_{c'}^*$ for all $c'\in\mathcal C$. Conditional on the message $(c^*,J)$, the seller offers the price $\widehat p_t$. For each message, we select the same optimal price in every period and repetition. Recall that $|\widehat p_t-\widehat p_{k,n}|<2\varepsilon/5$ when $J=[\widehat p_{k,n},\widehat p_{k',n'})$ is an interval between consecutive construction prices.

Next, if this offer is accepted and $t<(C+1)t^*$, conditional on the history $(h^{t-1},(c,(c^*,J),\widehat p_t,A))$, there is a strictly positive probability $\lambda_c\phi\nu(J')>0$ that the newly entered consumer also has characteristic $c$ and the message sent to the seller is $(c^*,J')$. Conditional on this message, the seller offers the price $\widehat p_{t+1}$. By the preceding grid argument, whenever $v_c^*$ lies between two Phase II prices, the messages can be chosen so that $\widehat p_t\leq v_c^*<\widehat p_{t+1}$ and $\widehat p_{t+1}-\widehat p_t<\varepsilon$. Thus, with strictly positive probability, the platform observes a consumer with characteristic $c$ purchasing at $\widehat p_t$ and another consumer with that characteristic rejecting the offer $\widehat p_{t+1}$. It therefore learns that $v_c^*\in[\widehat p_t,\widehat p_{t+1})$.

A similar argument applies after the history $(h^{t-1},(c,(c^*,J),\widehat p_t,R))$, with rejection of the higher price followed by acceptance of the lower price. If instead the two prices supplied by the grid argument are $p_{I,c}^1$ and a Phase II price $\widehat p_{t+1}$, acceptance of $p_{I,c}^1$ is observed when the first Phase I consumer has characteristic $c$, an event of probability $\lambda_c>0$. Rejection of $\widehat p_{t+1}$ can be observed in another repetition. Together, these observations reveal that $v_c^*\in[p_{I,c}^1,\widehat p_{t+1})$, an interval of length smaller than $\varepsilon$.

Finally, the set of histories $H_{c^*}^{t^*}$ has strictly positive probability $\lambda_{c^*}^{t^*}$: all we need is for consumers with characteristic $c^*$ to arrive in all $t^*$ periods of Phase I. There are at least two periods in Phase II when $c\neq c^*$. Therefore, each pair of Phase II offers described above can be observed with strictly positive probability in a repetition. When an observation from Phase I is also required, it likewise occurs with strictly positive probability. Conditional on any fixed realized valuation profile, repetitions are independent and these probabilities are the same in every repetition. The second Borel--Cantelli lemma therefore implies that all the required observations eventually occur almost surely. Since the platform retains these observations and there are finitely many characteristics, it $\varepsilon$-learns every $v_c^*\in[\inf I_c,p_{I,c^*}^1)$.\qedhere
\par\endgroup
\end{proof}

We conclude with Lemma~\ref{lem:math-obs}, which is a technical lemma that we used to prove Lemma~\ref{lem:max-uniform} above.

\begin{lemma}\label{lem:math-obs}

{Let $(\varphi_n)_n$ be a sequence of real-valued functions $\varphi_n:[0,1]\to\mathbb R$, each attaining its maximum. Suppose that it converges uniformly to a continuous function $\varphi$ having a unique maximizer $x^*$. For every $\varepsilon>0$, there exists $n^*$ such that, for every $n\geq n^*$, all maximizers of $\varphi_n$ lie within $\varepsilon$ of $x^*$.}
\end{lemma}

\begin{proof}[Proof of Lemma \ref{lem:math-obs}]
Fix $\varepsilon >0$. {If $[0,1]\setminus(x^*-\varepsilon,x^*+\varepsilon)$ is empty, the conclusion is immediate; hence suppose this set is nonempty.} Let $\delta:= \varphi(x^*) - \sup_{x \in [0,1]\setminus (x^*-\varepsilon,x^*+\varepsilon)}\varphi(x)>0$, where the strict inequality follows from continuity of $\varphi$, compactness of the set over which the supremum is taken, and uniqueness of the maximizer.  {Choose $n^*$ such that $\|\varphi_n-\varphi\|_\infty\leq\delta/3$ for every $n\geq n^*$.} For all $n \geq n^*$, for all $x \in [0,1] \setminus (x^*-\varepsilon,x^*+\varepsilon)$, we have
\begin{align*}
{\varphi_n(x)\leq\varphi(x)+\frac{\delta}{3}\leq\varphi(x^*)-\frac{2\delta}{3}<\varphi(x^*)-\frac{\delta}{3}\leq\varphi_n(x^*),} 
\end{align*} 
hence  {no maximizer lies in} $[0,1] \setminus (x^*-\varepsilon,x^*+\varepsilon)$. 
\end{proof}

\subsection*{4. The Grand Mechanism}
\label{sec:part-ii-information-design}
We now construct a grand mechanism that repeats a finite sequence of blocks, following the increasing threshold sequence $(p^k)$ defined in \eqref{eq:mixed-price-iteration}--\eqref{eq:common-price-iteration} of the main text. In Block $k$, the platform sends messages that induce sellers to price approximately as if all valuations lay in $[p^{k-1},1]^C$, regardless of the realized history. Each block follows the two phases described in Proposition~\ref{prop:learning-max}. This gives a positive probability of extending learning to valuations below a threshold close to $p^k$. We choose enough blocks to bring the final threshold close to $p^\infty$. Repeating the sequence ensures that the purchase and rejection observations needed for learning eventually occur almost surely.

Choose $k^*<\infty$ such that $p^{k^*-1}<p^{k^*}\leq p^\infty$ and $p^{k^*}\geq p^\infty-\varepsilon/5$. Here, $p^k$ and $p^\infty$ are defined in \eqref{eq:common-price-iteration} and \eqref{eq:p-infinity}, respectively. We write $c^k$ for an element of $\arg\max_{c \in \mathcal{C}} p_{c}^k$. If there are several maximizers, choose among them the characteristic
with the highest actual initial price in Block $k$, defined below.
 \medskip

Let $\mathcal{I}$ denote the set of rectangles in $[0,1]^C$, i.e., products of intervals. We say that the history  $h^t$ is \emph{consistent} if
$\sup\{p_s:a_s=1,\ c_s=c\} < \inf\{p_s:a_s=0,\ c_s=c\}
$ for all $c$, that is, if the largest price accepted by a consumer with characteristic $c$ is smaller than the smallest price rejected. For a history to be inconsistent, we need a consumer to  buy at a price  above  their valuation or to reject a price no greater than their valuation. With a consistent history $h^t:=(c_s,m_s,p_s,a_s)_{s=1}^{s=t}$, we associate the rectangle $I(h^t)$ given by 
\[\prod_{c \in \mathcal{C}}\Bigl( [\sup\{p_s:a_s=1,\ c_s=c\}, \inf\{p_s:a_s=0,\ c_s=c\}) \cap [0,1]\Bigr),\]
with the convention that ${I(\emptyset)=[0,1]^C}$.   
\medskip

\textsc{Description of the Grand Design.} {The information design repeats the sequence of $k^*$ blocks defined below, using independent randomization across repetitions.} {We describe one repetition, with time, histories, and arrival counts measured from its beginning.} In what follows, the prices $\hat{p}^k \in (0,1)$ are taken as given. We define them later on, along with all the relevant parameters. \medskip

{Write $\mathcal M^*_{I,c}$ for the single-characteristic construction of Proposition~\ref{prop:learning-c} under $F_{I,c}$, and $t_c^*(I)$ for its local time bound at the accuracy used in the block. Set $\hat p^0=0$. For Block $k$, let $\tau_k=\max_{c\in\mathcal C}t_c^*(I^{k-1})$ and $L_k=(C+1)\tau_k$, where the rectangles $I^{k-1}$ are defined below.}

\noindent\underline{\textsc{Block $1$.}} Let ${I^0=[0,1]^C}$.    {Block $1$ starts at $T_{1}=1$ and runs $\mathcal{M}_{I^0,c^1}^{**}$ for $L_1$ periods.}\medskip

\noindent\underline{\textsc{Block $k=2,\dots,k^*$.}} Let ${I^{k-1}=[\hat{p}^{k-1},1]^C}$. Block $k$ starts at period ${T_k=1+\sum_{j=1}^{k-1}L_j}$. Let  {$\widehat H^{T_k-1}:=\{h^{T_k-1}\in H^{T_k-1}:I(h^{T_k-1})=I^{k-1}\}$}. In Block $k$, the platform sends a message that makes sellers assign arbitrarily high probability to $\widehat H^{T_k-1}$, regardless of the actual consistent history. The message provides no further information about play in earlier blocks. Following this message, we run $\mathcal M_{I^{k-1},c^k}^{**}$ for $L_k$ periods. Thus, Block $k$ has two distinct phases. {Phase I lasts $\tau_k$ periods and Phase II lasts $C\tau_k$ periods.}\medskip 

More formally, in Phase I, the set of messages is  {$M_t=\mathcal I\times\mathcal C\times\bigcup_{s=1}^{t-T_k+1}\widehat M_s$}. Define $\rho_{c}^{k, t-1}: H^{t-1} \rightarrow \bigcup_{s=0}^{s=t-T_k}\widehat{H}_{c}^s$ by 
\[\rho_{c}^{k, t-1}(h^{T_{k}-1}, (c_s, \underbrace{({\widehat I_s},\widehat{c}_s,\widehat{m}_s)}_{m_s},p_s,a_{s})_{s=T_{k}}^{t-1}) = (\widehat{m}_s , p_s, a_s)_{s \in \{T_{k},\dots,t-1\} : c_{s}=\widehat{c}_{s}=c},\]
with the convention that ${\rho_c^{k,T_k-1}(h^{T_k-1})=\emptyset}$. {Let $t_{k,c}$ denote the length of $\rho_c^{k,t-1}(h^{t-1})$, the number of retained observations of characteristic $c$ in the current block. The next local message belongs to $\widehat M_{t_{k,c}+1}$; the local mechanism assigns zero probability to other messages.}

At $t=T_k$, for all consistent histories $h^{t-1}$, for all $c$, we let 
\begin{align*}
\mathcal{M}_t(h^{t-1},c)[I(h^{T_{k}-1}), c, \widehat{m}] &= (1-\phi) {\mathcal M^*_{I^{k-1},c}}( \rho_{c}^{k, t-1}(h^{t-1}))[\widehat{m}], \\
\mathcal{M}_t(h^{t-1},c)[I^{k-1}, c, \widehat{m}] & = \phi {\mathcal M^*_{I^{k-1},c}}( \rho_{c}^{k, t-1}(h^{t-1}))[\widehat{m}],
\end{align*}
for all $(I,c,\widehat{m})$.\footnote{Notice that, by construction, for all consistent successors of histories in $\widehat{H}^{T_k-1}$, the sellers observe the message $I^{k-1}$ with probability one.} For all inconsistent histories $h^{t-1}$, 
$\mathcal{M}_t(h^{t-1},c)$ assigns probability one to ${\left([0,1]^C,c,\varnothing_{t_{k,c}+1}\right)}$. In words, Phase I treats each characteristic separately and runs ${\mathcal M^*_{I^{k-1},c}}$ on each of them, independently. The only difference from one block to the next is that sellers assign different ``prior'' probabilities to the valuations. 

The rectangle included in the message is chosen only at the beginning of the block and remains the same throughout both phases. Conditional on this rectangle, follow Propositions~2 and~3, using the actual prices to define the histories and intervals, and the probabilities of these histories to calculate
the probabilities of sending each message. The probability used to pool characteristics in Proposition~3 is separate from $\phi$ and is chosen after fixing $\phi$ and the Phase I construction.

\medskip 

The same reporting device is used in Phase II. Sellers again assign arbitrarily high probability to $\widehat H^{T_k-1}$, regardless of the actual consistent history. The platform then uses the Phase I histories to induce learning in $[\hat p_c^k,\hat p^k)$.
\medskip

\subsection*{5. The Design Guarantees $\varepsilon$-learning}
We choose the parameters of the grand mechanism and then derive the implication for learning.

\begingroup
\noindent\textsc{Choosing the parameters.} Under the conditional prior $F_{I^{k-1}}$, Propositions \ref{prop:learning-c} and \ref{prop:learning-max} provide a design that $\varepsilon$-learns all valuations in $[\inf I_c^{k-1},\max_{c'}p_{I^{k-1},c'}^1)$ for each characteristic $c$. In particular, if $I^{k-1}=[p^{k-1},1]^C$, this gives learning on $[p^{k-1},p^k)^C$.

In the actual design, sellers are only nearly convinced that valuations lie in $I^{k-1}=[\hat p^{k-1},1]^C$. Write $\hat p_c^k$ for the initial price induced in Phase I for characteristic $c$, conditional on the report $I^{k-1}$, and set $\hat p^k:=\hat p_{c^k}^k$ and $I^k=[\hat p^k,1]^C$. The parameter choice must therefore control two approximations. The first approximation is of the benchmark threshold $p^k$ by the induced initial price $\hat p^k$. Lemma~\ref{lem:final-steps-proof} shows how to control this approximation.
\par
\endgroup
\medskip

{Let $p^0=0$ and define inductively for $k\geq1$:}
\begingroup
\[
p^k(\alpha_1,\dots,\alpha_k)=\min\arg\max_{p\in[0,1]}p\Bigl[\alpha_k D_{[p^{k-1}(\alpha_1,\dots,\alpha_{k-1}),1]^C,c^k}(p)+(1-\alpha_k)\widetilde D_k(p)\Bigr],
\]
\endgroup
with $\alpha_k\in[0,1]$ and $\widetilde D_k:[0,1]\to[0,1]$ a continuous demand function. The posterior-mixture demands used below are continuous, since the history-conditioned valuation distributions are atomless.\medskip

  \begin{lemma}\label{lem:final-steps-proof}
For all $k \geq 1$, $p^k(\alpha_1, \dots, \alpha_k) \rightarrow p^k$ as $\alpha_{\ell} \rightarrow 1$ for all $\ell \leq k$. 
\end{lemma}

\begin{proof}[Proof of Lemma \ref{lem:final-steps-proof}]

\begingroup

\setlength{\emergencystretch}{3em}
The proof is by induction on $k$. For $k=1$, since prices and demands lie in $[0,1]$, we have, for every $p\in[0,1]$,
\[
\left|p\left(\alpha_1D_{[0,1]^C,c^1}(p)
 +(1-\alpha_1)\widetilde D_1(p)\right)
 -pD_{[0,1]^C,c^1}(p)\right|
 \leq1-\alpha_1.
\]
Thus, the profit functions converge uniformly to $pD_{[0,1]^C,c^1}(p)$, whose unique maximizer is $p^1$. Lemma \ref{lem:math-obs} therefore gives $p^1(\alpha_1)\to p^1$.

For $k\geq2$, the induction hypothesis and uniform continuity of $F$ imply that $D_{[p^{k-1}(\alpha_1,\dots,\alpha_{k-1}),1]^C,c^k}$ converges uniformly to $D_{[p^{k-1},1]^C,c^k}$, since the limiting conditioning rectangle has positive probability. Moreover, for every $p\in[0,1]$,
\begin{align*}
&\Bigl|p\Bigl(\alpha_k
 D_{[p^{k-1}(\alpha_1,\dots,\alpha_{k-1}),1]^C,c^k}(p)
 +(1-\alpha_k)\widetilde D_k(p)\Bigr)
 -pD_{[p^{k-1},1]^C,c^k}(p)\Bigr|\\
&\leq1-\alpha_k+
 \left|D_{[p^{k-1}(\alpha_1,\dots,\alpha_{k-1}),1]^C,c^k}(p)
 -D_{[p^{k-1},1]^C,c^k}(p)\right|.
\end{align*}
The right-hand side converges uniformly to zero as $\alpha_\ell\to1$ for all $\ell\leq k$. Since the limiting profit function has the unique maximizer $p^k$, Lemma \ref{lem:math-obs} gives $p^k(\alpha_1,\dots,\alpha_k)\to p^k$, completing the induction.
\endgroup
\end{proof}
\begingroup
\leavevmode\clubpenalty=10000
Lemma~\ref{lem:final-steps-proof} controls the first approximation. If $\hat p^{k-1}$ is sufficiently close to $p^{k-1}$, we can choose the parameters so that the induced initial price $\hat p^k$ is arbitrarily close to $p^k$. Here $p^k=p^1_{[p^{k-1},1]^C,c^k}$ is the monopoly price for characteristic $c^k$ conditional on all valuations lying in $[p^{k-1},1]^C$.
\par
\endgroup
\medskip

\begingroup

\setlength{\emergencystretch}{3em}
The second approximation is of the price grids constructed under $F_{I^{k-1}}$ by the prices induced under sellers' actual beliefs. The following arguments show how to control this approximation so that the gaps between consecutive induced prices remain small enough to ensure $\varepsilon$-learning.  {Fix a block} $k\leq k^*$ and its rectangle $I^{k-1}=[\hat p^{k-1},1]^C$. By our choice of $k^*$, when $\hat p^{k-1}$ is sufficiently close to $p^{k-1}$, we have $p^1_{I^{k-1},c^k}>\hat p^{k-1}$. Thus, this monopoly price is interior and satisfies the first-order condition.

For each characteristic $c$, use the decreasing price sequence $(p^j_{I^{k-1},c})_j$ defined in \eqref{eq:posterior-rectangle-monopoly-price}. As in Proposition \ref{prop:learning-c}, index its steps by $j\geq1$ and the grid prices by $n$, suppressing dependence on $c$ in the grid prices and mixing parameters. At each step with $p^j_{I^{k-1},c}>\inf I_c^{k-1}$, Lemma \ref{claim:mixture} provides parameters $\mu^k_{j,n}\in(0,1]$ that induce a grid of prices $p^k_{j,n}$ in $[p^{j+1}_{I^{k-1},c},p^j_{I^{k-1},c}]$ with mesh $\varepsilon/15$.

Choose the probabilities block by block, keeping earlier blocks fixed. Suppose that $\mathbb P(\widehat H^{T_k-1})>0$.
Each history in $\widehat H^{T_k-1}$ has the same probability
conditional on any valuation profile in $I^{k-1}$. Conditional on the message specifying $I^{k-1}$ at the beginning of the block, the distribution of valuations is therefore
\[
\frac{(1-\phi)\mathbb P(\widehat H^{T_k-1})F_{I^{k-1}}+\phi F}
     {(1-\phi)\mathbb P(\widehat H^{T_k-1})+\phi}.
\]
With earlier blocks fixed, the weight on $F$ converges to zero as $\phi$ decreases to zero.

Apply Proposition~2 using the actual prices in the history conditions and the probabilities of these histories to calculate the probabilities of sending each message. These probabilities remain in $[0,1]$: for every offered grid price with $\mu^k_{j,n}<1$, the corresponding probability under $F_{I^{k-1}}$ is strictly below one, while $\mu^k_{j,n}=1$ requires probability zero. If preceding prices and probabilities converge to those under $F_{I^{k-1}}$, the probabilities of the histories satisfying these conditions also converge. The demands conditional on these histories consequently converge uniformly, provided the corresponding histories under $F_{I^{k-1}}$ have positive probability. Lemma~5 then implies convergence of the
next optimal price. Induction over the finitely many offers therefore gives $|\hat p^k_{j,n}-p^k_{j,n}|<\varepsilon/15$, so consecutive induced prices are less than $\varepsilon/5$ apart. Phase II uses the intervals defined by these actual prices. After fixing $\phi$ and the Phase I construction, choose the probability used to pool characteristics sufficiently small. The same argument then gives the price approximations used in Proposition~3.

We also verify that the price induced by the top-interval message in Phase II is exactly $\hat p^k$. For sufficiently small $\phi$, the seller's profit for each characteristic under the displayed distribution is single-peaked. In a neighborhood of an interior
monopoly price under $F_{I^{k-1}}$, log-concavity implies that the second derivative of profit is bounded above by a strictly negative constant almost everywhere. Under $F$, the second derivative of profit is bounded in absolute value in this neighborhood. Thus, for sufficiently small $\phi$, the profit derivative under the mixture remains strictly decreasing there. Outside this neighborhood, it retains the sign of the profit
derivative under $F_{I^{k-1}}$. If the conditional monopoly price is the lower support endpoint, Lemma~1 implies that the prior monopoly price is no higher, so both profit functions decrease above that endpoint.

Choose $\phi$ small enough that $c^k$ has the highest actual
initial price, $\hat p^k$. Subsequent Phase I messages do not
distinguish valuations above $\hat p^k$. Above this price,
profit is proportional to profit under the characteristic's initial belief and is decreasing. The top interval for $c^k$ therefore remains $[\hat p^k,1]$. The argument for the top interval in Proposition~3 then implies that its Phase II price is exactly $\hat p^k$.

Finally, starting from a history in $\widehat H^{T_k-1}$, consider all Phase I arrivals having characteristic $c^k$ and accepting, followed by the top-interval message in every Phase II period, with every characteristic arriving at least once and accepting. This event has positive probability. No offer exceeds $\hat p^k$, and every characteristic accepts $\hat p^k$, so the resulting rectangle is exactly $I^k=[\hat p^k,1]^C$. Hence $\mathbb P(\widehat H^{T_{k+1}-1})>0$. Starting from $I^0=[0,1]^C$, this verifies the condition
for every subsequent block.

From the construction in the proof of Proposition \ref{prop:learning-max}, it follows that we guarantee $\varepsilon$-learning of all valuations in ${[\hat p^{k-1},\hat p^k)}$ with strictly positive probability at the end of the block $k$, regardless of the realized histories at the end of block $k-1$.
\par
\endgroup
\medskip

\textsc{Learning.}  In each block $k$, regardless of the preceding consistent history, there is a strictly positive probability that sufficiently many consumers of each characteristic arrive and receive the offers needed for the platform to $\varepsilon$-learn their valuations in $[\hat p^{k-1},\hat p^k)$. Therefore, after the $k^*$ blocks, there is a strictly positive probability that the platform has $\varepsilon$-learned valuations in $[0,\widehat p^{k^*})$. Repetitions are independent conditional on $\mathbf v^*$, so the second Borel--Cantelli lemma implies that this learning event eventually occurs almost surely.

\par
\endgroup

\clearpage
\section{Long-lived consumers}\label{app:long-lived}\label{app:long-lived-buyer}

\Needspace{10\baselineskip}
\subsection{Information design and \texorpdfstring{$\varepsilon$}{epsilon}-learning}\label{app:long-lived-information-design}

\begin{proof}[Proof of Theorem~\ref{prop:long-lived-learning}]
\leavevmode\par\nobreak
\par\medskip\Needspace{4\baselineskip}\noindent\textbf{Construction.}\par\smallskip
Throughout this proof, write $\delta=\delta_B$. Before giving the construction, we describe its \emph{equilibrium path}. The
grid $0<b_0<b_1<\cdots<b_N<1$, the prices $p_1,\ldots,p_N$, and the function
$r$ will be defined below. If $v\in[0,b_1)$, the first offer $p_1$ is rejected
and every later offer is $b_0$, which is accepted if and only if $v\ge b_0$.
If $v\in[b_n,b_{n+1})$ for some $n=1,\ldots,N-1$, the offers
$p_1,\ldots,p_n$ are accepted and $p_{n+1}$ is rejected. The same consumer
then purchases at $r(b_n)$ and exits. His replacement, and every subsequent
consumer, purchases at $b_n$. Finally, if $v\in[b_N,1]$, the offers
$p_1,\ldots,p_N$ are accepted, after which $b_N$ is offered and accepted
forever. Thus, for every $v$, the price and the posterior become constant after finitely many periods. If $v\in[b_n,b_{n+1})$, the limiting posterior is $F$ conditional on that interval, and the price is $b_n$. We now describe the construction. 

\par\smallskip\Needspace{3\baselineskip}\noindent\emph{Defining the grid.}
Let $\varepsilon>0$. For $\delta$ sufficiently close to one, we construct a
finite grid
\[
0<b_0<b_1<\cdots<b_N<1,
\]
of thresholds, where $b_1<\varepsilon$, $b_{n+1}-b_n<\varepsilon$ for
$n=1,\ldots,N-1$, and $b_N>1-\varepsilon$.

Define the function $r:[0,1]\to[0,1]$ as
\begin{equation}\label{eq:patient-design-reservation}
r(v):=\begin{cases}
v,&0\le v<b_0,\\
(1-\delta)v+\delta b_0,&b_0\le v\le1,
\end{cases}
\end{equation}
and note that $r$ is increasing, concave, and continuous. 

For $a,b\in[0,1]$, write $p(a,b) :=(1-\delta)b+\delta r(a)$ and, for $n=1,\ldots,N$, define \mbox{$p_n:=p(b_{n-1},b_n)$}. For every $b\in(0,1]$, let $\widehat p(b)$ be the solution to
\[
\max_{p\in[0,b]}p\frac{F(b)-F(p)}{F(b)-F(0)}.
\]
Write $p^1=\widehat p(1)$ for the static monopoly price, i.e., the maximizer of
$p[1-F(p)]$.

\Needspace{9\baselineskip}
\begin{lemma}\label{lem:patient-design-first-threshold}
For every $\varepsilon>0$, there exists $\underline\delta<1$ such that, for
all $\delta\in[\underline\delta,1)$, we can choose $b_1\in(0,p^1)$ to satisfy
\[
\bigl[(1-\delta)b_1+\delta\widehat p(b_1)\bigr]f(b_1)
=(1-\delta)[1-F(b_1)]
\qquad\text{and}\qquad b_1<\varepsilon.
\]
\end{lemma}

\begin{proof}[Proof of Lemma~\ref{lem:patient-design-first-threshold}]
We already know that $\widehat p(b)$ is unique, interior, and continuous
as a function of $b$. Its first-order condition is
\[
F(b)-F(\widehat p(b))=\widehat p(b)f(\widehat p(b)).
\]
We first show that
\begin{equation}\label{eq:patient-design-monopoly-limit}
\lim_{b\downarrow0}\frac{\widehat p(b)}b=\frac12.
\end{equation}
Let $b_k\downarrow0$ and take a subsequence along which
$\widehat p(b_k)/b_k$ converges to $q\in[0,1]$. Since
$0<\widehat p(b_k)/b_k<1$, convergence of subsequences is guaranteed by
compactness. The mean-value theorem implies the existence of 
$\xi_k\in(\widehat p(b_k),b_k)$ such that
\[
F(b_k)-F(\widehat p(b_k))=f(\xi_k)[b_k-\widehat p(b_k)].
\]
Combining this identity with the first-order condition and dividing by
$b_k$ gives
\[
\left(1-\frac{\widehat p(b_k)}{b_k}\right)f(\xi_k)
=\frac{\widehat p(b_k)}{b_k}f(\widehat p(b_k)).
\]
Because $0<\widehat p(b_k)<\xi_k<b_k\to0$, right-continuity of $f$ at zero
implies that $f(\widehat p(b_k))$ and $f(\xi_k)$ both converge to $f(0)$.
Taking limits therefore gives $(1-q)f(0)=qf(0)$. Thus every convergent
subsequence has limit $q=1/2$, which proves \eqref{eq:patient-design-monopoly-limit}.

Next, consider
\[
\Phi_\delta(b):=
\bigl[(1-\delta)b+\delta\widehat p(b)\bigr]\frac{f(b)}{1-F(b)}.
\]
For every constant $c>0$, we have
\[
\frac{\Phi_\delta(c(1-\delta))}{1-\delta}
\longrightarrow\frac{cf(0)}2
\qquad\text{as }\delta\uparrow1.
\]
Choose $0<c_-<2/f(0)<c_+$. For all $\delta$ sufficiently close to one, we then have
\[
\Phi_\delta(c_-(1-\delta))<1-\delta
<\Phi_\delta(c_+(1-\delta)).
\]
Continuity of $\Phi_\delta$ yields a solution
$b_1\in(c_-(1-\delta),c_+(1-\delta))$. We can thus choose $\delta$ sufficiently close to one to ensure that
$c_+(1-\delta)<\min\{p^1,\varepsilon\}$. Note that 
$b_1=O(1-\delta)$. This proves the result.
\end{proof}

Choose $b_1$ as in Lemma~\ref{lem:patient-design-first-threshold} and let $b_0=\widehat p(b_1)$.
Note that $b_0=O(1-\delta)$. We now define $b_2$ to $b_N$. Choose
$\bar b\in(\max(b_1,1-\varepsilon),1)$. Since $p$, $r$, and $F$ are
continuous and $1-F(a)\ge1-F(\bar b)>0$ for $a\le\bar b$, the function
\[
(a,b)\longmapsto p(a,b)\frac{1-F(b)}{1-F(a)}-r(a)
\]
is continuous on the compact set $[b_1,\bar b]^2$ and, hence, uniformly
continuous. Uniform continuity lets us choose a single bound $\rho$ on the gap between consecutive cutoffs that works for every $a\in[b_1,\bar b]$. On the diagonal, the value of the function is
\[
p(a,a)-r(a)=(1-\delta)[a-r(a)]
=(1-\delta)\delta(a-b_0)
\ge(1-\delta)\delta(b_1-b_0)>0.
\]
By uniform continuity, there exists $\rho>0$ such that, whenever
$b_1\le a\le b\le\bar b$ and $b-a<\rho$, the absolute difference between
the value at $(a,b)$ and its value at $(a,a)$ is less than
$\tfrac12(1-\delta)\delta(b_1-b_0)$. Therefore,
\begin{equation}\label{eq:patient-design-grid-strict}
p(a,b)\frac{1-F(b)}{1-F(a)}>r(a)
\end{equation}
under the same conditions.

Choose an integer $N\ge2$ sufficiently large that
\[
d:=\frac{\bar b-b_1}{N-1}<\min(\varepsilon,\rho),
\]
and set
\[
b_n=b_1+(n-1)d,\qquad n=1,\ldots,N.
\]
Then, $b_N=\bar b>1-\varepsilon$, every successive gap equals
$d<\varepsilon$, and \eqref{eq:patient-design-grid-strict} gives, for $n=1,\ldots,N-1$,
\begin{equation}\label{eq:patient-design-grid-profit}
p_{n+1}\frac{1-F(b_{n+1})}{1-F(b_n)}>r(b_n).
\end{equation}
Write $I_0=[0,b_1)$, $I_n=[b_n,b_{n+1})$ for $1\le n<N$, and
$I_N=[b_N,1]$. For an interval $I$, write $F_I$ for $F$ conditional on $I$.

\par\smallskip\Needspace{3\baselineskip}\noindent\emph{Implication of the choice of $b_1$.}
The function $r$ is increasing and concave, hence log-concave on
$(0,1]$. Since $1-F$ is log-concave, the function
$v\mapsto r(v)[1-F(v)]$ is log-concave. For $v>b_0$, its derivative is
\[
(1-\delta)[1-F(v)]-r(v)f(v).
\]
Lemma~\ref{lem:patient-design-first-threshold} says that this derivative is zero at $b_1$.
Therefore, $v\mapsto r(v)[1-F(v)]$ is maximized at $b_1$ and is decreasing
on $[b_1,1]$. We repeatedly use this observation below.

\par\smallskip\Needspace{3\baselineskip}\noindent\emph{Information design.} The
messages that can be sent depend on the period: $m_{p,n}$ can be sent only
in period $n$, for $n=1,\ldots,N$. The message $\varnothing$ can be sent from period two onward, and the message
$m_{r,n+1}$ from period $n+1$ onward, for $n=2,\ldots,N$. 
We also use messages $m_{b,n}$, for $n=1,\ldots,N$. If $n<N$, $m_{b,n}$
can be sent from period $n+3$ onward; $m_{b,N}$ can be sent from period
$N+1$ onward. Under the sellers' strategies, $m_{p,n}$ induces price $p_n$, and $m_{b,n}$ induces price $b_n$. The message $m_{r,n+1}$ induces price $r(b_{n-1})$, while $\varnothing$ induces price $b_0$.
No other messages can be sent.

For $n=2,\ldots,N$, note that
\[
p_n-r(b_n)=\delta(1-\delta)(b_{n-1}-b_0)>0.
\]
For $p\in[r(b_n),p_n]$, define
\begin{equation}\label{eq:patient-design-lottery}
\lambda_n(p):=\frac{p-r(b_n)}{p_n-r(b_n)} \in [0,1].
\end{equation}
The following rules specify the information design at every history.
\begin{enumerate}[label=\arabic*.,leftmargin=*]
  \item At the first period (empty history), send $m_{p,1}$ with probability one.
  \item Consider a consumer who entered at period $n$ when the message is \(m_{p,n}\), where
\(2\leq n\leq N\). At every history at which he remains active, if he
rejects an offer \(p\in[r(b_n),p_n]\), send \(m_{r,n+1}\) next
period with probability \(\lambda_n(p)\) and \(\varnothing\) with
probability \(1-\lambda_n(p)\). If he rejects any other offer, send
\(\varnothing\) with probability one. 
  \item After any rejection by the first consumer, i.e., the one entering when the message is $m_{p,1}$, or by a consumer who entered
at \(\varnothing\), send \(\varnothing\) next period with probability
one. This rule depends on the consumer's entry message, not the current
message. A consumer who entered at \(m_{p,n}\), with \(n\geq2\), remains
subject to Rule 2 even when the current message is \(\varnothing\). 
  \item After either decision by a consumer who entered at $m_{b,n}$,
  send $m_{b,n}$ again.
  \item If the current message is $m_{p,n}$ and $p_n$ is accepted,
  send $m_{p,n+1}$ when $n<N$, and send $m_{b,N}$ when $n=N$.
  \item If the current message is $m_{r,n+1}$ and $r(b_{n-1})$ is
  accepted, send $m_{b,n-1}$.
  \item After every other acceptance, send $\varnothing$.
\end{enumerate}

\par\smallskip\Needspace{3\baselineskip}\noindent\emph{Sellers.}
A seller who observes $\varnothing$ offers $b_0$. A seller who observes
$m_{p,n}$ offers $p_n$. A seller who observes $m_{r,n+1}$ offers
$r(b_{n-1})$. A seller who observes $m_{b,n}$ offers $b_n$.

\par\smallskip\Needspace{3\baselineskip}\noindent\emph{Consumers.}
A consumer who enters at $m_{p,n}$ accepts $p$ if and only if
$p\le R_n(v)$, where
\begin{equation}\label{eq:patient-design-learning-rule}
R_n(v):=\begin{cases}
r(v),&v<b_n,\\
\max (r(v),p_n),&v\ge b_n.
\end{cases}
\end{equation}
Since $p_1=r(b_1)$, we have $R_1=r$. For $n\ge2$, every price in
$[r(b_n),p_n]$ is accepted precisely when $v\ge b_n$. At every price
outside that interval, acceptance is equivalent to $p\le r(v)$.

A consumer who enters at $\varnothing$ accepts if and only if $p\le r(v)$.

A consumer who enters at $m_{b,n}$ accepts if and only if $p\le S_n(v)$,
where
\begin{equation}\label{eq:patient-design-terminal-rule}
S_n(v):=\begin{cases}
v,&0\le v<b_n,\\
(1-\delta)v+\delta b_n,&b_n\le v\le1.
\end{cases}
\end{equation}

Thus, the strategy a consumer follows depends only on his valuation, the current price and the message at which he entered the market. 
As we will see, two different messages at which a consumer enters the market correspond to two different public beliefs. The public belief is $F_{[b_{n-1},1]}$ when the message is $m_{p,n}$ and $n>1$, $F_{[b_n,b_{n+1})}$ when the message is $m_{b,n}$ (no consumers enter when the message is $m_{r,n+1}$) and $F_{[0,b_1)}$ when the message is $\varnothing$.\footnote{We let $b_{N+1}=1$.} Clearly, all acceptance rules are monotone in prices. Thus, the strategies satisfy all the postulated properties. 

\par\medskip\Needspace{4\baselineskip}\noindent\textbf{Optimality and Beliefs.}\par\smallskip
We first repeat the description of the equilibrium path. If $v\in I_0$,
the initial consumer rejects $p_1$ and the next message is $\varnothing$.
Every later offer is $b_0$, which is accepted if and only if $v\ge b_0$.
If $v\in I_n$, for $1\le n<N$, the offers $p_1,\ldots,p_n$ are accepted
and $p_{n+1}$ is rejected. Since $\lambda_{n+1}(p_{n+1})=1$, the next
message is $m_{r,n+2}$. The same consumer purchases at $r(b_n)$.
His replacement then receives $m_{b,n}$, and every subsequent offer is
$b_n$ and is accepted. If $v\in I_N$, all $N$ offers are accepted and
	$m_{b,N}$ is sent forever, with price $b_N$.

Under the prescribed strategies, $\varnothing$ occurs with positive probability only after $p_1$ has been rejected in period 1. Following that rejection, the platform sends $\varnothing$ in every subsequent period. It also sends $\varnothing$ at other histories, which have zero equilibrium probability. Observing $\varnothing$ therefore induces the public belief $F_{[0,b_1)}$. Similarly, when $n>1$, the message $m_{p,n}$ has positive probability only when the prices $(p_1,\dots,p_{n-1})$ have been offered and all have been accepted. Thus, upon observing $m_{p,n}$, the public belief is $F_{[b_{n-1},1)}$. The message $m_{r,n}$ has positive probability only when the prices $(p_1,\dots,p_{n-1})$ have been offered, the first $n-2$ prices have been accepted and $p_{n-1}$ is rejected. Thus, upon observing $m_{r,n}$, the public belief is $F_{[b_{n-2},b_{n-1})}$.  Finally, when $n<N$, the message $m_{b,n}$ has positive probability only when the prices $(p_1,\dots,p_{n}, p_{n+1}, r(b_n))$ have been offered, the first $n$ prices have been accepted, the price $p_{n+1}$ is rejected and $r(b_n)$ is accepted. Thus, upon observing $m_{b,n}$, the public belief is $F_{[b_{n},b_{n+1})}$. Upon observing $m_{b,N}$, the posterior is $F_{[b_N,1]}$. 

We now verify the  optimality of the sellers' strategies. Upon observing the message $\varnothing$ at period $t$, a seller assigns probability one to consumers using the acceptance rule $r$ -- see Rule 3. Clearly, if the seller offers a price $p \geq r(1)$, its expected demand is zero.  For any remaining price, let $\widehat{v}$ satisfy $p=r(\widehat{v})$.
If $\widehat{v}\le b_0$, the seller's expected profit, up to  the positive multiplicative constant $F(b_1)-F(0)$, is
\[
\widehat{v}[F(b_1)-F(\widehat{v})],
\]
which is maximized at $b_0$ by the definition of $b_0$. If
$b_0\le \widehat{v}\le b_1$, the expected profit is
\[
r(\widehat{v})[F(b_1)-F(\widehat{v})]\le \widehat{v}[F(b_1)-F(\widehat{v})]
\le b_0[F(b_1)-F(b_0)].
\]
If $\widehat{v}>b_1$, the expected demand is zero --  since beliefs are $F_{[0,b_1)}$. Thus, $b_0$ is optimal at $\varnothing$.

At $m_{p,1}$, the consumer uses $R_1=r$ and the seller has prior $F$.
Since $p_1=r(b_1)$ and $b_1$ maximizes $r(v)[1-F(v)]$, the initial price
$p_1$ is optimal.

At $m_{p,n}$, for $n=2,\ldots,N$, the posterior is $F_{[b_{n-1},1]}$
and the consumer uses $R_n$. The price $p_n$ gives expected profit
\[
p_n\frac{1-F(b_n)}{1-F(b_{n-1})}>r(b_{n-1})
\]
by \eqref{eq:patient-design-grid-profit}. Every price in $[r(b_n),p_n]$ sells to exactly the
same valuations as $p_n$, at a weakly lower price. At every price outside
this interval, the demand is governed by $r$. Again, a price $p > r(1)$ has zero demand.  For any remaining price, let $\widehat{v}$ satisfy $p=r(\widehat{v})$.  If
$\widehat{v}\le b_{n-1}$, revenue is at most $r(b_{n-1})$. If $\widehat{v}>b_{n-1}$,
revenue is
\[
r(\widehat{v})\frac{1-F(\widehat{v})}{1-F(b_{n-1})}\le r(b_{n-1}),
\]
because $r(v)[1-F(v)]$ is decreasing on $[b_1,1]$. Thus, $p_n$ is optimal.

At $m_{r,n+1}$, the posterior is $F_{[b_{n-1},b_n)}$ and the active
consumer uses $R_n$. Since the seller assigns probability one to $[v<b_n]$, the expected demand is induced by the acceptance rule $r$. Let $\widehat{v} \in [b_{n-1},b_n)$ satisfy $p=r(\widehat{v})$. The expected profit, up to the positive multiplicative constant $F(b_n)-F(b_{n-1})$, is: 
\[
r(\widehat{v})[F(b_n)-F(\widehat{v})].
\]
Its derivative satisfies
\begin{align*}
 (1-\delta)[F(b_n)-F(\widehat v)]-r(\widehat v)f(\widehat v) & =\underbrace{\bigl[(1-\delta)[1-F(\widehat v)]
       -r(\widehat v)f(\widehat v)\bigr]}_{\leq 0}
       -(1-\delta)[1-F(b_n)]\\ 
 &\leq -(1-\delta)[1-F(b_n)]<0,
\end{align*}
where the first term is nonpositive because $\widehat{v} \geq b_1$. 

Charging less than $r(b_{n-1})$ sells to all consumers, but at a lower price, and pricing above
$r(b_n)$ has zero expected demand. Hence, it is optimal to offer $r(b_{n-1})$.

At $m_{b,n}$, the consumer uses $S_n$, and the posterior is $F_{[b_n,b_{n+1})}$. (We define $b_{N+1}=1$.) Let $\widehat{v} \in [b_{n},b_{n+1})$ satisfy $p=S_n(\widehat{v})$. The expected profit, up to a positive multiplicative constant, is
\[
S_n(\widehat{v})[F(b_{n+1})-F(\widehat{v})].
\]
Since $S_n(\widehat{v})=r(\widehat{v})+\delta(b_n-b_0)$ on this range, its derivative is
\begin{align*}
&(1-\delta)[F(b_{n+1})-F(\widehat{v})]-S_n(\widehat{v})f(\widehat{v})\\
&\quad=\underbrace{\big[(1-\delta)[1-F(\widehat{v})]-r(\widehat{v})f(\widehat{v})\bigr]}_{\leq 0}
-(1-\delta)[1-F(b_{n+1})]-\delta(b_n-b_0)f(\widehat{v})<0.
\end{align*}
The expression in brackets is nonpositive because $\widehat{v}\ge b_n\ge b_1$.
Prices at or above $S_n(b_{n+1})$ have zero demand, apart from a possible
endpoint of zero probability. Therefore, $S_n(b_n)=b_n$ is optimal.

It remains to verify the optimality of the consumers' strategies. A consumer who entered at
$\varnothing$ receives $b_0$ after every rejection. For $v\ge b_0$,
buying rather than rejecting changes his payoff by
\[
(v-p)-\delta(v-b_0)=r(v)-p.
\]
For $v<b_0$, rejection gives zero and the difference is again
$v-p=r(v)-p$. The same argument applies to the initial consumer, whose
rule is $R_1=r$.

Consider a consumer who entered at $m_{p,n}$, for $2\le n\le N$.
At a price outside $[r(b_n),p_n]$, rejection leads next period to $b_0$; thus, using the acceptance rule $r$ is optimal. 
Now consider $p\in[r(b_n),p_n]$. The definition of $\lambda_n(p)$ gives
\begin{align}\label{eq:patient-design-indifference}
p& = \lambda_n(p)p_n + (1-\lambda_n(p))r(b_n)\\
&=   (1-\delta)b_n+
\delta\bigl[\lambda_n(p) r(b_{n-1})+(1-\lambda_n(p))b_0\bigr].
\end{align}
For $v\ge b_{n-1}$, if the consumer rejects $p$, he purchases at either continuation price, i.e., $b_0$ or $r(b_{n-1})$. To see this, note that if the consumer rejects $r(b_{n-1})$ after having rejected $p$, the offer is $b_0$ next period (since $r(b_{n-1}) <r(b_n))$, and
\[
[v-r(b_{n-1})]-\delta(v-b_0)=(1-\delta)(v-b_{n-1})\ge 0.
\]
Thus, the consumer has no incentive to reject $r(b_{n-1})$. Similarly, he has no incentive to reject $b_0$.  Thus, buying at $p$ rather than rejecting changes his payoff by
\[
v-p-\delta\bigl[\lambda_n(p)(v-r(b_{n-1}))+(1-\lambda_n(p))(v-b_0)\bigr]
=(1-\delta)(v-b_n).
\]
It is optimal to accept precisely when $v\ge b_n$ among valuations in
$[b_{n-1},1]$.

If $b_0\le v<b_{n-1}$, the consumer rejects $r(b_{n-1})$ after having rejected $p$ and then
purchases at $b_0$. The difference between accepting now and following
this continuation is
\begin{align*}
v-p - \delta^2 \lambda_n(p)(v-b_0) - \delta (1-\lambda_n(p))(v-b_0) &=
v-p-\delta[1-\lambda_n(p)(1-\delta)](v-b_0)\\
&=(1-\delta)\bigl[v-b_n+\delta\lambda_n(p)(v-b_{n-1})\bigr]\\
&<0.
\end{align*}
If $v<b_0$, then $p>b_0>v$, and every continuation offer before purchase
is at least $b_0$, so rejection is optimal. This verifies $R_n$ after
every history, including histories at which the consumer faces
$\varnothing$.

Finally, a consumer who entered at $m_{b,n}$ receives $b_n$ after every
rejection. If $v<b_n$, waiting gives zero, so he accepts precisely when
$p\le v$. If $v\ge b_n$, he purchases next period at $b_n$, and the
acceptance condition is
\[
v-p\ge\delta(v-b_n)
\quad\Longleftrightarrow\quad
p\le(1-\delta)v+\delta b_n.
\]
This is exactly $S_n$, including for valuations outside the seller's
posterior support.

Finally, if $v\in I_n$ for $1\le n<N$, the platform identifies that
interval after the rejection in period $n+1$. If $v\in I_0$, it identifies
$I_0$ after the first rejection; the response to $b_0$ in period two
further distinguishes $[0,b_0)$ from $[b_0,b_1)$. If $v\in I_N$, it
identifies $I_N$ after $N$ acceptances. All these intervals have length
less than $\varepsilon$, so learning is complete after $N$ periods.
Every rejection lottery on the equilibrium path is degenerate, since
$\lambda_n(p_n)=1$.
\end{proof}

\section{Consumer and producer surplus}\label{app:welfare}

\subsection{Short-lived consumer}\label{app:welfare-short-lived}

\begin{proof}[Proof of Theorem~\ref{prop:welfare}(i)]
\widowpenalty=10000\clubpenalty=10000
We construct the three vertices of the
attainable set and then combine them through public randomization.

\textit{The producer-optimal vertex $(\mathbb E[v]-\mathrm{CS}(\hat p),\mathrm{CS}(\hat p))$.}
Fix $\varepsilon>0$. After a finite time
$T(\varepsilon)$ the platform identifies either an interval
$I=[a,b)\subseteq[0,\hat p)$ with $b-a\leq\varepsilon$, or
$[\hat p,1]$. Thereafter, let the platform reveal the identified interval to
every seller. On $I$, charging $a$ guarantees revenue
$a\geq\mathbb E[v\mid v\in I]-\varepsilon$. Optimal expected revenue
is therefore at least this amount, and conditional consumer surplus
is at most $\varepsilon$. On $[\hat p,1]$, the monopoly price remains
$\hat p$. Let $\mathrm{PS}_t(\mathcal M)$ and $\mathrm{CS}_t(\mathcal M)$ denote expected producer and consumer surplus in period $t$, respectively. Averaging across intervals, for every $t>T(\varepsilon)$,
\[
\begin{aligned}
\mathbb E[v]-\mathrm{CS}(\hat p)-\varepsilon
&\leq\mathrm{PS}_t(\mathcal M)\leq\mathbb E[v]-\mathrm{CS}(\hat p),\\
\mathrm{CS}(\hat p)&\leq\mathrm{CS}_t(\mathcal M)\leq\mathrm{CS}(\hat p)+\varepsilon.
\end{aligned}
\]
For fixed $\varepsilon$, the learning phase has discounted weight
$1-\delta^{T(\varepsilon)}\to0$ as $\delta\uparrow1$. Letting
$\varepsilon$ decrease sufficiently slowly as $\delta\uparrow1$
gives the claimed vertex.

\textit{The consumer-optimal vertex $(\mathrm{PS}(\hat p),\mathbb E[v]-\mathrm{PS}(\hat p))$.}
Fix $\varepsilon>0$. We first choose small intervals near zero and $\hat p$ whose combined contribution to total surplus is less than $\varepsilon$. Choose $0<2\eta<b<\hat p$, with $b$ sufficiently
close to $\hat p$, such that
\[
\int_0^{2\eta}v\,dF(v)+\int_b^{\hat p}v\,dF(v)<\varepsilon.
\]
For $\gamma\in(0,\eta)$, use the construction in the proof of
Proposition~\ref{prop:learning-c} in Appendix~\ref{app:proof-main-learning},
choosing a mesh strictly smaller than $\gamma$ and including $b$ as a gridpoint.
Let $a$ be the smallest gridpoint weakly above $\eta$. Then we obtain a partition:
\[
[0,a),\quad K_i=[\ell_i,u_i)\ (i=1,\ldots,N),\quad
[b,\hat p),\quad[\hat p,1],
\]
where $a\in[\eta,\eta+\gamma)$, the $K_i$ partition $[a,b)$, and
$\max_i(u_i-\ell_i)\leq\gamma$. Without loss of generality, index the
intervals so that $\ell_1<\cdots<\ell_N$. This construction ensures that the
platform identifies the cell containing $v^*$ in finite time.

\textit{Uniform-profit segmentation of \citet{bergemann2015limits} in an auxiliary economy.}

We construct a finite auxiliary market by placing the probability mass of each cell $K_i$ at its lower endpoint $\ell_i$, and the mass of $[\hat p,1]$ at $\hat p$.\footnote{The auxiliary market retains the original weights on $[a,b)\cup[\hat p,1]$, so its total mass is less than one. Normalizing these weights leaves optimal prices and the segmentation unchanged.} The corresponding masses are
\[
\alpha_i:=F(u_i)-F(\ell_i),\qquad h:=1-F(\hat p).
\] Demand in the auxiliary market is weakly lower at every price and unchanged at $\hat p$. Hence, $\hat p$ remains a monopoly price, yielding revenue $\mathrm{PS}(\hat p)$.

We use the direct uniform-profit segmentation of
\citet{bergemann2015limits}. Define
\[
B_i:=h+\sum_{k>i}\alpha_k,\qquad
\theta_i:=\frac{\ell_i\alpha_i}{\mathrm{PS}(\hat p)-\ell_iB_i},\qquad
s_1:=1,\qquad s_{i+1}:=s_i(1-\theta_i).
\]
Because $\hat p$ is the unique monopoly price under the prior and
$\ell_i<b<\hat p$, we have $\mathrm{PS}(\hat p)>\ell_i(\alpha_i+B_i)$,
so $\theta_i\in(0,1)$ and $s_i>0$. For auxiliary valuation $\ell_k$, send
message $m_i$ with probability $s_i\theta_i$ for each $i<k$ and $m_k$
with probability $s_k$. For auxiliary valuation $\hat p$, send $m_i$
with probability $s_i\theta_i$ for every $i$ and $m_H$ with probability
$s_{N+1}$. These probabilities sum to one because
\[
\sum_{i<k}s_i\theta_i+s_k=1,
\qquad
\sum_{i=1}^Ns_i\theta_i+s_{N+1}=1.
\]
In the auxiliary economy, the seller is indifferent between $\ell_i$ and $\hat p$ after $m_i$; select $\ell_i$. After $m_H$, select the optimal price $\hat p$. These prescribed prices achieve efficient trade and aggregate producer surplus $\mathrm{PS}(\hat p)$. We next verify that they remain optimal in the original economy.

\textit{Implementation in the original economy.}
After learning, apply the same message probabilities to each $v\in K_k$
as to auxiliary valuation $\ell_k$, and to each $v\in H:=[\hat p,1]$
as to $\hat p$. Reveal each omitted region through a separate message,
inducing its conditional monopoly price.

\Needspace{5\baselineskip}
After message $m_i$, the seller's unnormalized posterior assigns the prior
measure to $K_i$, $\theta_i$ times the prior measure to
$\bigcup_{k>i}K_k\cup H$, and zero measure elsewhere. We recommend price
$\ell_i$, which yields
\[
\ell_i(\alpha_i+\theta_iB_i)=\theta_i \mathrm{PS}(\hat p).
\]
A lower price serves the same consumers at a lower margin. At any price
$p\geq u_i$, the $K_i$ component generates no demand, so profit is at most
\[
\theta_i p[1-F(p)]\leq\theta_i \mathrm{PS}(\hat p).
\]
It remains to consider $p\in(\ell_i,u_i)$. On this interval, profit is
\[
\pi_i(p)=p\{F(u_i)-F(p)+\theta_iB_i\}.
\]
Since $[\eta,b]$ is bounded away from the unique monopoly price, 
\[
\kappa:=\min_{p\in[\eta,b]}
\{\mathrm{PS}(\hat p)-p[1-F(p)]\}>0.
\]
Moreover,
\[
\mathrm{PS}(\hat p)-\ell_iB_i
\geq \mathrm{PS}(\hat p)-\ell_i[1-F(\ell_i)]\geq\kappa,
\qquad
\theta_iB_i\leq\frac{b}{\kappa}\alpha_i.
\]
Because $\alpha_i=O(\gamma)$ uniformly and
$\min_{p\in[\eta,b]}pf(p)>0$, for every $p\in(\ell_i,u_i)$,
\[
\pi_i'(p)
\leq\alpha_i+\theta_iB_i-\min_{x\in[\eta,b]}xf(x)<0
\]
when $\gamma$ is sufficiently small. Thus, $\ell_i$ is optimal after $m_i$.
After $m_H$, the posterior
is $F_{[\hat p,1]}$, under which $\hat p$ is optimal.

Every valuation in $\bigcup_iK_i\cup H$ trades, and seller profit from
these messages is
\[
\mathrm{PS}(\hat p)\left(\sum_{i=1}^Ns_i\theta_i+s_{N+1}\right)=\mathrm{PS}(\hat p).
\]
The omitted regions contribute nonnegative surplus totaling at most
\[
\int_0^a v\,dF(v)+\int_b^{\hat p}v\,dF(v)<\varepsilon.
\]
Therefore, in every period after learning,
\[
\begin{aligned}
\mathrm{PS}(\hat p)&\leq\mathrm{PS}_t(\mathcal M)\leq \mathrm{PS}(\hat p)+\varepsilon,\\
\mathbb E[v]-\mathrm{PS}(\hat p)-\varepsilon
&\leq\mathrm{CS}_t(\mathcal M)\leq \mathbb E[v]-\mathrm{PS}(\hat p).
\end{aligned}
\]

For fixed $\varepsilon$, learning ends in finite time, so its discounted
weight vanishes as $\delta\uparrow1$. Letting $\varepsilon$ decrease
sufficiently slowly as $\delta\uparrow1$ therefore yields the
consumer-optimal vertex $(\mathrm{PS}(\hat p),\mathbb E[v]-\mathrm{PS}(\hat p))$.

\textit{The static vertex $(\mathrm{PS}(\hat p),\mathrm{CS}(\hat p))$.}
If the platform conceals the entire history, every seller charges
$\hat p$. The surplus pair is $(\mathrm{PS}(\hat p),\mathrm{CS}(\hat p))$ in every period and hence
for every $\delta$.

\textit{The attainable set.}
We have shown that the producer-optimal, consumer-optimal, and static
vertices are asymptotically attainable in the sense of
Definition~\ref{def:attainable-surplus}. Public
randomization before play, independently of $v$, across the three
associated information designs therefore attains every point in the
triangle $\mathcal A_{\mathrm{SL}}$ stated in Theorem~\ref{prop:welfare}(i).

Conversely, a seller can ignore the platform's message and charge
$\hat p$, so expected producer surplus in every period is at least
$\mathrm{PS}(\hat p)$. By the price bound underlying Theorem~\ref{thm:main-learning}(i),
no design induces a price above $\hat p$. A short-lived consumer's
surplus is therefore at least $\max\{0,v-\hat p\}$, yielding expected
consumer surplus at least $\mathrm{CS}(\hat p)$. Total surplus cannot exceed $\mathbb E[v]$.
Hence, for every design and induced equilibrium,
\[
\mathrm{PS}_\delta(\mathcal M)\geq \mathrm{PS}(\hat p),\qquad
\mathrm{CS}_\delta(\mathcal M)\geq \mathrm{CS}(\hat p),\qquad
\mathrm{PS}_\delta(\mathcal M)+\mathrm{CS}_\delta(\mathcal M)\leq \mathbb E[v].
\]
These inequalities are preserved by public randomization and by
limits as $\delta\uparrow1$, excluding every outcome outside the
triangle. This proves part~(i).
\end{proof}

\subsection{Long-lived consumer}\label{app:welfare-long-lived}

\begin{proof}[Proof of Theorem~\ref{prop:welfare}(ii)]
\widowpenalty=10000\clubpenalty=10000
Set $\delta_B=\delta$. We establish the three vertices of the
attainable set and then combine them through public randomization.

\textit{The producer-optimal vertex $(\mathbb E[v],0)$.}
Fix $\varepsilon\in(0,1)$ and use the construction of
Theorem~\ref{prop:long-lived-learning}. We show that the time
$T(\varepsilon,\delta)$ after which every seller earns at least
$v-\varepsilon$ can be chosen to grow at most logarithmically in
$1/(1-\delta)$. We establish this bound using a geometric grid: each step increases the current cutoff by a fixed proportion, except for the final step.

Lemma~\ref{lem:patient-design-first-threshold} and
\eqref{eq:patient-design-monopoly-limit} imply
$b_1\sim2(1-\delta)/f(0)$ and $b_0/b_1\to1/2$.
For $b_1\le a\le b\le1-\varepsilon/2$, the margin in
\eqref{eq:patient-design-grid-strict}, evaluated at $b=a$, is
\[
p(a,a)-r(a)=(1-\delta)\delta(a-b_0)\ge(1-\delta)a/8
\]
for $\delta$ sufficiently close to one. Before setting $b=a$, the margin in the grid inequality has a derivative with respect to $b$ that is uniformly $O_\varepsilon(1-\delta)$, because $p(a,b)=O(1-\delta)$,
$f$ is bounded, and $1-F(a)$ is bounded away from zero. Thus the
inequality remains strict whenever $b-a\le\eta a$, for some sufficiently
small $\eta\in(0,\varepsilon/2)$ independent of $\delta$. We may therefore
use the grid
\[
b_{t+1}=\min\{(1+\eta)b_t,1-\varepsilon/2\},
\]
stopping at $b_N=1-\varepsilon/2$. All gaps are smaller than
$\varepsilon$, and the equilibrium verification is unchanged. This grid
has $N=O_\varepsilon(\log(1/(1-\delta)))$ points. Allowing two further
periods for the permanent prices to take effect gives
\[
T(\varepsilon,\delta)=N+2
=O_\varepsilon\!\left(\log\frac1{1-\delta}\right).
\]

\Needspace{5\baselineskip}
From period $T(\varepsilon,\delta)$ onward, seller revenue is at least
$v-\varepsilon$ for every valuation, including $v<b_0<\varepsilon$,
where revenue is zero. Revenue before that time is nonnegative, so
\[
\mathrm{PS}_\delta(\mathcal M)
\ge\delta^{T(\varepsilon,\delta)-1}(\mathbb E[v]-\varepsilon).
\]
For fixed $\varepsilon$, the logarithmic bound implies
$(1-\delta)T(\varepsilon,\delta)\to0$, so the right-hand side converges to
$\mathbb E[v]-\varepsilon$. Letting $\varepsilon$ decrease sufficiently
slowly as $\delta\uparrow1$ yields producer surplus $\mathbb E[v]$ in the
limit. Nonnegativity and the total-surplus bound then imply that consumer
surplus converges to zero, establishing the vertex $(\mathbb E[v],0)$.

\textit{The consumer-optimal vertex $(0,\mathbb E[v])$.}
Let $\mathcal M^{\mathrm{ND}}$ conceal the entire history by sending the same
message after every history. We construct an equilibrium with a constant price: following a price increase, consumers can wait for the prescribed price next period. Define the generalized failure rate
$g(p):=pf(p)/[1-F(p)]$.
Log-concavity implies that the hazard rate $f(p)/[1-F(p)]$ is nondecreasing,
so $g$ is strictly increasing. Moreover, $g(0)=0$, and the first-order
condition for the unique static monopoly price gives $g(\hat p)=1$. For each
$\delta\in(0,1)$, therefore, there is a unique
$p_\delta^{\mathrm{ND}}\in(0,\hat p)$ satisfying
$g(p_\delta^{\mathrm{ND}})=1-\delta$, and
$p_\delta^{\mathrm{ND}}\downarrow0$ as $\delta\uparrow1$.

\begin{proposition}[No disclosure]\label{prop:no-disclosure-equilibrium}
Consider the information design $\mathcal M^{\mathrm{ND}}$. For every
$\delta\in(0,1)$, there is a stationary equilibrium with constant on-path
price $p_\delta^{\mathrm{ND}}$.
\end{proposition}

\begin{proof}
If a seller charges $p\leq p_\delta^{\mathrm{ND}}$, a
consumer accepts if and only if $v^*\geq p$. If instead
$p>p_\delta^{\mathrm{ND}}$, the consumer accepts if and only if
\[
v^*\geq \tau_\delta(p)
:=\frac{p-\delta p_\delta^{\mathrm{ND}}}{1-\delta}.
\]
This strategy is optimal when all future sellers charge
$p_\delta^{\mathrm{ND}}$: the cutoff $\tau_\delta(p)$ equates the payoff from
buying now with that from waiting one period, while a price weakly below the
future price is accepted whenever it does not exceed the valuation.

Consider a seller's deviation. For $p\leq p_\delta^{\mathrm{ND}}$, expected
profit is $p[1-F(p)]$, which is increasing because
$g(p)\leq g(p_\delta^{\mathrm{ND}})=1-\delta<1$. For
$p>p_\delta^{\mathrm{ND}}$, write $x=\tau_\delta(p)$, so that
$p=(1-\delta)x+\delta p_\delta^{\mathrm{ND}}$. Expected profit is
\[
\Pi_\delta(x)
=\bigl[(1-\delta)x+\delta p_\delta^{\mathrm{ND}}\bigr][1-F(x)],
\]
with derivative
\[
\frac{\Pi_\delta'(x)}{1-F(x)}
=(1-\delta)
-\bigl[(1-\delta)x+\delta p_\delta^{\mathrm{ND}}\bigr]
\frac{f(x)}{1-F(x)}.
\]
The second term is nondecreasing in $x$, and at
$x=p_\delta^{\mathrm{ND}}$ it equals
$g(p_\delta^{\mathrm{ND}})=1-\delta$. Hence $\Pi_\delta$ is nonincreasing for
$x\geq p_\delta^{\mathrm{ND}}$; prices for which $\tau_\delta(p)>1$ yield zero
demand. Thus, charging $p_\delta^{\mathrm{ND}}$ is optimal, establishing the
stationary equilibrium.
\end{proof}

Expected consumer surplus is constant across periods in this equilibrium. Normalized discounted consumer surplus therefore satisfies
\[
\mathrm{CS}_\delta(\mathcal M^{\mathrm{ND}})
=\int_{p_\delta^{\mathrm{ND}}}^1(v-p_\delta^{\mathrm{ND}})\,dF(v)
\longrightarrow \mathbb E[v]
\qquad\text{as }\delta\uparrow1.
\]
Nonnegativity and the total-surplus bound then imply
$\mathrm{PS}_\delta(\mathcal M^{\mathrm{ND}})\to0$.
Thus this design and its selected equilibria attain $(0,\mathbb E[v])$.

\textit{The vertex $(0,0)$.}
The next proposition constructs an information design and a stationary
equilibrium in which sellers charge a constant price along the equilibrium
path. This price converges to one as $\delta\uparrow1$, so trade vanishes
in the limit.

\begin{proposition}[Vanishing surplus]\label{prop:vanishing-surplus-equilibrium}
There exist $\bar\delta\in(0,1)$ and information designs
$\mathcal M^0_\delta$, for $\delta\in(\bar\delta,1)$, each admitting a
stationary equilibrium in which sellers charge the same price
$p_\delta^*$ in every period along the equilibrium path. Moreover,
$p_\delta^*\to1$ as $\delta\uparrow1$.
\end{proposition}

\begin{proof}
\textit{Construction of $p_\delta^*$.}
For each $\delta$, select a full-disclosure equilibrium from
Proposition~\ref{prop:long-lived-full-disclosure}, including its
continuation after arbitrary rejected offers. Write $P_\delta$ and
$Q_\delta$ for the corresponding nondecreasing price and reservation-price
functions in \eqref{eq:no-gap-policy} of Online Appendix~\ref{app:long-lived-full-disclosure}. Recall that
Corollary~\ref{prop:full-disclosure-patient-prices} in Online Appendix~\ref{app:long-lived-full-disclosure} implies
$P_\delta(1)\to0$ as $\delta\uparrow1$, and hence
\[
Q_\delta(1)=1-\delta+\delta P_\delta(1)\longrightarrow0.
\]

For $\delta$ sufficiently close to one, define $p_\delta^*$ as the largest
solution in $(0,1)$ of
\[
p_\delta^*[1-F(p_\delta^*)]=2Q_\delta(1).
\]
The static revenue function is continuous, positive on $(0,1)$, and zero
at one. Since $Q_\delta(1)\to0$, this solution exists for $\delta$
sufficiently close to one and satisfies $p_\delta^*\to1$.

\textit{Information design.}
The platform sends a concealing message $H$ initially and after every
acceptance. Rejected offers may trigger a full-disclosure phase, which lasts until the current consumer purchases. The information design follows these rules:
\begin{enumerate}
\item If an offer $p<Q_\delta(p_\delta^*)$ is rejected at $H$, initiate the
selected full-disclosure continuation following rejection of that offer
from prior $F$.
\item If an offer $p\in[Q_\delta(p_\delta^*),p_\delta^*]$ is rejected at
$H$, initiate the full-disclosure continuation at posterior
$F_{[0,p_\delta^*]}$ with probability
\[
\theta(p)=\frac{p_\delta^*-p}{p_\delta^*-Q_\delta(p_\delta^*)}
=\frac{p_\delta^*-p}{\delta[p_\delta^*-P_\delta(p_\delta^*)]},
\]
and send $H$ otherwise.
\item If an offer $p>p_\delta^*$ is rejected at $H$, send $H$.
\item Whenever disclosure is initiated under (i) or~(ii), follow the
selected full-disclosure continuation until the incumbent purchases,
then send $H$ to the next seller. Reveal the information defining the
continuation's initial posterior and subsequent transactions, while
keeping earlier transactions concealed.
\end{enumerate}
These rules apply after every history. In particular, the first rule
uses the complete disclosure continuation after the actual rejected
offer, including any off-path randomization.

The lottery is well defined because monotonicity of $Q_\delta$ and the
choice of $p_\delta^*$ give
$Q_\delta(p_\delta^*)\leq Q_\delta(1)\leq p_\delta^*/2<p_\delta^*$,
so $\theta(p)\in[0,1]$ throughout the interval in rule~(ii).

\Needspace{4\baselineskip}
\textit{Seller strategies.}
A seller receiving $H$ charges $p_\delta^*$. After any message in a
full-disclosure continuation, the seller uses the corresponding price
strategy of the selected full-disclosure equilibrium.

\textit{Consumer strategies.}
Every consumer enters at $H$. At this message, a consumer with valuation
$v$ accepts an offer $p$ if and only if $p\leq R(v)$, where
\[
R(v)=
\begin{cases}
Q_\delta(v),&v\leq p_\delta^*,\\
(1-\delta)v+\delta p_\delta^*,&v>p_\delta^*.
\end{cases}
\]
During disclosure, the consumer follows the selected full-disclosure
strategy on the posterior support and its sequentially optimal
completion outside that support.

\textit{Optimality and beliefs.}
We first verify consumer incentives. At $H$, continuation play gives
$U(v)=(v-p_\delta^*)_+$. Let $V(v)$ be the value before the first offer in
the disclosure continuation at $F_{[0,p_\delta^*]}$; for $v\geq p_\delta^*$, it equals
$v-P_\delta(p_\delta^*)$. For $p<Q_\delta(p_\delta^*)$, the inherited disclosure continuation makes
the prescribed reservation rule optimal. For $p>p_\delta^*$, rejection returns
to $H$, giving reservation price $(1-\delta)v+\delta p_\delta^*$ for $v>p_\delta^*$;
valuations $v\leq p_\delta^*$ reject.
For $p\in[Q_\delta(p_\delta^*),p_\delta^*]$, the gain from accepting rather than rejecting is
\[
A(v,p)=v-p-\delta\{\theta(p)V(v)+[1-\theta(p)]U(v)\}.
\]
For $v\leq p_\delta^*$, at $p=Q_\delta(p_\delta^*)$ rejection initiates
disclosure with certainty. The consumer can buy at the next offer
$P_\delta(p_\delta^*)$, so $V(v)\geq v-P_\delta(p_\delta^*)$. Using
\eqref{eq:no-gap-policy} in Online Appendix~\ref{app:long-lived-full-disclosure},
\[
A\bigl(v,Q_\delta(p_\delta^*)\bigr)
\leq(1-\delta)(v-p_\delta^*)\leq0.
\]
At $p=p_\delta^*$, the gain is $v-p_\delta^*\leq0$.
Since $A(v,p)$ is affine in $p$, consumers with these valuations reject throughout the interval, with ties resolved according to the reservation rule.
For $v>p_\delta^*$, substitution gives
$A(v,p)=(1-\delta)(v-p_\delta^*)>0$. Thus the prescribed rule is optimal
at every offer.

During disclosure, the supported valuations lie in $[0,p_\delta^*]$,
where $R$ agrees with the selected full-disclosure strategy. All consumers
enter at $H$ and use the same rule, with the specified sequentially
optimal completion outside the posterior support. The construction
therefore satisfies stationarity and monotonicity, including after a
consumer's own deviation.

\Needspace{4\baselineskip}
We next verify seller incentives. At $H$, an offer below $Q_\delta(p_\delta^*)$ yields revenue at most $Q_\delta(1)$,
strictly less than $p_\delta^*[1-F(p_\delta^*)]=2Q_\delta(1)$. Offers in $[Q_\delta(p_\delta^*),p_\delta^*]$
serve the same upper tail and yield the highest revenue at $p_\delta^*$.
An offer $p>p_\delta^*$ induces cutoff $x=(p-\delta p_\delta^*)/(1-\delta)>p_\delta^*$.
If $x\leq1$, then $p<x$, and the choice of $p_\delta^*$ as the largest
solution of the defining revenue equation gives
\[
p[1-F(x)]\leq x[1-F(x)]\leq p_\delta^*[1-F(p_\delta^*)].
\]
If $x>1$, revenue is zero. Thus $p_\delta^*$ is optimal. Sellers in disclosure continuations behave optimally by following the selected full-disclosure equilibrium.

At $H$, the seller's posterior is $F$, since every valuation generates
$H$ on path. Disclosure begins with the posterior induced by rejection
of the offer; the lottery adds no information conditional on rejection.
Within disclosure, including after zero-probability histories, use the
belief system of the selected full-disclosure equilibrium.

Finally, $\theta(p_\delta^*)=0$, so every on-path decision is followed by $H$.
Thus every seller charges $p_\delta^*$ in every period along the
equilibrium path, and $p_\delta^*\to1$ as $\delta\uparrow1$.
\end{proof}

In this equilibrium, trade occurs in every period when $v^*>p_\delta^*$
and never occurs otherwise.
Expected flows are constant over time, so the resulting design
$\mathcal M^0_\delta$ satisfies
\[
\begin{aligned}
\mathrm{PS}_\delta(\mathcal M^0_\delta)
&=p_\delta^*[1-F(p_\delta^*)]\longrightarrow0,\\
\mathrm{CS}_\delta(\mathcal M^0_\delta)
&=\int_{p_\delta^*}^1(v-p_\delta^*)\,dF(v)\longrightarrow0.
\end{aligned}
\]
Thus $(0,0)$ is asymptotically attainable.

\Needspace{6\baselineskip}
\textit{The attainable set.}
Public randomization before play, independently of $v$, across the three
information designs associated with the three vertices attains every
point in $\mathcal A_{\mathrm{LL}}$. Conversely, nonnegativity and the
total-surplus bound hold under every design and are preserved by
public randomization and limits. Thus no outcome outside the triangle
is attainable, proving part~(ii).
\end{proof}

\end{appendices}

\clearpage
\phantomsection
\section*{Online Appendix (Not for publication)}
\addcontentsline{toc}{section}{Online Appendix (Not for publication)}
\setcounter{section}{0}
\renewcommand{\thesection}{O\Alph{section}}
\renewcommand{\theHsection}{online.\Alph{section}}

Section~\ref{oa:short-lived-consumers} studies short-lived consumers: \ref{app:short-lived-full-disclosure} analyzes learning under full disclosure, and \ref{oa:competing-sellers} allows for competing sellers. Section~\ref{oa:long-lived-consumers} studies long-lived consumers: \ref{app:stationarity-public-beliefs} clarifies stationarity, \ref{app:long-lived-full-disclosure} analyzes full disclosure, \ref{app:moderately patient} establishes learning for arbitrarily patient consumers, and \ref{app:belief-consistency} examines belief consistency.

\section{Short-lived consumers}\label{oa:short-lived-consumers}

\subsection{Full disclosure with short-lived consumers}\label{app:short-lived-full-disclosure}

Under \emph{full disclosure}, each new seller observes the current characteristic and the entire history of characteristics, prices,
and purchase decisions, and maximizes current expected profit.

Accepted and rejected offers narrow the set of possible valuations. We characterize the limiting set and illustrate how the order of arrivals affects what the platform learns.

\paragraph{Recursive prices and learning.}
For a rectangle $R=\prod_{c\in\mathcal C}[\ell_c,u_c]\subseteq[0,1]^C$,
with $\ell_c<u_c$ for every $c$, define
\begin{equation}\label{eq:short-lived-fd-price}
p_c(R)
 :=\argmax_{p\in[\ell_c,u_c]}
 p\,\mathbb{P}_F(v_c\geq p\mid\mathbf{v}\in R)
 =\argmax_{p\in[\ell_c,u_c]}
 p\int_{R\cap\{\mathbf{v}:v_c\geq p\}}f(\mathbf{v})\,d\mathbf{v}.
\end{equation}
This price is unique under the maintained assumptions. Fix a realized profile
$\mathbf{v}^*$ and an arrival sequence $\mathbf{c}=(c_1,c_2,\ldots)$. Starting from
$R_0(\mathbf{v}^*,\mathbf{c})=[0,1]^C$, the period-$t$ price and the rectangle after the purchase decision
are given recursively by
\begin{equation}\label{eq:short-lived-fd-recursion}
\begin{aligned}
p_t(\mathbf{v}^*,\mathbf{c})&=p_{c_t}\bigl(R_{t-1}(\mathbf{v}^*,\mathbf{c})\bigr),\\
R_t(\mathbf{v}^*,\mathbf{c})&=R_{t-1}(\mathbf{v}^*,\mathbf{c})\cap
\begin{cases}
\{\mathbf{v}:v_{c_t}\geq p_t(\mathbf{v}^*,\mathbf{c})\},&\text{if }v_{c_t}^*\geq p_t(\mathbf{v}^*,\mathbf{c}),\\[2pt]
\{\mathbf{v}:v_{c_t}<p_t(\mathbf{v}^*,\mathbf{c})\},&\text{if }v_{c_t}^*<p_t(\mathbf{v}^*,\mathbf{c}).
\end{cases}
\end{aligned}
\end{equation}
Both $p_t(\mathbf{v}^*,\mathbf{c})$ and $R_t(\mathbf{v}^*,\mathbf{c})$ depend only on the first
$t$ arrivals; $R_{t-1}(\mathbf{v}^*,\mathbf{c})$ depends only on the first $t-1$.

An acceptance raises the lower bound for the arriving characteristic; a rejection
lowers its upper bound. The other coordinate bounds do not change, although
their conditional distributions generally do. We include interval endpoints when writing $R_t(\mathbf{v}^*,\mathbf{c})$;
because valuations have a density, this does not affect posterior beliefs.
Write $R_t(\mathbf{v}^*,\mathbf{c})=\prod_c[\ell_{c,t}(\mathbf{v}^*,\mathbf{c}),u_{c,t}(\mathbf{v}^*,\mathbf{c})]$
and define
\[
R_\infty(\mathbf{v}^*,\mathbf{c})
:=\bigcap_{t\geq0}R_t(\mathbf{v}^*,\mathbf{c})
=\prod_c[\ell_{c,\infty}(\mathbf{v}^*,\mathbf{c}),u_{c,\infty}(\mathbf{v}^*,\mathbf{c})],
\]
where
\[
\ell_{c,\infty}(\mathbf{v}^*,\mathbf{c}):=\lim_t\ell_{c,t}(\mathbf{v}^*,\mathbf{c}),\qquad
u_{c,\infty}(\mathbf{v}^*,\mathbf{c}):=\lim_tu_{c,t}(\mathbf{v}^*,\mathbf{c}).
\]
These limits exist because the lower bounds increase, the upper bounds decrease, and all bounds lie in $[0,1]$.

\Needspace{6\baselineskip}
\begin{proposition}[Learning under full disclosure]\label{prop:short-lived-fd-learning}
Fix $\mathbf{v}^*\in(0,1)^C$ and arrival probabilities $\lambda_c>0$ for every $c$.
\begin{enumerate}[label=(\roman*),leftmargin=2em,itemsep=6pt,topsep=6pt]
\item For almost every arrival sequence, full disclosure yields a limiting
rectangle $R_\infty(\mathbf{v}^*,\mathbf{c})$ of strictly positive prior probability.
The platform's posterior after period $t$ is $F(\,\cdot\mid R_t(\mathbf{v}^*,\mathbf{c}))$ and
converges to the prior conditional on the limiting rectangle $R_\infty(\mathbf{v}^*,\mathbf{c})$,
\begin{equation}\label{eq:short-lived-fd-posterior}
F(\,\cdot\mid R_\infty(\mathbf{v}^*,\mathbf{c})).
\end{equation}
\item Conditional on $\mathbf{v}^*$, the learning outcome has a probability
distribution over rectangles induced by the arrival process. For every
measurable collection $\mathcal A$ of rectangles, this distribution is
\begin{equation}\label{eq:short-lived-fd-law}
\Pi_{\mathbf{v}^*,\lambda}(\mathcal A)
 =\mathbb{P}_\lambda\!\left(R_\infty(\mathbf{v}^*,\mathbf{c})\in\mathcal A\right),
\end{equation}
where $\mathbb{P}_\lambda$ is the iid law of the characteristic sequence and
$R_\infty(\mathbf{v}^*,\mathbf{c})$ is determined by \eqref{eq:short-lived-fd-price}--\eqref{eq:short-lived-fd-recursion}.
\end{enumerate}
\end{proposition}

\begin{proof}[Proof of Proposition~\ref{prop:short-lived-fd-learning}]
\emph{Part (i).}
Every rectangle reached at a finite date has positive volume. Starting from
$R_0(\mathbf{v}^*,\mathbf{c})=[0,1]^C$, an acceptance leaves a positive-width interval:
the chosen price is below the current upper bound, since a price at that bound
yields zero profit whereas a lower price yields positive profit. A rejection
also leaves a positive-width interval because
the rejected price strictly exceeds $v_{c_t}^*$ and hence the current lower
bound. Arrivals are independent of valuations, and each purchase decision
adds exactly the inequality in \eqref{eq:short-lived-fd-recursion}. Successive Bayesian
updating therefore gives $F(\,\cdot\mid R_t(\mathbf{v}^*,\mathbf{c}))$ at every finite date.

\emph{Positive probability of the limiting rectangle.}
We first show that only finitely many rejections occur. Each rejection reduces the relevant upper bound by a fixed proportion, so infinitely many rejections would contradict the strictly positive realized valuation.

The maintained density is bounded above and bounded away from zero on the cube.
To see this, let $m>0$ be its smallest value at a vertex. Log-concavity gives
$f(\mathbf{v})\geq m$ everywhere. With $z=(1/2,\ldots,1/2)$, it also gives
$f(z)^2\geq f(\mathbf{v})f(\mathbf 1-\mathbf{v})\geq m f(\mathbf{v})$.
Hence $m\leq f\leq M:=f(z)^2/m<\infty$.

For a rectangle $R=\prod_c[\ell_c,u_c]$, let $R_{-c}:=\prod_{d\ne c}[\ell_d,u_d]$ denote its projection onto the other coordinates, and write
\[
g_c(x):=\int_{R_{-c}}f(x,v_{-c})\,dv_{-c},
\qquad V_{-c}:=\operatorname{vol}(R_{-c}).
\]
Then $mV_{-c}\leq g_c(x)\leq MV_{-c}$ on $[\ell_c,u_c]$.
If the optimal price $p=p_c(R)$ is rejected, then
$p>v_c^*\geq\ell_c$, so it is an interior optimum. Its first-order condition,
$p\,g_c(p)=\int_p^{u_c}g_c(x)\,dx$, implies $mp\leq M(u_c-p)$ and hence
$p\leq q u_c$, where $q:=M/(M+m)<1$.
Every rejection thus reduces that coordinate's upper bound by a factor of at
most $q$. Infinitely many rejections would force its upper bound to zero,
contradicting $v_c^*>0$. There are therefore only finitely many rejections.
Each final upper bound is strictly above $v_c^*$, while each limiting lower
bound is at most $v_c^*$. Thus $R_\infty(\mathbf{v}^*,\mathbf{c})$ has positive volume and
$F(R_\infty(\mathbf{v}^*,\mathbf{c}))>0$.

\emph{Posterior convergence.}
Since $R_t(\mathbf{v}^*,\mathbf{c})\downarrow R_\infty(\mathbf{v}^*,\mathbf{c})$, continuity of probability from above implies
$F(R_t(\mathbf{v}^*,\mathbf{c}))\downarrow F(R_\infty(\mathbf{v}^*,\mathbf{c}))>0$. Consequently,
\[
\begin{aligned}
&\bigl\|F(\,\cdot\mid R_t(\mathbf{v}^*,\mathbf{c}))-F(\,\cdot\mid R_\infty(\mathbf{v}^*,\mathbf{c}))\bigr\|_{\mathrm{TV}}\\
&\qquad=1-\frac{F(R_\infty(\mathbf{v}^*,\mathbf{c}))}{F(R_t(\mathbf{v}^*,\mathbf{c}))}\longrightarrow0.
\end{aligned}
\]
\emph{Part (ii).}
Conditional on $\mathbf{v}^*$, the recursion determines $R_\infty(\mathbf{v}^*,\mathbf{c})$
from the arrival sequence. Its endpoints are limits of measurable functions
of finite arrival histories and are therefore measurable. Its distribution
under the iid arrival law $\mathbb{P}_\lambda$ is thus given by \eqref{eq:short-lived-fd-law}.
\end{proof}

For a fixed valuation profile, each realized arrival sequence therefore
determines one limiting rectangle. Different arrival sequences can generate
different rectangles because information about one characteristic changes the
prices offered to other characteristics. Within the learned rectangle, the posterior
retains the dependence in $F$; it is not generally a product of truncated
marginal distributions.

The proposition describes limiting learning, not necessarily learning completed
at a finite date. Only finitely many rejections occur for an interior valuation
profile, but subsequent acceptances can continue to tighten lower bounds as
information passes across characteristics.

\subsubsection*{Example: two characteristics below the learning boundary}

We develop the example depicted in Figure~\ref{fig:example1-full-disclosure} in Section~\ref{Sec:ShortLivedFullDisclosure},
which compares full disclosure and information design. The prior is that of
Example~\ref{ex:learning-boundary} in Section~\ref{Sec:LearningBoundary} with $K=10$, namely
\[
f(v_1,v_2)=Z^{-1}\exp[-10\max\{v_1-v_2,0\}],
\qquad (v_1,v_2)\in[0,1]^2,
\]
where $Z$ is the normalizing constant. The recursion
$q^0=0$ and $q^{k+1}=\max_{c=1,2}p_c([q^k,1]^2)$ gives the
information-design learning boundary $p^\infty=\lim_k q^k\simeq0.6978$.
Fix $\mathbf{v}^*=(0.40,0.65)$ and $\lambda_1=\lambda_2=1/2$.
Both valuations lie below this boundary, so information design can learn
both to arbitrary precision. Under full disclosure, however, the platform
learns one of two rectangles, depending on which characteristic arrives first.
All prices below are obtained from \eqref{eq:short-lived-fd-price}; numerical values are
rounded to four decimals.

\paragraph{Characteristic 1 arrives first.}
The initial offer to characteristic~1 is $0.3628$, which is accepted.
This acceptance makes sellers more optimistic about the valuation associated with characteristic~2. The next consumer with that characteristic is offered $0.6030$, rather than the initial monopoly price of $0.5645$, and accepts. Given these two acceptances, the next consumer with characteristic~1 is offered $0.4384$ and rejects. The platform has
therefore identified the rectangle
\[
R_A=[0.3628,0.4384)\times[0.6030,1].
\]

\paragraph{Characteristic 2 arrives first.}
The initial offer to characteristic~2 is $0.5645$, which is accepted.
The next offer to characteristic~1 is then $0.4298$, which is rejected.
The posterior support becomes $[0,0.4298)\times[0.5645,1]$.
On this rectangle the density is constant, so the next seller facing
characteristic~1 charges $0.4298/2\simeq0.2149$. This offer is accepted,
leaving
\[
R_B=[0.2149,0.4298)\times[0.5645,1].
\]

\paragraph{Why these are the only two outcomes.}
Repeated arrivals between the informative observations above only delay
learning. After an acceptance, the same characteristic faces the same price
until news about the other characteristic changes beliefs. In the second
case, any arrivals of characteristic~2 after the rejection of $0.4298$
continue to face $0.5645$ and accept. Thus the first arriving characteristic
alone selects the eventual rectangle, and
\[
\begin{aligned}
\mathbb{P}_\lambda\bigl(R_\infty(\mathbf{v}^*,\mathbf{c})=R_A\bigr)&=\lambda_1=\tfrac12,\\
\mathbb{P}_\lambda\bigl(R_\infty(\mathbf{v}^*,\mathbf{c})=R_B\bigr)&=\lambda_2=\tfrac12.
\end{aligned}
\]
Equal probabilities here reflect this particular construction, not a general
implication of uniform arrival rates. The rectangles overlap: they are
alternative learning outcomes for the same profile, not cells of a common
partition.

Both rectangles lie entirely in $v_1<v_2$, where the prior density is
constant. Their conditional distributions are therefore product-uniform.
For a uniform valuation on $[\ell,u]$, the monopoly price is
$\max\{\ell,u/2\}$. In each rectangle, this price equals the lower endpoint
for both characteristics. Every subsequent offer is accepted and no further
information is generated: both rectangles are absorbing.

\enlargethispage{\baselineskip}
Figure~\ref{fig:example1-full-disclosure} in Section~\ref{Sec:ShortLivedFullDisclosure} compares these outcomes with information design.
The first arrival changes the prices offered before a rejection, and hence
the information retained when full-disclosure learning stops. Information
design can instead $\varepsilon$-learn both coordinates for arbitrarily small
$\varepsilon>0$. The singleton in Panel~(c) depicts this precision limit,
not exact learning at a finite date under a fixed design.

\subsection{Profiling consumers with competing sellers}
\label{oa:competing-sellers}

We extend the one-characteristic model with short-lived consumers to Hotelling competition with linear transportation costs. 

In each period, two short-lived sellers enter the market: Seller~A is located at zero and Seller~B at one. The platform sends a message observed by both sellers, who then set prices simultaneously. The consumer purchases from A or B or makes no purchase. The consumer and both sellers then leave the market and are replaced in the next period.

The consumers' common location $y^*$ is drawn from $F$ on $[0,1]$ before period~1. Their valuations are $v^*_A=w-y^*\tau$ for product~A and $v^*_B=w-(1-y^*)\tau$ for product~B, where $\tau>0$. We assume the baseline benefit $w$ is sufficiently large to ensure full market coverage at the equilibrium prices constructed below (specifically, $w \ge \tau\bigl(1+2/\min_{[0,1]} f\bigr)$). In addition to Assumption~\ref{assumpt:joint_distribution} about $F$ in the main text, we assume that $f$ is symmetric around $1/2$.

Let $p_A,p_B$ be prices charged by sellers $A$ and $B$, respectively. We extend Assumption~\ref{Ass:consumer_myopic} from the main text to the competitive setup:

\begin{assumption}[Short-lived consumers]
A consumer at location $y^*$ purchases from Seller~A if and only if $v^*_A-p_A \geq \max\{0,v^*_B-p_B\}$ and from Seller~B otherwise (as long as $v^*_B-p_B \geq 0$).
\end{assumption}

We consider perfect Bayesian equilibria as defined in the body of the paper. For the result below, we restrict sellers to pure pricing strategies. We use the same definition of $\varepsilon$-learning from the body of the paper, substituting ``valuations'' with ``locations.''

Let $y_A^0$ be the location of the indifferent consumer when Seller~B
charges zero and Seller~A best responds under the prior $F$. Define
$y_B^0$ symmetrically. We have that
\begin{equation}\label{eq:competition-bounds}
F(y_A^0)-\left(\frac12-y_A^0\right)f(y_A^0)=0,
\qquad
1-F(y_B^0)+\left(\frac12-y_B^0\right)f(y_B^0)=0.
\end{equation}
Log-concavity assures that these solutions are unique, and symmetry
implies $y_B^0=1-y_A^0$.

\Needspace{6\baselineskip}
\begin{proposition}[Competing sellers]\label{prop:competing-sellers}
\mbox{}
\begin{enumerate}
\item[(i)] \textbf{No learning below $y_A^0$ or above $y_B^0$.}
For every public information design and every induced equilibrium
in pure pricing strategies, any two locations both in
$[0,y_A^0]$ or both in $(y_B^0,1]$ induce the same distribution
over platform histories.

\item[(ii)] \textbf{Learning between $y_A^0$ and $y_B^0$.}
For every $\varepsilon>0$, the platform can $\varepsilon$-learn
all locations in $(y_A^0,y_B^0)$.
\end{enumerate}
\end{proposition}

The result mirrors the learning result with one seller. The platform
cannot distinguish consumers who have a strong preference for one of
the products, but it can learn detailed information about the location
of consumers who do not. For a uniform prior, the two thresholds are
$y_A^0=1/4$ and $y_B^0=3/4$. The point $y_A^0$ identifies the
indifferent consumer when Seller~A faces the highest possible
competition: Seller~B charges zero. Pooling histories associated with
locations in $[0,y_A^0]$ with histories associated with higher locations
cannot induce a lower cutoff. A symmetric argument applies to $y_B^0$.

Learning uses the same idea as in Theorem~\ref{thm:main-learning}: concealing past purchases changes sellers' beliefs and induces prices that reveal more
information. With competing sellers, it is the difference between
their prices that determines the consumer's choice. Consider learning
below $1/2$. Rather than revealing that the consumer's location is
below $1/2$, the platform sends the same message after these histories
and some histories corresponding to higher locations. This pooling
can raise Seller~B's price relative to Seller~A's. Some locations that
previously led to purchases from B now lead to purchases from A,
allowing the platform to distinguish them. The construction varies
which histories receive the same message to generate arbitrarily
fine distinctions between $y_A^0$ and $y_B^0$.

\begin{proof}
\textbf{Part 1: No learning below $y_A^0$ or above $y_B^0$.}
Suppose that, before a period, all locations in $[0,y_A^0]$ induce the
same distribution over platform histories. This is true before
period~1. Conditional on any message that these locations can receive,
the sellers' posterior density on $[0,y_A^0]$ is therefore proportional
to $f$.

Fix Seller~B's price $p_B\geq0$. If Seller~A's price induces a
cutoff $\bar{y}\in(0,y_A^0)$, her profit, up to a positive
normalization, is
\[
p_A F(\bar y),\qquad
\bar y=\min\left\{
\frac12+\frac{p_B-p_A}{2\tau},
\frac{w-p_A}{\tau}
\right\}.
\]

Using $p_B\geq0$ and $w\geq\tau$, both one-sided derivatives of $p_A F(\bar y)$ with respect to $p_A$ are bounded above by
\[
F(\bar y)-\frac{p_A}{2\tau}f(\bar y)
\leq F(\bar y)-\left(\frac12-\bar y\right)f(\bar y)<0.
\]

The last inequality follows from \eqref{eq:competition-bounds} and
the fact that $F/f$ is increasing. Reducing the price is therefore
profitable. A price inducing a cutoff at or below zero is also not
optimal, since Seller~A can earn positive profit by serving some of
these consumers. Thus every equilibrium price pair at such a message
induces a cutoff at least $y_A^0$, and all locations in $[0,y_A^0]$
continue to generate the same purchase decision. Induction proves the
claim. The argument for $(y_B^0,1]$ is symmetric.

\textbf{Part 2: Learning between $y_A^0$ and $y_B^0$}

\textit{Information design.}
In period~1, the platform sends an uninformative message.
The equilibrium prices are $p_A=p_B=\tau/f(1/2)$. A purchase from Seller~A reveals $y^*\leq1/2$, and a purchase from Seller~B reveals $y^*>1/2$.

Suppose past purchases have revealed whether $y^*\leq b$ on
every on-path history, for some $b\in[y_A^0,y_B^0]$. For each $a\in\{0,1/2,1\}$ with $a\ne b$, use one period
as follows. If $a<b$, send message $(a,b)$ after all histories
consistent with $a<y^*\leq b$, including $y^*=0$ when $a=0$.
If $a>b$, send it after all histories consistent with
$b<y^*\leq a$. On the remaining histories, reveal whether
$y^*\leq\min\{a,b\}$ or $y^*>\max\{a,b\}$. These messages are feasible because earlier purchases have revealed on which side of $b$ and $1/2$ the location lies. The common message $(a,b)$ conceals any finer distinctions that earlier purchases revealed within that interval.

After each message, sellers have the prior restricted to the
interval specified by the message. They charge the prices
derived in \eqref{eq:competition-prices} below, with the
endpoints in increasing order. Write $\bar{y}(a,b)$ for the
indifferent location after message $(a,b)$. We verify below
that the prescribed prices constitute an equilibrium and that
$\bar{y}(a,b)$ lies between $a$ and $b$ and belongs to
$[y_A^0,y_B^0]$.

After message $(a,b)$, a purchase from Seller~A reveals $y^*\leq\bar{y}(a,b)$, and a purchase from Seller~B reveals $y^*>\bar{y}(a,b)$. On histories receiving another message, earlier purchases already reveal on which side of $\bar{y}(a,b)$ the location lies. Thus, by the end of this period, the platform knows whether $y^*\leq\bar{y}(a,b)$ on every on-path history.

Starting with $b=1/2$, apply this procedure to every cutoff
generated in the preceding round. Use the same schedule on
every history. Each round takes finitely many periods, and
the platform retains all information from earlier purchases.

We next verify sellers' prices and then show that the cutoffs
generated by these messages become arbitrarily close to every
location in $[y_A^0,y_B^0]$.

\textit{Pricing with posterior $F_{[a,b]}$.}
Suppose both sellers have posterior $F_{[a,b]}$, with $a<b$. For prices $p_A$ and $p_B$, let $\bar{y}=1/2+(p_B-p_A)/(2\tau)$ be the indifferent location.
When $\bar{y}\in(a,b)$, the sellers' profits are proportional to $p_A[F(\bar{y})-F(a)]$ and $p_B[F(b)-F(\bar{y})]$. Differentiating each seller's profit with respect to her own price gives the first-order conditions
\begin{equation}\label{eq:competition-prices}
p_A=2\tau\frac{F(\bar{y})-F(a)}{f(\bar{y})},
\qquad
p_B=2\tau\frac{F(b)-F(\bar{y})}{f(\bar{y})}.
\end{equation}
Substituting these conditions back in $\bar{y}=1/2+(p_B-p_A)/(2\tau)$ gives
\begin{equation}\label{eq:competition-cutoff}
2F(\bar{y})+\left(\bar{y}-\frac12\right)f(\bar{y})=F(a)+F(b).
\end{equation}
The first-order conditions are sufficient for profit maximization. When $\bar{y}\in(a,b)$, the derivatives of the sellers' profits with respect to their own prices have the signs of
\[
\frac{F(\bar{y})-F(a)}{f(\bar{y})}-\frac{p_A}{2\tau},
\qquad
\frac{F(b)-F(\bar{y})}{f(\bar{y})}-\frac{p_B}{2\tau}.
\]
Log-concavity implies that $(F(\bar{y})-F(a))/f(\bar{y})$ is increasing in $\bar{y}$ and $(F(b)-F(\bar{y}))/f(\bar{y})$ is decreasing in $\bar{y}$. Raising $p_A$ lowers $\bar{y}$, so the first expression decreases with $p_A$. Raising $p_B$ raises $\bar{y}$, so the second expression decreases with $p_B$. Each seller's profit therefore increases until her first-order condition holds and decreases thereafter.

Prices inducing $\bar{y}\notin[a,b]$ either yield no sales or can be
raised without reducing demand, so they cannot improve on the proposed prices.

If a deviating price causes some consumers not to purchase from either seller, the seller earns no more than calculated above. At the proposed prices, all consumers purchase. Hence these deviations are also unprofitable.

It remains to verify that \eqref{eq:competition-cutoff} has a
solution between the endpoints of every interval used by the
design. These intervals have endpoints $a\in\{0,1/2,1\}$ and
$b\in[y_A^0,y_B^0]$. When $a>b$, the posterior is $F_{[b,a]}$,
and \eqref{eq:competition-cutoff} still applies.

Symmetry and log-concavity imply that $f$ is non-decreasing below $1/2$. Moreover, since $F/f$ is increasing, \eqref{eq:competition-bounds} implies that, for
$\bar{y}\in[y_A^0,1/2]$,
\[
\left(\frac12-\bar{y}\right)f(\bar{y})\leq F(\bar{y}),
\qquad
F(\bar{y})f'(\bar{y})\leq f(\bar{y})^2.
\]
Together with $f'(\bar{y})\geq0$, these inequalities give
\begin{equation}\label{eq:competition-increase}
\frac{d}{d\bar{y}}\left[2F(\bar{y})+\left(\bar{y}-\frac12\right)f(\bar{y})\right]
=3f(\bar{y})+\left(\bar{y}-\frac12\right)f'(\bar{y})\geq2f(\bar{y}).
\end{equation}
Symmetry gives the same inequality on $[1/2,y_B^0]$.
Log-concavity implies that $f$ is absolutely continuous on
$[y_A^0,y_B^0]$. Since $f>0$, integrating
\eqref{eq:competition-increase}, which holds almost everywhere,
shows that the left side of \eqref{eq:competition-cutoff} is
strictly increasing in $\bar{y}$ on $[y_A^0,y_B^0]$.
By \eqref{eq:competition-bounds}, the left side equals $F(y_A^0)$
at $\bar{y}=y_A^0$ and $1+F(y_B^0)$ at $\bar{y}=y_B^0$.
For every choice of $a$ and $b$ specified above, the right side,
$F(a)+F(b)$, lies in $[F(y_A^0),1+F(y_B^0)]$.
Continuity and strict monotonicity therefore imply that
\eqref{eq:competition-cutoff} has a unique solution in
$[y_A^0,y_B^0]$. A direct check shows that this solution also lies between $a$ and $b$. 

For $a\ne b$, the prices in \eqref{eq:competition-prices},
evaluated at $\bar{y}(a,b)$ and with the endpoints in increasing
order, therefore constitute an equilibrium. The same
best-response argument applies to endpoint solutions, where
one seller charges zero. Set $\bar{y}(1/2,1/2)=1/2$; this case
adds no new cutoff and requires no message.

\textit{Learning.}
We show by induction that, after $n$ rounds, every
$y\in[y_A^0,y_B^0]$ has a generated cutoff $b'$ satisfying
$|F(b')-F(y)|\leq2^{-n}$. Thus the cutoffs generated by the
design approximate every location in this interval.
The induction uses two properties. First, replacing an endpoint with a nearby known cutoff reduces the approximation error by at least half when distances are measured by $F$. Second, every target cutoff can be generated from one of the specified posteriors.

First, using an endpoint $b'$ in place of $b$ produces cutoffs
satisfying, for every $a\in\{0,1/2,1\}$ and
$b,b'\in[y_A^0,y_B^0]$,
\begin{equation}\label{eq:competition-distance}
\left|F(\bar{y}(a,b))-F(\bar{y}(a,b'))\right|
\leq\frac12\left|F(b)-F(b')\right|.
\end{equation}
Indeed, changing $b$ to $b'$ changes the right side of
\eqref{eq:competition-cutoff} by $F(b')-F(b)$.
Integrating \eqref{eq:competition-increase} between the two
solutions gives \eqref{eq:competition-distance}.

Second, for every target cutoff $y\in[y_A^0,y_B^0]$, there
exist $a\in\{0,1/2,1\}$ and $b\in[y_A^0,y_B^0]$ such that
$y=\bar{y}(a,b)$. To show this, note that
\[
\frac12-F(y_A^0)
=\int_{y_A^0}^{1/2}f(y)\,dy
\geq\left(\frac12-y_A^0\right)f(y_A^0)
=F(y_A^0),
\]
where the inequality follows because $f$ is non-decreasing below $1/2$. Hence $F(y_A^0)\leq1/4$, and symmetry implies
$F(y_B^0)-F(y_A^0)\geq1/2$. As $b$ varies over $[y_A^0,y_B^0]$, the right side of
\eqref{eq:competition-cutoff} ranges over
\[
\begin{aligned}
&[F(y_A^0),F(y_B^0)] &&\text{when }a=0,\\
&[1/2+F(y_A^0),1/2+F(y_B^0)] &&\text{when }a=1/2,\\
&[1+F(y_A^0),1+F(y_B^0)] &&\text{when }a=1.
\end{aligned}
\]
These intervals overlap and together cover
$[F(y_A^0),1+F(y_B^0)]$, which is the range of the left side
of \eqref{eq:competition-cutoff} for $\bar{y}\in[y_A^0,y_B^0]$.
Thus every cutoff in this interval can be obtained from one of
the specified posteriors.

We can now prove the claim by induction. Before the first
round, the initial cutoff $1/2$ satisfies the bound for $n=0$.

Suppose the claim holds after $n$ rounds. Fix any
$y\in[y_A^0,y_B^0]$. By the second property, choose $a,b$
such that $y=\bar{y}(a,b)$. By the induction hypothesis,
there is a generated cutoff $b'$ satisfying
$|F(b')-F(b)|\leq2^{-n}$. By the end of the next round,
the design has generated $\bar{y}(a,b')$. If $a=b'=1/2$,
this is the initial cutoff, which has already been distinguished.
By \eqref{eq:competition-distance},
\[
|F(\bar{y}(a,b'))-F(y)|
\leq\frac12|F(b')-F(b)|
\leq2^{-(n+1)}.
\]
This proves the induction step. Since $F$ is continuous and
strictly increasing, the generated cutoffs are dense in
$[y_A^0,y_B^0]$.

Fix $\varepsilon>0$ and $y^*\in(y_A^0,y_B^0)$.
After finitely many rounds, there are generated cutoffs below
and above $y^*$, both within $\varepsilon$ of $y^*$.
The platform's posterior is then concentrated between these
cutoffs, and remains so thereafter. Hence the platform
$\varepsilon$-learns every location in $(y_A^0,y_B^0)$.

Finally, following a price different from the prescribed price,
or a purchase inconsistent with the information from earlier
transactions, the platform sends a separate message in every
later period. After this message, sellers hold the prior $F$
and charge $p_A=p_B=\tau/f(1/2)$. These prices are optimal under
that belief. The message has zero probability on the equilibrium
path, so assigning the prior is consistent with the belief
requirement. Consumers follow the assumed purchasing rule at
every history. This completes the design and equilibrium.

\end{proof}

\section{Long-lived consumers}\label{oa:long-lived-consumers}

\subsection{Stationarity and the support of public beliefs}\label{app:stationarity-public-beliefs}

\par\medskip\Needspace{4\baselineskip}\noindent\emph{Scope of stationarity.}
We impose stationarity only for valuations in the support of the current
public belief. This appendix explains why this qualification is needed to
accommodate the standard full-disclosure equilibrium while maintaining
sequential rationality.

Let $\mu_t$ denote the current seller's posterior over the consumer's valuation,
which we call the public belief. For a consumer entering at history $e$,
stationarity requires a fixed acceptance rule $\bar\beta_e(p,v)$ such that
\[
\beta_e(h^{t-1},m_t,p,v)=\bar\beta_e(p,v)
\qquad\text{whenever }v\in\supp\mu_t.
\]
This requirement applies to every current offer, including deviations by
sellers. Consumers entering with the same public belief use the same stationary
rule. If the consumer's valuation lies outside the current posterior support,
his behavior may depend on history but must remain sequentially optimal.

\par\medskip\Needspace{4\baselineskip}\noindent\emph{Connection to bargaining models.}
The qualification is consistent with the treatment of remaining types in
standard bargaining constructions. \citet[p.~162]{GulSonnenscheinWilson1986} define consumer
stationarity only through the market state following a price below all previous
prices. Their equilibrium construction specifies the reservation-price rule
for consumers remaining in the market (p.~182), and their bargaining
interpretation identifies residual demand with the seller's posterior over a
single consumer's valuation (Section~6.2). In other words, \citeauthor{GulSonnenscheinWilson1986} require stationarity only along histories of decreasing prices. At other histories, this is not imposed. The related reservation-price approach
is reviewed by \citet[Section~3]{AusubelCramtonDeneckere2002Bargaining}. In the recursive bargaining model of
\citet[p.~414]{SobelTakahashi1983}, rejection updates the seller's existing posterior:
an offer rejected by all supported types leaves its upper bound unchanged.
Our definition makes the support qualification explicit in this tradition.

\par\medskip\Needspace{4\baselineskip}\noindent\emph{A full-disclosure example.}
Consider the initial consumer, with valuation drawn from $U[0,1]$ and discount
factor $\delta_B=1/2$, facing successive short-lived sellers. All past offers
and purchase decisions are disclosed. The issue arises before any purchase,
so replacement consumers play no role. In the familiar equilibrium, if the current posterior is $U[0,b]$, a consumer with valuation $v\leq b$ has reservation price $r(v)$, and the seller posts $P(b)$, where
\[
r(v)=\frac23v\quad(v\le b),
\qquad P(b)=\frac b3.
\]
Indeed, the marginal consumer satisfies
$r(v)=(1-\delta_B)v+\delta_B P(v)$, and the seller maximizes
$p\bigl(1-3p/(2b)\bigr)$ over prices with positive demand.

Now consider a consumer with $v=9/10$ and the following history:
\begin{enumerate}[label=\arabic*.,leftmargin=*]
\item The first seller charges $P(1)=1/3$. The consumer deviates and rejects.
Since the prescribed rule accepts this offer exactly when $v\ge1/2$,
the next seller's posterior is $U[0,1/2]$.
\item The next seller deviates and charges $p=11/20$. Applying the original
rule to this excluded valuation would prescribe acceptance, because
$11/20<r(9/10)=3/5$. Acceptance yields $9/10-11/20=7/20$.
\Needspace{6\baselineskip}
\item Every valuation in the current posterior support rejects $11/20$.
Rejection therefore leaves the posterior at $U[0,1/2]$, and the following
seller charges $P(1/2)=1/6$. Rejecting and accepting that next offer yields
\[
\delta_B\left(\frac9{10}-\frac16\right)
=\frac{11}{30}>\frac7{20}.
\]
\end{enumerate}
Thus, extending the original stationary rule to this excluded valuation
violates sequential rationality.

\par\medskip\Needspace{4\baselineskip}\noindent\emph{The role of the qualification.}
After the first rejection, the consumer's valuation $9/10$ lies outside
$\supp\mu_t=[0,1/2]$. He can therefore respond to the actual continuation price.
At this history his reservation price is
\[
(1-\delta_B)\frac9{10}+\delta_B P(1/2)
=\frac8{15}<\frac{11}{20},
\]
so he rejects the offer, as sequential rationality requires. Since $p=11/20>1/3$, \citeauthor{GulSonnenscheinWilson1986} would not impose stationarity either, as the price sequence is not decreasing. The supported
valuations retain their original stationary rule. Allowing this continuation
behavior for excluded valuations preserves the familiar equilibrium price
path and learning outcome. The example explains why the reservation-price
rule must be applied on its stated support, while optimal behavior must still
be specified at every information set.

\subsection{Full disclosure when consumers are long-lived}\label{app:long-lived-full-disclosure}

Under full disclosure, every seller observes the full history. The proof distinguishes posteriors whose support reaches zero, which we call the no-gap case, from posteriors with a strictly positive lower endpoint, which we call the gap case. Let
$Q,P,\sigma:V\to V$ satisfy
\begin{equation}\label{eq:no-gap-policy}
Q(x)=(1-\delta_B)x+\delta_B P(x),
\qquad
\sigma(b)\in\argmax_{x\in[0,b]}Q(x)[F(b)-F(x)],
\qquad
P(b)=Q(\sigma(b)).
\end{equation}
When the posterior is truncated from above at $b$, $Q(x)$ is the price that
induces marginal consumer $x$, $\sigma(b)$ is the seller's optimal cutoff, and
$P(b)$ is the associated offer. The proof of Proposition~\ref{prop:long-lived-full-disclosure} below establishes existence by applying the weak-Markov construction of \citet{FudenbergLevineTirole1985} with a zero seller discount factor.
Fix such a solution, including a selection \(\sigma\) whenever the argmax is not a singleton. Set \(b_0^*=1\) and define
\begin{equation}\label{eq:full-disclosure-cutoff-path}
b_t^*=\sigma(b_{t-1}^*),\qquad t\geq1.
\end{equation}

\begin{lemma}[Cutoff sequence properties]\label{lem:full-disclosure-cutoff-dynamics}
For any stationary solution of \eqref{eq:no-gap-policy}, the sequence defined
by \eqref{eq:full-disclosure-cutoff-path} is strictly decreasing and converges
to zero.
\end{lemma}

\begin{proof}
Because $\sigma(0)=0$, equation~\eqref{eq:no-gap-policy} implies
$P(0)=Q(0)=\delta_B P(0)$. Hence, $P(0)=Q(0)=0$. Fix $b>0$. The objective
defining $\sigma(b)$ is zero at both $x=0$ and $x=b$, whereas it is strictly
positive for every $x\in(0,b)$: indeed,
$Q(x)\geq(1-\delta_B)x>0$ and $F(b)-F(x)>0$. Thus,
$0<\sigma(b)<b$, so $\{b_t^*\}_{t\geq0}$ is strictly decreasing and converges
to some $\ell\geq0$.

Suppose, toward a contradiction, that $\ell>0$. Because $Q$ is bounded, the
value attained by the selected cutoff satisfies
\[
Q(b_t^*)\bigl[F(b_{t-1}^*)-F(b_t^*)\bigr]\longrightarrow0.
\]
Fix any $x\in(0,\ell)$. For all sufficiently large $t$, this $x$ is feasible
in the problem defining $\sigma(b_{t-1}^*)$, and its objective value converges
to
\[
Q(x)\bigl[F(\ell)-F(x)\bigr]>0.
\]
This contradicts the optimality of $b_t^*=\sigma(b_{t-1}^*)$. Therefore,
$\ell=0$.
\end{proof}

\begin{proof}[Proof of Proposition~\ref{prop:long-lived-full-disclosure}]
\noindent\emph{Step 1: The no-gap case.}
Before the first purchase, no replacement has entered, so the initial consumer remains active. In a stationary equilibrium, this consumer's pure strategy can be represented by a nondecreasing reservation-price function $r(v)$: type $v$ accepts $p$ if and only if $p\leq r(v)$ whenever $v$ lies in the current posterior support. Equivalently, every price induces a valuation threshold $x$, with types $v\geq x$ accepting and types $v<x$ rejecting. This standard screening property is established by \citet{FudenbergLevineTirole1985}; see also \citet[Lemma~1]{AusubelCramtonDeneckere2002Bargaining}.

The initial seller's posterior is $F_{[0,1]}$. Along a sequence of rejections, each rejected price induces a threshold $x$ and reveals that $v<x$. Under full disclosure, the seller's posterior is therefore truncated from above to $F_{[0,x)}$. Hence, before the first acceptance, the posterior remains of the form $F_{[0,b)}$, and the game remains in the no-gap case.

Let $P(b)$ denote the equilibrium price at posterior $F_{[0,b)}$. Suppose a current price $p$ induces an interior threshold $x$. Continuity of payoffs implies that type $x$ is indifferent. The cutoff dynamics established above imply that $\sigma(x)<x$. If type $x$ rejects, the next posterior is $F_{[0,x)}$ and the next seller posts $P(x)$; because the next cutoff is $\sigma(x)$, type $x$ accepts that offer. Therefore,
\[
x-p=\delta_B[x-P(x)].
\]
Hence, the price that induces cutoff $x$ is
\begin{equation}\label{eq:inducing-price}
Q(x):=(1-\delta_B)x+\delta_B P(x).
\end{equation}
Since the seller is short-lived, her cutoff and price solve
\begin{align}
\sigma(b)&\in\argmax_{x\in[0,b]}
Q(x)\bigl[F(b)-F(x)\bigr],
\label{eq:cutoff-best-response}\\
P(b)&=Q(\sigma(b)).
\label{eq:price-recursion}
\end{align}
The omitted factor $1/F(b)$ is positive and does not affect the maximizer. Equation~\eqref{eq:inducing-price} is the stationary consumer-indifference equation, equation~\eqref{eq:cutoff-best-response} determines the seller's optimal cutoff, and equation~\eqref{eq:price-recursion} gives the associated price.

We apply the weak-Markov construction in \citet[Propositions~1--2 and Appendices~1--2]{FudenbergLevineTirole1985}, allowing the seller and consumer to have different discount factors and setting the seller's discount factor to zero. This removes the seller's continuation-value term from the maximization problem and leaves the current-profit objective in \eqref{eq:cutoff-best-response}. The consumer-indifference condition is unchanged. The construction for a positive lower bound and the compactness argument as that bound tends to zero continue to apply. We select a pure on-path maximizer; randomization may still be used to complete strategies after off-path histories.

We will also use the standard monotonicity property that $\sigma$ and $P$ can be selected to be nondecreasing; see \citet[Section~3.1.1]{AusubelCramtonDeneckere2002Bargaining}. For completeness, we provide the direct revealed-preference argument. Fix $0<b_1<b_2$, and write $a_i=\sigma(b_i)$ and $q_i=Q(a_i)=P(b_i)$. If $a_2<a_1$, optimality at the two states gives
\begin{align*}
q_1[F(b_1)-F(a_1)]&\geq q_2[F(b_1)-F(a_2)],\\
q_2[F(b_2)-F(a_2)]&\geq q_1[F(b_2)-F(a_1)].
\end{align*}
Adding these inequalities implies $q_2\geq q_1$. At state $b_1$, however, cutoff $a_2$ would then generate a weakly higher price and strictly greater demand than cutoff $a_1$, a contradiction. Thus, $a_2\geq a_1$. If $a_2>a_1$, optimality at $b_2$ requires $q_2\geq q_1$; if $a_2=a_1$, then $q_2=q_1$. Hence both $\sigma$ and $P$ are nondecreasing.

\medskip
\noindent\emph{Step 2: Successive rejections.}
We can now characterize the equilibrium path that ensues if every price offer is rejected. Equation~\eqref{eq:full-disclosure-cutoff-path} defines the cutoff sequence recursively. After $t-1$ rejections, the posterior is $F_{[0,b_{t-1}^*)}$. Equations~\eqref{eq:inducing-price}--\eqref{eq:price-recursion} imply that seller $t$ posts
\[
p_t^*=P(b_{t-1}^*)=(1-\delta_B)b_t^*+\delta_B P(b_t^*)
=(1-\delta_B)b_t^*+\delta_B p_{t+1}^*.
\]
Iterating this identity $n$ times yields
\[
p_t^*=(1-\delta_B)\sum_{k=0}^{n-1}\delta_B^k b_{t+k}^*
+\delta_B^n p_{t+n}^*.
\]
Because equilibrium prices lie in $[0,1]$, the last term converges to zero. Letting $n\to\infty$ proves \eqref{eq:full-disclosure-price-path}.

\medskip
\noindent\emph{Step 3: The gap case.}
Suppose that the first acceptance occurs in period $t$. Rejection in period $t-1$ revealed $v<b_{t-1}^*$, while acceptance in period $t$ reveals $v\geq b_t^*$. At the beginning of period $t+1$, the posterior is therefore $F_{[b_t^*,b_{t-1}^*)}$, a positive-gap posterior. We first specify equilibrium-path play with every seller charging $b_t^*$ (Step~3a). We then verify that this price remains optimal after an off-path rejection that lowers the posterior's upper endpoint while preserving its lower endpoint $b_t^*$ (Step~3b). This verification matters because a rejecting consumer remains active. After an off-path acceptance, the consumer exits, so we complete the resulting subgame with a stationary equilibrium (Step~3c).

\smallskip
\noindent\emph{Step 3a: Equilibrium-path behavior.}
Prescribe that every seller following the first acceptance posts $b_t^*$. For each consumer who enters this continuation, define the stationary reservation-price function

\[
r_t(v):=
\begin{cases}
v,&v<b_t^*,\\
(1-\delta_B)v+\delta_B b_t^*,&v\geq b_t^*
\end{cases}
\]

\noindent and prescribe acceptance if and only if $p\leq r_t(v)$. Given the seller's continuation verified in Step~3b, accepting $p$ gives type $v$ the payoff $v-p$, whereas rejecting gives $\delta_B\max\{v-b_t^*,0\}$. Thus, the reservation rule is sequentially optimal. In particular, every type in $[b_t^*,b_{t-1}^*)$ accepts $b_t^*$. A price $p>b_t^*$ induces the cutoff
\[
x=\frac{p-\delta_B b_t^*}{1-\delta_B},
\qquad\text{or equivalently}\qquad
p=(1-\delta_B)x+\delta_B b_t^*.
\]

We next verify the seller's incentives at posterior $F_{[b_t^*,b_{t-1}^*)}$. For $x\in[b_t^*,b_{t-1}^*]$, define
\[
\begin{aligned}
\pi_t(x)
&:=\bigl[(1-\delta_B)x+\delta_B b_t^*\bigr]
\bigl[F(b_{t-1}^*)-F(x)\bigr]\\
&=\bigl\{Q(x)+\delta_B[b_t^*-P(x)]\bigr\}
\bigl[F(b_{t-1}^*)-F(x)\bigr],
\end{aligned}
\]
as the seller's unnormalized profit from posting $p=(1-\delta_B)x+\delta_B b_t^*$, which induces cutoff $x$. The second equality follows from $Q(x)=(1-\delta_B)x+\delta_B P(x)$. Any price $p<b_t^*$ is accepted by every type and yields strictly less profit than $p=b_t^*$; hence, a downward deviation is not optimal. It remains to consider an upward deviation $p>b_t^*$, which induces $x\in(b_t^*,b_{t-1}^*]$. Two inequalities rule out such a deviation. First, because $b_t^*=\sigma(b_{t-1}^*)$, optimality in the preceding no-gap subgame gives
\begin{equation}\label{eq:no-gap-optimality}
Q(x)\bigl[F(b_{t-1}^*)-F(x)\bigr]
\leq
Q(b_t^*)\bigl[F(b_{t-1}^*)-F(b_t^*)\bigr].
\end{equation}
Second, since $\sigma(b_t^*)<b_t^*$ and $P$ is nondecreasing,
\[
P(b_t^*)=Q(\sigma(b_t^*))=(1-\delta_B)\sigma(b_t^*)+\delta_B P(\sigma(b_t^*))
\leq(1-\delta_B)\sigma(b_t^*)+\delta_B P(b_t^*),
\]
so $P(b_t^*)\leq\sigma(b_t^*)<b_t^*$. Because $P$ is nondecreasing and $P(b_t^*)\leq b_t^*$,
\begin{equation}\label{eq:continuation-term-bound}
[b_t^*-P(x)]\bigl[F(b_{t-1}^*)-F(x)\bigr]
\leq
[b_t^*-P(b_t^*)]\bigl[F(b_{t-1}^*)-F(b_t^*)\bigr].
\end{equation}
If $P(x)>b_t^*$, the left-hand side is nonpositive. Otherwise, both nonnegative factors on the left are weakly smaller than their counterparts on the right. Expanding the preceding expression for $\pi_t(x)$, we can now conclude that
\begin{align*}
\pi_t(x)
&=Q(x)\bigl[F(b_{t-1}^*)-F(x)\bigr]
  +\delta_B[b_t^*-P(x)]\bigl[F(b_{t-1}^*)-F(x)\bigr]\\
&\leq
\bigl\{Q(b_t^*)+\delta_B[b_t^*-P(b_t^*)]\bigr\}
\bigl[F(b_{t-1}^*)-F(b_t^*)\bigr]\\
&=b_t^*\bigl[F(b_{t-1}^*)-F(b_t^*)\bigr]
=\pi_t(b_t^*),
\end{align*}
where the inequality follows by multiplying \eqref{eq:continuation-term-bound} by $\delta_B$ and adding it to \eqref{eq:no-gap-optimality}; the final two equalities follow from $Q(b_t^*)=(1-\delta_B)b_t^*+\delta_B P(b_t^*)$ and the definition of $\pi_t(b_t^*)$, respectively. Thus, $\pi_t(x)\leq\pi_t(b_t^*)$ for every $x\in(b_t^*,b_{t-1}^*]$. Hence, no deviation above $b_t^*$ is optimal.

At the equilibrium price $b_t^*$, every type in $[b_t^*,b_{t-1}^*)$ accepts. Acceptance does not change the posterior, and the consumer exits and is replaced by an identical consumer. Hence, the same positive-gap posterior recurs in every subsequent period. This is precisely the post-acceptance behavior stated in the proposition.

\smallskip
\noindent\emph{Step 3b: Continuation following an off-path rejection.}
Suppose that a seller facing posterior $F_{[b_t^*,b_{t-1}^*)}$ posts an off-path price above $b_t^*$ that induces cutoff $b\in(b_t^*,b_{t-1}^*)$, and the consumer rejects. Under full disclosure, the next seller's posterior is $F_{[b_t^*,b)}$. More generally, repeated rejections can generate any posterior of this form with $b<b_{t-1}^*$. Because the same consumer remains active after a rejection, we must verify that the next seller still posts $b_t^*$.

For $x\in[b_t^*,b]$, let
\[
\pi_{t,b}(x):=\bigl[(1-\delta_B)x+\delta_B b_t^*\bigr][F(b)-F(x)]
\]
denote the next seller's unnormalized profit from inducing cutoff $x$. Log-concavity of $f$ implies that the truncated tail $F(b)-F(x)$ is log-concave in $x$. The other factor is positive and log-concave, so $\pi_{t,b}$ is log-concave. Step~3a shows that $\pi_t$, which corresponds to the upper endpoint $b_{t-1}^*$, is maximized at $b_t^*$ and hence has a nonpositive right derivative there. Since
\[
\begin{aligned}
\pi_{t,b}'(b_t^*+)
&=(1-\delta_B)[F(b)-F(b_t^*)]-b_t^*f(b_t^*)\\
&\leq(1-\delta_B)[F(b_{t-1}^*)-F(b_t^*)]-b_t^*f(b_t^*)\\
&=\pi_t'(b_t^*+)\leq0,
\end{aligned}
\]
log-concavity implies that $\pi_{t,b}$ is nonincreasing on $[b_t^*,b]$. Thus, the next seller optimally posts $b_t^*$. The same argument applies after every subsequent rejection. This validates the continuation payoff $\delta_B\max\{v-b_t^*,0\}$ used in Step~3a and establishes sequential rationality of the prescribed reservation rule.

\smallskip
\noindent\emph{Step 3c: Other off-path histories.}
An off-path acceptance may create a positive-gap posterior whose lower endpoint differs from $b_t^*$. The accepting consumer exits, and the current seller is short-lived, so play in the resulting subgame affects neither player's current payoff. 

We complete every such positive-gap subgame using the weak-Markov construction of \citet[Proposition~1]{FudenbergLevineTirole1985}, specialized to a zero seller discount factor as in Step~1.
No-gap continuations are completed using the stationary equilibrium constructed in Step~1.

Together, Steps~3a--3c define a stationary equilibrium continuation after the first acceptance. Along its equilibrium path, every seller posts $b_t^*$ and every entering consumer with $v\geq b_t^*$ accepts. Together with Lemma~\ref{lem:full-disclosure-cutoff-dynamics}, this proves part~\ref{it:full-disclosure-prices}.

\smallskip
\noindent\emph{Step 4: Learning.}
If the first $t$ offers are rejected,
part~\ref{it:full-disclosure-prices} implies that
$v^*\in[0,b_t^*)$, and full disclosure gives the platform posterior
$F_{[0,b_t^*)}$. If the first acceptance occurs in period $t'\leq t$, then the
previous offers were rejected and the period-$t'$ offer was accepted. Hence,
$v^*\in[b_{t'}^*,b_{t'-1}^*)$, with the upper endpoint included when $t'=1$, and
the platform's posterior is the prior conditional on that interval. By
part~\ref{it:full-disclosure-prices}, every subsequent seller
posts $b_{t'}^*$ and every replacement consumer accepts. These purchases reveal
no additional information, so the posterior remains unchanged.
\end{proof}

\Needspace{6\baselineskip}
\begin{corollary}[Rejection-path offers as consumers become patient]
\label{prop:full-disclosure-patient-prices}
For any family, indexed by $\delta_B\in(0,1)$, of the stationary equilibria
constructed in Proposition~\ref{prop:long-lived-full-disclosure}, and every
fixed $t\geq1$,
\[
\lim_{\delta_B\uparrow1}p_t^*(\delta_B)=0.
\]
\end{corollary}

\begin{proof}
Consider any such family of stationary equilibria. We first prove that
$p_1^*(\delta_B)\to0$. Fix $\delta_B$ and suppress its argument. Let
\[
m_t:=F(b_{t-1}^*)-F(b_t^*)
\]
denote the probability mass of valuations for which a purchase occurs for the first time in period $t$. Two bounds drive the argument when prices remain bounded away from zero. The probability mass purchasing for the first time must be at least of order $1-\delta_B$, but successive masses must shrink by a factor of that same order. Applying the second bound twice yields a contradiction as $\delta_B\uparrow1$. Fix $\varepsilon\in(0,1]$. Whenever $p_t^*\geq\varepsilon$, equation~\eqref{eq:full-disclosure-price-path} implies $b_t^*\geq p_t^*\geq\varepsilon$. Seller $t$ can deviate to the price $Q(\varepsilon/2)$ and induce cutoff $\varepsilon/2$. Because $Q(\varepsilon/2)\geq(1-\delta_B)\varepsilon/2$, optimality of $p_t^*$ gives
\[
p_t^*m_t
\geq Q(\varepsilon/2)\bigl[F(b_{t-1}^*)-F(\varepsilon/2)\bigr]
\geq c_\varepsilon(1-\delta_B),
\]
where
\[
c_\varepsilon:=\frac{\varepsilon}{2}
\bigl[F(\varepsilon)-F(\varepsilon/2)\bigr]>0.
\]
Since $p_t^*\leq1$, it follows that
\begin{equation}\label{eq:high-price-mass-lower-bound}
m_t\geq c_\varepsilon(1-\delta_B)
\qquad\text{whenever }p_t^*\geq\varepsilon.
\end{equation}

Seller $t$ can also post $p_{t+1}^*=Q(b_{t+1}^*)$, thereby inducing cutoff $b_{t+1}^*$ and selling to the mass $m_t+m_{t+1}$. Seller optimality therefore implies
\[
p_t^*m_t\geq p_{t+1}^*(m_t+m_{t+1}).
\]
Moreover, equation~\eqref{eq:full-disclosure-price-path} gives $p_{t+1}^*\leq b_{t+1}^*<b_t^*$. The price recursion established in the proof of
Proposition~\ref{prop:long-lived-full-disclosure} yields
\[
0<p_t^*-p_{t+1}^*=(1-\delta_B)(b_t^*-p_{t+1}^*)\leq1-\delta_B.
\]
Consequently,
\begin{equation}\label{eq:successive-mass-upper-bound}
m_{t+1}
\leq\frac{1-\delta_B}{\varepsilon}m_t
\qquad\text{whenever }p_{t+1}^*\geq\varepsilon.
\end{equation}

Suppose, toward a contradiction, that $p_1^*(\delta_B)$ does not converge to zero. Then there are $\eta\in(0,1]$ and a sequence $\{\delta_{B,n}\}$ converging to one along which $p_1^*(\delta_{B,n})\geq\eta$. Set $\varepsilon=\eta/2$. For all sufficiently large $n$,
\[
1-\delta_{B,n}<\min\left\{\frac{\eta}{4},c_\varepsilon\varepsilon^2\right\}.
\]
Fix such an $n$, set $\delta_B=\delta_{B,n}$, and suppress this argument. Because prices decrease by at most $1-\delta_B$ per period, $p_1^*,p_2^*,p_3^*\geq\varepsilon$. Applying \eqref{eq:successive-mass-upper-bound} twice and using $m_1\leq1$ gives
\[
m_3\leq\left(\frac{1-\delta_B}{\varepsilon}\right)^2m_1
\leq\left(\frac{1-\delta_B}{\varepsilon}\right)^2.
\]
By \eqref{eq:high-price-mass-lower-bound}, however,
\[
m_3\geq c_\varepsilon(1-\delta_B),
\]
which contradicts $1-\delta_B<c_\varepsilon\varepsilon^2$. Hence $p_1^*(\delta_B)\to0$. Finally, the monotonicity of $P$ and the strict decrease of $\{b_t^*\}$ imply $0\leq p_t^*(\delta_B)\leq p_1^*(\delta_B)$ for every $t\geq1$. Thus, $p_t^*(\delta_B)\to0$ for every fixed $t$.
\end{proof}

\Needspace{8\baselineskip}
The following example perturbs the uniform prior and shows that patience can
raise or lower the cutoff in each period relative to the benchmark with
short-lived consumers.

\begin{figure}[htbp]
\centering
\begin{tikzpicture}
\begin{groupplot}[
    group style={group size=2 by 1, horizontal sep=1.15cm},
    width=0.43\textwidth,
    height=0.27\textwidth,
    xmin=1,
    xmax=10,
    ymin=-4.25,
    ymax=6.25,
    xtick={1,2,...,10},
    ytick={-4,-2,0,2,4,6},
    xlabel={Period $t$},
    tick label style={font=\small},
    label style={font=\small},
    title style={font=\normalsize},
    grid=major,
    grid style={draw=gray!20},
    legend columns=3,
    legend style={
        draw=none,
        font=\small,
        /tikz/every even column/.append style={column sep=1em}
    }
]
\nextgroupplot[
    title={(a) $\xi=0.5$},
    ylabel={Change relative to myopic cutoff (\%)},
    legend to name=cutoffpathlegend
]
\addplot[black, solid, thick, mark=o, mark size=1.8pt]
coordinates {
    (1,0) (2,0) (3,0) (4,0) (5,0)
    (6,0) (7,0) (8,0) (9,0) (10,0)
};
\addlegendentry{$\delta_B=0$}
\addplot[blue!70!black, dashed, thick, mark=square*, mark size=1.8pt]
coordinates {
    (1,0.526) (2,1.026) (3,1.427) (4,1.701) (5,1.868)
    (6,1.961) (7,2.010) (8,2.035) (9,2.048) (10,2.055)
};
\addlegendentry{$\delta_B=0.5$}
\addplot[red!70!black, dotted, very thick, mark=triangle*, mark size=2.1pt]
coordinates {
    (1,1.539) (2,2.955) (3,4.071) (4,4.832) (5,5.295)
    (6,5.553) (7,5.690) (8,5.761) (9,5.797) (10,5.815)
};
\addlegendentry{$\delta_B=0.99$}

\nextgroupplot[
    title={(b) $\xi=-0.5$},
    yticklabels={}
]
\addplot[black, solid, thick, mark=o, mark size=1.8pt]
coordinates {
    (1,0) (2,0) (3,0) (4,0) (5,0)
    (6,0) (7,0) (8,0) (9,0) (10,0)
};
\addplot[blue!70!black, dashed, thick, mark=square*, mark size=1.8pt]
coordinates {
    (1,-1.009) (2,-1.283) (3,-1.397) (4,-1.449) (5,-1.474)
    (6,-1.487) (7,-1.493) (8,-1.496) (9,-1.497) (10,-1.498)
};
\addplot[red!70!black, dotted, very thick, mark=triangle*, mark size=2.1pt]
coordinates {
    (1,-2.414) (2,-3.078) (3,-3.357) (4,-3.486) (5,-3.548)
    (6,-3.579) (7,-3.594) (8,-3.601) (9,-3.605) (10,-3.607)
};
\end{groupplot}
\node[anchor=north] at
($(group c1r1.south)!0.5!(group c2r1.south)+(0,-1.2cm)$)
{\pgfplotslegendfromname{cutoffpathlegend}};
\end{tikzpicture}
\caption{\textbf{Percentage change in the full-disclosure cutoffs.}
Panels (a) and (b) use $\xi=0.5$ and $\xi=-0.5$, respectively. Each curve
plots $\Delta_t(\delta_B,\xi):=100\left[\frac{b_t^*|_{\delta_B,\xi}}{b_t^*|_{0,\xi}}-1\right]$
for the first ten periods.}
\label{fig:patient-cutoff-paths}
\end{figure}
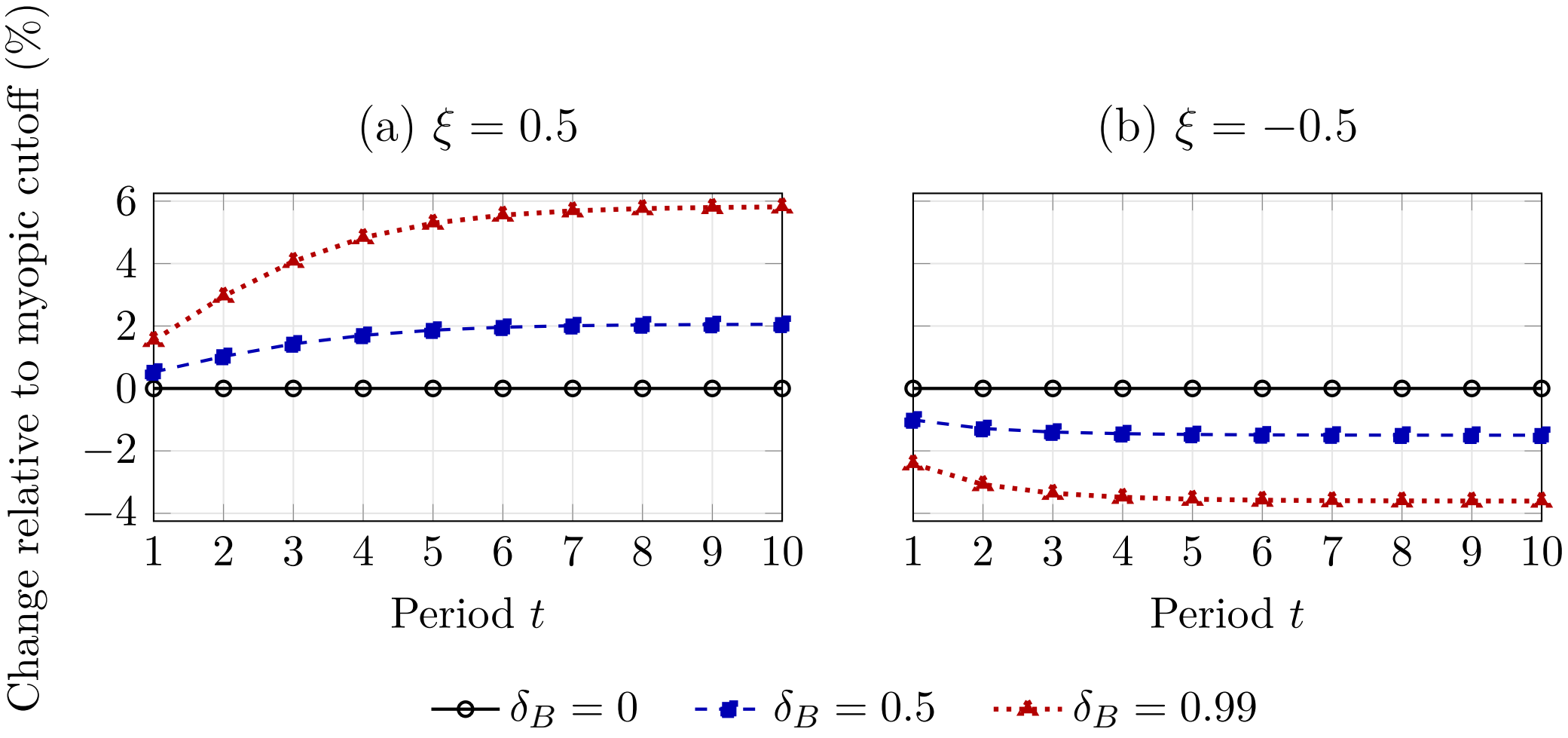

\begin{example}[Cutoffs can move in either direction]
\label{ex:patient-cutoff-perturbation}
Consider $F_\xi(v)=v+\xi(v^2-v)$, $\xi\in(-1,1)$.
Figure~\ref{fig:patient-cutoff-paths} plots the percentage change in the period-$t$ cutoff relative to its myopic value for the first ten periods. For $\xi=0.5$, the displayed increases in patience raise these cutoffs; for $\xi=-0.5$, they lower them.
\end{example}

\begin{proof}[Details for Example~\ref{ex:patient-cutoff-perturbation}]
For $\lvert\xi\rvert<1$, the density is strictly positive and
\[
\frac{d^2}{dv^2}\log f_\xi(v)
=-\frac{4\xi^2}{[1+\xi(2v-1)]^2}\leq0,
\]
so the maintained log-concavity assumption is satisfied. Normalize the
inducing-price schedule by setting
$q_{\delta_B,\xi}:=Q_{\delta_B,\xi}/(1-\delta_B)$. Equation
\eqref{eq:no-gap-policy} becomes
\begin{equation}\label{eq:normalized-cutoff-system}
q_{\delta_B,\xi}(x)
=x+\delta_B q_{\delta_B,\xi}\bigl(\sigma_{\delta_B,\xi}(x)\bigr),
\qquad
\sigma_{\delta_B,\xi}(b)\in\argmax_{x\in[0,b]}
q_{\delta_B,\xi}(x)[F_\xi(b)-F_\xi(x)].
\end{equation}

\Needspace{3\baselineskip}
\noindent\emph{Numerical construction of
Figure~\ref{fig:patient-cutoff-paths}.}
For $\xi\in\{-0.5,0.5\}$ and $\delta_B\in\{0,0.5,0.99\}$,
we approximate
$\sigma_{\delta_B,\xi}(b)/b$ and $q_{\delta_B,\xi}(b)/b$ by degree-40 Chebyshev
polynomials on 401 Chebyshev--Lobatto nodes. Starting from $\sigma(b)=b/2$, we alternate between computing the normalized price schedule for a given cutoff rule and updating that rule. For a given $\sigma$, the price schedule is
\[
q_{\delta_B,\sigma}(x)
=\sum_{k=0}^{\infty}\delta_B^k\sigma^k(x).
\]
Here $\sigma^0(x)=x$ and $\sigma^{k+1}(x)=\sigma(\sigma^k(x))$. We then update $\sigma(b)$ using the unique interior solution to
\[
q_{\delta_B,\sigma}'(x)[F_\xi(b)-F_\xi(x)]
-q_{\delta_B,\sigma}(x)f_\xi(x)=0.
\]
The continuation series is truncated when its largest new term is below
$10^{-16}$, and the policy iteration stops when the sup-norm change is below
$3\times10^{-14}$. If
$|\sigma(x)|\leq\eta|x|$ for some $\eta<1$, the error after truncating the
series at $K$ is bounded by
$x(\delta_B\eta)^{K+1}/(1-\delta_B\eta)$. We obtain the
underlying cutoff paths recursively from $b_0^*=1$ and
$b_t^*=\sigma(b_{t-1}^*)$ and compute the plotted percentage changes from them.
Repeating the calculation with 301 nodes and degree 30, and with 601 nodes
and degree 55, leaves all plotted values unchanged at the reported precision; the largest
first-order-condition residual along the paths is below
$3.2\times10^{-14}$. At every collocation state, we also verify the seller's
objective over the full feasible interval. The computed normalized
inducing-price schedule is strictly log-concave in all six cases, so the objective is
strictly log-concave and its first-order-condition root is the unique global
maximizer. An independent grid search finds no profitable deviation, with
comparison error below $3.3\times10^{-15}$.
\end{proof}

\subsection{Learning for arbitrarily patient consumers}\label{app:moderately patient}
\begingroup
\setdisplayskipstretch{0.65}

Use Appendix~\ref{app:long-lived-information-design}'s notation and assumptions, writing $\delta=\delta_B$ and $\alpha=1-\delta$.

\begin{theorem}[Learning with long-lived consumers]\label{thm:arbitrarily-patient-learning}
For every $\varepsilon>0$ and every $\delta_B\in(0,1)$ the platform can $\varepsilon$-learn all valuations in finite time.
\end{theorem}

\begin{proof}
The construction has two stages. A finite sequence of declining offers either identifies an interval between consecutive cutoffs or places the valuation in a bottom interval of length less than $\varepsilon$. Following an acceptance, the construction from Appendix~\ref{app:long-lived-information-design} refines the identified interval.

\textbf{Initial offers.} For each integer $K\geq1$, choose $1=\tau_0>\cdots>\tau_K>0$ and $P_1>\cdots>P_K>P_{K+1}=a$, where $a=\widehat p(\tau_K)$, $P_k=\alpha\tau_k+\delta P_{k+1}$, and, for $k=1,\ldots,K$,
\begin{equation}\label{eq:arbitrarily-patient-initial-offers}
\alpha[F(\tau_{k-1})-F(\tau_k)]=P_k f(\tau_k).
\end{equation}
Construct backward from $\tau_K=x\in(0,1)$ and $P_{K+1}=\widehat p(x)$, using the price equation and $\tau_{k-1}=F^{-1}(F(\tau_k)+P_k f(\tau_k)/\alpha)$. Since $P_k>\alpha\tau_k$, \eqref{eq:arbitrarily-patient-initial-offers} makes static profit's derivative positive at $\tau_k$, giving $\tau_k<\widehat p(\tau_{k-1})\leq\widehat p(1)<1$. The recursion is continuous and feasible for small $x$. At its maximal feasible endpoint $x^*\leq\widehat p(1)<1$, limits exist recursively; intermediate inverse arguments stay below $F(\widehat p(1))<1$. The final argument must reach one; otherwise, continuity extends feasibility; hence $\tau_0=1$. Backward induction gives $P_{k+1}<P_k<\tau_k$. 

To obtain the desired precision, let $\underline f=\min f>0$ and $\bar f=\max f$. The static first-order condition gives $\widehat p(u)\leq qu$, where $q=\bar f/(\bar f+\underline f)<1$. Choose a finite $K$ such that $q^K<\varepsilon$. Then $\tau_K<q^K<\varepsilon$.

\textbf{Design.} Send $D_1$ to the first seller (replacing Appendix~\ref{app:long-lived-information-design}'s rule 1).

In the postulated equilibrium, sellers offer $P_k$ after $D_k$, for $1\leq k\leq K+1$. The initial consumer and consumers entering at $D_{K+1}$ accept $p\leq R(v)$, where
\[
R(v)=\max\bigl(\{r(v)\}\cup\{P_j:1\leq j\leq K,\ \tau_j\leq v\}\bigr).
\]
\looseness=-1
Here $r(v)=v-\delta(v-a)^+$. This is proven below once we complete the description of the design.

If the initial consumer or a consumer who entered when the message was $D_{K+1}$ rejects a price $p\in B_k=(P_{k+1},P_k]\cap[r(\tau_k),P_k]$, $k<K$, send the next seller $D_{k+1}$ with probability $\psi_k(p)=[p-r(\tau_k)]/[\delta(P_{k+1}-a)]$ and $D_{K+1}$ otherwise; after rejections of other prices send $D_{K+1}$. Since $P_k-r(\tau_k)=\delta(P_{k+1}-a)$, these probabilities are valid and $\psi_k(P_k)=1$. The bands are disjoint and exclude $a$.

Note that the rule $R(\cdot)$ implies that the consumer buys iff $v\geq\tau_k$ in $B_k$, and iff $p\leq r(v)$ outside the bands. To see why additional acceptances occur only within the bands, suppose $r(v)<p\leq P_j$ and $\tau_j\leq v$. If $P_{k+1}<p\leq P_k$, then $j\leq k<K$, so $v\geq\tau_k$ and $p>r(\tau_k)$. Thus $p\in B_k$.

Consequently, on path (of the postulated equilibrium), acceptance of $P_k$ at $D_k$, $k\leq K$, identifies $I_k=[\tau_k,\tau_{k-1})$ (including 1 for $k=1$).

When the initial consumer, or a consumer who entered at $D_{K+1}$, accepts $P_k$ at $D_k$, the next consumer starts at the second test of the construction in Appendix~\ref{app:long-lived-information-design}, applied to $I_k$. Replace $b_0$ by $c_k=P_{k+1}$, $b_1$ by $\tau_k$, and the upper endpoint 1 by $\tau_{k-1}$. Accordingly, use $r_k(v)=v-\delta(v-c_k)^+$ and replace $1-F(v)$ by $F(\tau_{k-1})-F(v)$ in the profit expressions. The test prices, lottery probabilities, and purchasing rules \eqref{eq:patient-design-lottery}--\eqref{eq:patient-design-terminal-rule} are otherwise unchanged.

For each interval $I_k$, use separate messages $m_{p,k,t}$, $m_{r,k,t+1}$, and $m_{b,k,t}$, beginning with $m_{p,k,2}$. Follow Appendix~\ref{app:long-lived-information-design}'s instructions for sending these messages, with two replacements:
\begin{itemize}
\item After rejection by a consumer who entered at $m_{p,k,t}$, replace $\varnothing$ by $D_{k+1}$.
\item Whenever Appendix~\ref{app:long-lived-information-design} prescribes $\varnothing$ after an acceptance, send $D_{K+1}$ instead.
\end{itemize}
The rejection instructions continue to apply while that consumer remains active. The index $t$ records the test number; deviations that change its calendar date do not change its message.

By \eqref{eq:arbitrarily-patient-initial-offers}, $r_k(v)[F(\tau_{k-1})-F(v)]$ has derivative zero at $\tau_k$ and decreases thereafter by log-concavity. When consecutive cutoffs coincide at $u\geq\tau_k$, Appendix~\ref{app:long-lived-information-design}'s prescribed price earns the seller $\alpha\delta(u-c_k)>0$ more than selling to everyone at $r_k(u)$. Continuity permits a finite grid with all learned intervals shorter than $\varepsilon$ and each test more profitable than selling to everyone at the preceding cutoff's reservation price \eqref{eq:patient-design-reservation}.

\textbf{Incentives.} \emph{Sellers.} At $D_k$, $k\leq K$, the seller believes $v\sim F_{[0,\tau_{k-1})}$ and that the consumer uses the threshold rule $R$. On this interval, $R(v)\leq\alpha v+\delta P_{k+1}$. At $p=\alpha y+\delta P_{k+1}$, $0\leq y\leq\tau_{k-1}$, consumers must have $v\geq y$, so profit is at most $(\alpha y+\delta P_{k+1})[F(\tau_{k-1})-F(y)]/F(\tau_{k-1})$. By the initial-offer condition~\eqref{eq:arbitrarily-patient-initial-offers} and log-concavity, this bound is maximized at $y=\tau_k$. At $P_k$, the purchasing consumers are exactly those with $v\geq\tau_k$, so the bound is attained. Prices below $\delta P_{k+1}$ earn less than the bound at $y=0$; prices above $\alpha\tau_{k-1}+\delta P_{k+1}$ sell nothing. At $D_{K+1}$, belief $F_{[0,\tau_K)}$ gives $R=r\leq v$; static profit bounds actual profit and is attained at $a=\widehat p(\tau_K)$.

\emph{Consumers.} Outside the bands, rejection brings $a$ forever; buying is optimal iff $v-p\geq\delta(v-a)^+$, or $p\leq r(v)$. Check the bands in decreasing order of $k$. For $p\in B_k$, write $\psi=\psi_k(p)$. Rejection brings $P_{k+1}$ with probability $\psi$ and $a$ otherwise. The lottery definition gives $p=\alpha\tau_k+\delta[\psi P_{k+1}+(1-\psi)a]$. If $v\geq\tau_k$, the already-verified continuation buys next period at either price. Buying now therefore gains $v-p-\delta[\psi(v-P_{k+1})+(1-\psi)(v-a)]=\alpha(v-\tau_k)\geq0$. If $v<\tau_k$, the already-verified continuation is at least as good as buying next period or never buying. Waiting thus gives at least $\delta[\psi(v-P_{k+1})+(1-\psi)(v-a)]$, so buying gains at most $\alpha(v-\tau_k)<0$. Thus the cutoff $\tau_k$, and hence $R$, is optimal. For a consumer who entered at $m_{p,k,t}$, rejection of $c_k$ sends $D_{k+1}$ again, since $c_k<r_k(\tau_k)$. Thus, this consumer continues to face $c_k$ until purchase. The remaining consumer incentive checks in Appendix~\ref{app:long-lived-information-design} apply with the same substitutions.

\textbf{Beliefs and learning.} When strategies are followed, each seller's belief is $F$ restricted to her message's interval. If deviations make a message arrive earlier or later, the seller retains the same belief about $v$. Initial and repeated rejections of $P_{k-1}$ produce $D_k$; accepting $P_k$ at $D_k$ starts Appendix~\ref{app:long-lived-information-design} within $I_k$. Within $I_k$, another rejection of the same test price sends $m_{r,k,t+1}$ again. A consumer who entered at $m_{b,k,t}$ receives that same message after either decision. An initial $P_K$ rejection reveals $[0,\tau_K)$ and sends $D_{K+1}$. There, both acceptance and rejection of $a$ send $D_{K+1}$; the next seller does not observe the decision, so her belief remains $F_{[0,\tau_K)}$. Observing a seller's price leaves beliefs about valuation and history unchanged: she knows only the date and message (no-signaling). Reservation rules remain fixed. Distinct entry messages give distinct beliefs; consumers entering at $D_1$ or $D_{K+1}$ use $R$, with no entry at intermediate $D_k$ (Definition~\ref{def:monotone_stationary_equilibrium}).

All $K$ rejections identify $[0,\tau_K)$, shorter than $\varepsilon$; the first acceptance identifies $I_k$, which Appendix~\ref{app:long-lived-information-design} refines. With $N_k$ refinement tests, $T(\varepsilon,\delta_B)=K+\max_k N_k+1$ suffices.
\end{proof}
\par
\endgroup

\begingroup
\renewcommand{\thesubsubsection}{\thesubsection.\alph{subsubsection}}
\titleformat{\subsubsection}[block]{\flushleft\bfseries}{\thesubsubsection.}{0.5em}{}
\titlespacing*{\subsubsection}{0in}{3ex}{1.5ex}
\subsection{Consistency of Beliefs}\label{app:belief-consistency}

\subsubsection{Common perturbations of consumers and sellers}\label{app:common-perturbations}

We construct a common perturbation of consumers' and sellers' behavior. At every fixed date and permitted message, the resulting Bayesian beliefs converge to the public valuation beliefs supporting Theorem~\ref{prop:long-lived-learning} and to sellers' beliefs about the past history that generated their message. The perturbations allow mistakes and serve to justify beliefs. Sequential rationality is verified only for the limiting strategies, as in the proof of Theorem~\ref{prop:long-lived-learning}. The next subsection also requires approximate sequential rationality for the perturbed strategies, using \citeauthor{MyersonReny2020}'s notion of conditional $\epsilon$-equilibrium.

\paragraph{Notation.}
Fix the information design and strategies in the theorem's construction. Recall the grid $0<b_0<\cdots<b_N<1$, let $b_{N+1}=1$, and write
\[
r(v)=\begin{cases}v,&v<b_0,\\(1-\delta_B)v+\delta_B b_0,&v\ge b_0,\end{cases}
\qquad p_n=(1-\delta_B)b_n+\delta_B r(b_{n-1}).
\]
The prescribed seller price $p^*(m)$ equals $p_n$ at $m_{p,n}$, $r(b_{n-1})$ at $m_{r,n+1}$, $b_n$ at $m_{b,n}$, and $b_0$ at $\varnothing$. For $n=2,\ldots,N$, put
\[
J_n=[b_{n-1},b_n),\qquad W_n=[r(b_n),p_n],\qquad
\lambda_n(p)=\frac{p-r(b_n)}{p_n-r(b_n)}\quad(p\in W_n).
\]
A consumer entering at $m_{p,n}$ accepts a price in $W_n$ exactly when $v\ge b_n$; outside $W_n$, he accepts exactly when $p\le r(v)$. Whenever this consumer rejects $p\in W_n$, the design sends $m_{r,n+1}$ with probability $\lambda_n(p)$ and otherwise sends $\varnothing$. Other rejections send $\varnothing$. These rules depend on his \emph{entry message} and continue to apply while he remains active.

\Needspace{10\baselineskip}
\paragraph{A common perturbation.}
Choose a feasible price $P>1$ and an atomless distribution $Q$ with a strictly positive density on the price set.\footnote{With nonnegative unbounded prices, one may take $P=2$ and $Q(dp)=e^{-p}dp$. With prices in $[0,\bar p]$, $\bar p>1$, take $P\in(1,\bar p)$ and let $Q$ be uniform.} For $0<\eta<1/3$, perturb every seller's strategy to
\begin{equation}\label{eq:belief-seller-perturbation}
\sigma_t^\eta(dp\mid m)
=(1-\eta-\eta^2)\delta_{p^*(m)}(dp)+\eta\delta_P(dp)+\eta^2 Q(dp),
\end{equation}
where $\delta_p$ is the point mass at $p$. At every consumer information set, replace the prescribed acceptance probability $\beta$ by
\begin{equation}\label{eq:belief-buyer-perturbation}
\beta^\eta=(1-\rho_\eta)\beta+\frac{\rho_\eta}{2},
\qquad \rho_\eta=e^{-1/\eta}.
\end{equation}
Use fresh, independent random draws at every move, keeping the prior and information design fixed. These rules define a single probability law $\mathbb P^\eta$ over play. Under the prescribed strategy, consumers reject $P$ at every valuation. Offers of $P$ have probability $\eta$, whereas draws from $Q$ have probability $\eta^2$. Thus, in the leading histories identified below, waiting is generated by rejections of $P$, which do not select among valuations. Consumer mistakes vanish faster than every power of $\eta$.

Let $h^{t-1}$ record past prices, decisions, and messages. At each date $t$ and message $m$ permitted at that date, define the seller's joint posterior
\[
\Pi_t^\eta(\cdot\mid m)
=\mathbb P^\eta\bigl((v,h^{t-1})\in\cdot\mid m_t=m\bigr).
\]
Its valuation marginal $\mu_t^\eta(\cdot\mid m)$ is the public belief. Individual prices drawn from $Q$ have probability zero, but every message has positive probability under $\mathbb P^\eta$ at each date at which the information design permits it to be sent. Bayes' rule therefore determines these posteriors by integrating over the histories that generate the message.

\Needspace{15\baselineskip}
\begin{beliefproposition}[Common perturbation consistency]\label{prop:common-perturbation-consistency}
At every fixed date $t$ and permitted message $m$, the perturbed posterior $\Pi_t^\eta(\cdot\mid m)$ converges to a limiting belief over valuations and past histories. Convergence is in total variation: the largest difference between the probabilities that the perturbed and limiting beliefs assign to any event tends to zero as $\eta\downarrow0$. The limiting valuation marginal is
\begin{equation}\label{eq:belief-limiting-marginals}
\mu_t(\cdot\mid m)=
\begin{cases}
F,&m=m_{p,1},\ t=1,\\
F_{[b_{n-1},1]},&m=m_{p,n},\ t=n,\ 2\le n\le N,\\
F_{[0,b_1)},&m=\varnothing,\ t\ge2,\\
F_{J_n},&m=m_{r,n+1},\ t\ge n+1,\ 2\le n\le N,\\
F_{[b_n,b_{n+1})},&m=m_{b,n},\ t\ge n+3,\ 1\le n<N,\\
F_{[b_N,1]},&m=m_{b,N},\ t\ge N+1.
\end{cases}
\end{equation}
Here $F_I$ denotes the prior conditional on $I$. These limiting beliefs support the strategies and outcomes of the construction in Theorem~\ref{prop:long-lived-learning}.
\end{beliefproposition}

\begin{proof}
\emph{Messages with positive equilibrium probability.}
On path, rejection of $p_1$ leads to $\varnothing$ forever. Rejection of $p_n$, $n\ge2$, leads to $m_{r,n+1}$; acceptance of $r(b_{n-1})$ then leads to $m_{b,n-1}$ forever. Acceptance of $p_N$ leads to $m_{b,N}$ forever. Each message in \eqref{eq:belief-limiting-marginals} therefore has positive equilibrium probability at every date listed there, except $m_{r,n+1}$ at $t\ge n+2$. At any fixed date, the joint distribution of the valuation, past history, and current message converges to its equilibrium distribution, because the probability of any earlier tremble tends to zero. Conditioning proves the claim for all positive-probability cases.

\emph{Off-path rejection messages.}
On the equilibrium path, message $m_{r,n+1}$ occurs only in period $n+1$. We now consider this same message occurring at a later date $t\ge n+2$, following deviations that keep the consumer who entered in period $n$ in the market.

Fix $n\ge2$ and such a date $t$, and set
\[
c_n=\int_{W_n}\lambda_n(q)Q(dq)>0.
\]
First consider histories without consumer mistakes. Reaching $m_{p,n}$ requires acceptance of the exact prescribed prices $p_1,\ldots,p_{n-1}$, so $v\ge b_{n-1}$. Generating $m_{r,n+1}$ requires a rejection in $W_n$, so $v<b_n$. Thus $v\in J_n$, and the consumer who entered at date $n$ must still be active. On $J_n$, both prescribed continuation prices, $b_0$ and $r(b_{n-1})$, are accepted. Keeping this consumer active therefore requires a seller tremble in every period from $n+1$ through $t-1$.

\looseness=-1
The leading histories use prescribed prices through date $n$, with the first $n-1$ accepted and $p_n$ rejected. Offers $P$ are then rejected at dates $n+1,\ldots,t-2$. Finally, a draw $q\in W_n$ from $Q$ is rejected and the lottery selects $m_{r,n+1}$. The intermediate sequence is empty if $t=n+2$.

Including the requirement that all consumer decisions are prescribed, the joint probability measure of these histories over $(v,q)$ is
\begin{equation}\label{eq:belief-dominant-histories}
(1-\eta-\eta^2)^n(1-\rho_\eta/2)^{t-1}\eta^{t-n}
\mathbf 1_{J_n}(v)F(dv)\,
\mathbf 1_{W_n}(q)\lambda_n(q)Q(dq).
\end{equation}
Every other history producing this message without a consumer mistake requires at least one additional factor of $\eta$: either the first rejection follows a seller tremble, or an intermediate waiting price is drawn from $Q$ instead of being $P$. For fixed $n,t$, their total probability is $O(\eta^{t-n+1})$.

\Needspace{4\baselineskip}
\emph{Histories with consumer mistakes.}
The probability of any consumer decision departing from the prescribed rule before date $t$ is at most $(t-1)\rho_\eta/2$. By \eqref{eq:belief-dominant-histories}, the conditioning message has probability at least a positive constant times $\eta^{t-n}$. Hence the conditional weight of all remaining histories is
\[
O\!\left(\eta+\frac{\rho_\eta}{\eta^{t-n}}\right)\longrightarrow0.
\]
Conditional on the histories in \eqref{eq:belief-dominant-histories}, the valuation and final price are independent, with laws
\[
v\sim F_{J_n},\qquad
q\sim\frac{\mathbf 1_{W_n}(q)\lambda_n(q)Q(dq)}{c_n};
\]
all other history coordinates are fixed. This law is independent of $\eta$, and the remaining histories have vanishing weight, proving joint convergence. The active consumer retains entry message $m_{p,n}$.
\end{proof}

\subsubsection{Myerson and Reny's perfect conditional \texorpdfstring{$\epsilon$}{epsilon}-equilibrium}\label{app:myerson-reny}

Online Appendix~\ref{app:common-perturbations} constructs a common perturbation of consumers and sellers that generates the beliefs supporting Theorem~\ref{prop:long-lived-learning}. We now extend that construction to establish \citeauthor{MyersonReny2020}'s (\citeyear{MyersonReny2020}) \emph{perfect conditional $\epsilon$-equilibrium}. The additional requirement is that behavior is approximately optimal throughout an admissible net of perturbations. We first define these terms, then explain the additions to the preceding construction and verify optimality.

\paragraph{A finite upper bound on prices.}
For this subsection, fix any finite $\bar p>1$ and restrict prices to $[0,\bar p]$. All prescribed prices in the construction are below one, and the prescribed consumers reject every price above one, so the construction and its optimality arguments remain valid. Use the bounded-price specification from Online Appendix~\ref{app:common-perturbations}: choose $P\in(1,\bar p)$ and let $Q$ be uniform on $[0,\bar p]$.

The bound matters because consumer mistakes give even very high offers a small positive acceptance probability. Without a price bound, sellers could earn arbitrarily large expected profits.

\paragraph{Conditional $\epsilon$-equilibrium.}
Write $g=(\sigma,\beta)$ for the prescribed seller and consumer strategies, respectively. A \emph{conditional $\epsilon$-equilibrium} allows no continuation deviation to gain more than $\epsilon$ conditional on any positive-probability event in a player's information. For a seller, such an event can be a particular message at a given date. For a consumer, it can be a measurable collection of valuations, observed histories, and current prices; an exact observation is included whenever it has positive probability.

\Needspace{8\baselineskip}
More precisely, let $Z$ be such an event at a decision of player $i$, and let $d_i$ be any strategy change from that decision onward. Writing $U_i(\cdot\mid Z;F')$ for conditional expected payoff when the valuation distribution is $F'$, the requirement is
\begin{equation}\label{eq:mr-conditional-optimality}
U_i(d_i,g_{-i}\mid Z;F')
\le U_i(g\mid Z;F')+\epsilon.
\end{equation}
The deviation keeps the player's earlier behavior unchanged. All feasible continuation strategies are considered, including every price in $[0,\bar p]$.

\Needspace{4\baselineskip}
Because $Q$ is continuous, each individual price has probability zero. We therefore add small atoms on finite sets of prices and valuations. Later indices retain the earlier sets and may add new points, so each fixed price and valuation eventually receives positive probability. Together with an accuracy level, these expanding sets index a net of perturbations.

\Needspace{4\baselineskip}
\begin{beliefdefinition}[Admissible nets and perfect conditional $\epsilon$-equilibrium]\label{def:mr-test}
\normalfont
Call a net $(g^\alpha,F^\alpha)$ \emph{admissible} for $(g,F)$ if:
\begin{enumerate}
\item The largest difference between $g^\alpha$ and $g$ in the probability of any action event, over all players and all information sets, tends to zero. The largest difference between $F^\alpha$ and $F$ in the probability of any valuation event also tends to zero.
\item For each fixed information set and each fixed feasible action, there is an index beyond which that action has positive probability. This index may depend on the information set and action. The same requirement applies separately to each valuation in a set of prior probability one.
\end{enumerate}
The information design is kept fixed. For $\epsilon>0$, the profile $g$ is a \emph{perfect conditional $\epsilon$-equilibrium} if there is an admissible net for which every $g^\alpha$ is a conditional $\epsilon$-equilibrium under $F^\alpha$. Such a net is called an \emph{$\epsilon$-test net}.
\end{beliefdefinition}

\Needspace{6\baselineskip}
These are the definitions of \citet[Sections~4 and~6.1]{MyersonReny2020}, applied to all successive sellers and consumers in our model. Their formal model has finitely many players; we use the same requirements for our countably many successive sellers and consumers, and verify them directly below.\footnote{Myerson and Reny explicitly contemplate countably many dates. Here messages, prices, and purchase decisions occur in successive stages. We represent the platform's random move by its finite message distribution. Each message in its support already has positive probability, so only the initial valuation law needs perturbing.}

\Needspace{5\baselineskip}
\paragraph{Extending the common perturbation.}
We retain the seller mixture and the consumer perturbation in \eqref{eq:belief-seller-perturbation}--\eqref{eq:belief-buyer-perturbation}. We add small probabilities to individual prices and valuations to obtain an admissible net, and stop mistakes after a finite date to control conditional optimality at all dates.

An index is $\alpha=(T,D,V,k)$, where $T\ge N+3$ is an integer, $D\subset[0,\bar p]$ and $V\subset[0,1]$ are nonempty finite sets, and $k$ is a positive integer. Later indices have larger $T$ and $k$ and contain the earlier sets $D$ and $V$. The number $1/k$ will bound the gain from any continuation deviation.

For a small $\eta\in(0,1/4)$, use through date $T$
\begin{align}
\sigma_t^\alpha(dp\mid m)
&=(1-\eta-\eta^2-\rho_\eta)\delta_{p^*(m)}(dp)
  +\eta\delta_P(dp)+\eta^2Q(dp)+\rho_\eta D^\circ(dp),
  \label{eq:mr-seller-perturbation}\\
\beta^\alpha&=\beta^\eta=(1-\rho_\eta)\beta+\rho_\eta/2.
  \label{eq:mr-buyer-perturbation}
\end{align}
Here $D^\circ$ gives equal probability to the prices in $D$, and $\beta^\alpha$ is the acceptance probability at every consumer information set through date $T$. After date $T$, use the prescribed strategies $g$ exactly. Perturb the initial valuation distribution to
\begin{equation}\label{eq:mr-nature-perturbation}
F^\alpha=(1-\rho_\eta)F+\rho_\eta V^\circ,
\end{equation}
where $V^\circ$ gives equal probability to the valuations in $V$. Random choices are independent conditional on the relevant information. The information design is unchanged.

Thus, through date $T$, the consumer perturbation is exactly \eqref{eq:belief-buyer-perturbation}. The seller perturbation transfers probability $\rho_\eta$ from the prescribed price in \eqref{eq:belief-seller-perturbation} to $D^\circ$. Similarly, the valuation perturbation assigns total probability $\rho_\eta$ to draws from $V^\circ$. Since $\rho_\eta$ vanishes faster than every power of $\eta$, these additions preserve the limiting beliefs established in Proposition~\ref{prop:common-perturbation-consistency}.

The cutoff $T$ applies only to mistakes. The game continues forever, and consumers can consider deviations of any duration. At later indices, the cutoff increases, so every fixed date is eventually included in the perturbation.

\Needspace{8\baselineskip}
\begin{beliefproposition}[Perfect conditional $\epsilon$-equilibrium of the construction]\label{prop:mr-consistency}
For every finite $\bar p>1$, the strategy profile in Theorem~\ref{prop:long-lived-learning}, restricted to prices in $[0,\bar p]$, is a perfect conditional $\epsilon$-equilibrium under Definition~\ref{def:mr-test} for every $\epsilon>0$. Its $\epsilon$-test nets can be chosen so that, at every fixed date and permitted message, the seller's joint posterior converges to the belief in Proposition~\ref{prop:common-perturbation-consistency}.
\end{beliefproposition}

\begin{proof}
\emph{Step 1: Control sellers' beliefs at every date.}
Let $a=\eta+\eta^2+\rho_\eta$ be the total seller perturbation probability. Compare perturbed play with prescribed play by using the same valuation and random draws whenever possible. The probability that the two plays ever differ is at most
\[
e_T=\rho_\eta+T(a+\rho_\eta):
\]
the valuation differs with probability at most $\rho_\eta$, and departures from prescribed behavior can occur only during the first $T$ dates.

At every date, each message with positive equilibrium probability has probability at least $c>0$, where $c$ is independent of the date. This follows from \eqref{eq:belief-limiting-marginals}: these probabilities are drawn from a finite list of positive prior interval probabilities. Consequently, when $e_T<c/2$, the largest difference between the perturbed and equilibrium conditional probabilities of any event in $(v,h^{t-1})$ is at most $4e_T/c$, at all such messages and dates.

The remaining messages are off-path occurrences of $m_{r,n+1}$. Under these perturbed strategies, none can occur after date $T+1$. Such a message requires a rejection in $W_n$ by the consumer who entered at $m_{p,n}$. After date $T$, that incumbent can face only $b_0$ or $r(b_{n-1})$, both strictly below $W_n$. These offers cannot generate another $m_{r,n+1}$.

There are therefore only finitely many remaining cases to check: message $m_{r,n+1}$ observed at date $t$, with $n+2\le t\le T+1$. Without the additional probabilities assigned to the prices in $D$ and valuations in $V$, play through date $T$ is exactly the common perturbation in Online Appendix~\ref{app:common-perturbations}. We can therefore use Proposition~\ref{prop:common-perturbation-consistency} directly: for fixed $T$, the histories in \eqref{eq:belief-dominant-histories} have probability bounded below by a positive constant times $\eta^T$, and their conditional law approaches the stated limiting belief. Assigning these additional probabilities changes the probability of any event through the message at date $T+1$ by at most $(1+T)\rho_\eta$. The effect after conditioning vanishes because
\[
\frac{(1+T)\rho_\eta}{\eta^T}
=\frac{(1+T)e^{-1/\eta}}{\eta^T}\longrightarrow0.
\]
Thus there is a bound $d_T(\eta)\to0$, for fixed $T$, on the posterior error at every positive-probability seller message, uniformly over dates and over the finite sets $D,V$. Here error means the largest difference in the probabilities assigned to any event in the valuation and past history. The comparison belief is the one in Proposition~\ref{prop:common-perturbation-consistency}.

\Needspace{6\baselineskip}
\emph{Step 2: Verify conditional optimality for sellers.}
At each message, the prescribed price maximizes profit under the limiting joint belief and the prescribed consumer rule. A posterior error of at most $d_T(\eta)$ changes profit at any price by at most $\bar p\,d_T(\eta)$. Consumer mistakes change it by at most $\bar p\rho_\eta/2$. Finally, the seller's own price randomization costs at most $\bar p a$. Hence the gain from any alternative price, including a mixed price choice, is at most
\begin{equation}\label{eq:mr-seller-regret}
\bar p\bigl[2d_T(\eta)+\rho_\eta+a\bigr].
\end{equation}
The same bound applies when conditioning on any collection of messages, by averaging over the messages in that collection.

\Needspace{7\baselineskip}
\emph{Step 3: Verify conditional optimality for consumers.}
Fix any valuation, observed history, and current offer at which a consumer acts. The proof of Theorem~\ref{prop:long-lived-learning} verifies optimality of the prescribed continuation at every such history, including valuations outside the public belief's support.

Set $M=1+\bar p$. Under any fixed consumer continuation strategy, compare play against prescribed sellers with play against perturbed sellers, using identical draws until the first different price. If that first difference is $j$ periods ahead, the difference in the consumer's continuation payoff is at most $M\delta_B^j$. Its probability is at most $a$. Summing over $j\ge0$ bounds the change in expected payoff by $Ma/(1-\delta_B)$. The consumer's own mistakes add at most $M\rho_\eta/(1-\delta_B)$ to this bound.

Comparing an arbitrary continuation deviation with the prescribed perturbed strategy therefore gives the bound
\begin{equation}\label{eq:mr-buyer-regret}
\frac{M(2a+\rho_\eta)}{1-\delta_B}.
\end{equation}
We have measured payoffs from the current date. Discounting back to the consumer's entry date can only reduce the bound. It holds uniformly over valuations, histories, and continuation deviations, and hence also conditional on any positive-probability event in the consumer's information.

\Needspace{7\baselineskip}
\emph{Step 4: Choose the perturbations and verify admissibility.}
For each $(T,D,V,k)$, choose $\eta>0$ small enough that $d_T(\eta)\le1/k$, both \eqref{eq:mr-seller-regret} and \eqref{eq:mr-buyer-regret} are at most $1/k$, and
\[
\eta\le\frac{1}{k(T+1)}.
\]
Such a choice exists by Step~1. Every resulting profile is a conditional $1/k$-equilibrium. The largest change in any seller action probability is at most $a$, in any consumer action probability at most $\rho_\eta/2$, and in any valuation probability at most $\rho_\eta$. All these bounds vanish along the net.

\Needspace{5\baselineskip}
Eventually $T$ exceeds any fixed decision date. Both consumer actions then have positive probability, and each fixed seller price eventually belongs to $D$ and also has positive probability. Each fixed valuation likewise eventually belongs to $V$. The unchanged message distributions already give positive probability to each message in their support. Thus the net is admissible.

For any $\epsilon>0$, the part of the net with $k\ge\lceil1/\epsilon\rceil$ is an $\epsilon$-test net for $g$. Fix a message and a date at which it is permitted. Eventually $T$ reaches that date and the posterior error is at most $1/k$, proving the claimed belief convergence.
\end{proof}

\paragraph{Implication for the outcome.}
Under this extension of Myerson and Reny's definition, the prescribed outcome distribution is a limit of perfect conditional $\epsilon$-equilibrium distributions: keep $g$ fixed as $\epsilon\downarrow0$ \citep[Section~6.2]{MyersonReny2020}. It therefore meets their equilibrium-distribution criterion.

\par
\endgroup

\end{document}